\documentclass[aip,preprint,amsmath,amssymb]{revtex4-2}

\makeatletter
\def\frontmatter@@indent{%
  \skip@\@flushglue
  \@flushglue\z@ plus.3\hsize\relax
  \raggedright
  \@flushglue\skip@
}%
\def\frontmatter@title@format{%
  \Large
  \sffamily
  \bfseries
  \raggedright
  \parskip\z@skip
}%
\prepdef\frontmatter@abstract@produce{%
  \par
  \vspace{12pt}%
  \begingroup
    \small
    \noindent This preprint has been submitted to the Chinese Journal of Chemical Physics.\par
    \noindent \copyright{} 2026 The Authors. Licensed under
    \href{https://creativecommons.org/licenses/by-nc-nd/4.0/}{CC BY-NC-ND 4.0}.\par
  \endgroup
  \minipagefootnote@foot
  \newpage
}%
\def\frontmatter@title@below{\addvspace{13pt}}%
\def\frontmatter@above@affiliation@script{%
  \addvspace{12pt}%
  \frontmatter@@indent
}%
\def\frontmatter@affiliationfont{%
  \def\active@comma{,}% Use normal line breaking within affiliations.
  \frontmatter@@indent
  \small
  \it
  \baselineskip=18pt\relax
}%
\makeatother

\usepackage{cmap}
\usepackage[T1]{fontenc}
\usepackage{helvet}
\usepackage{amsmath,amssymb,mathtools,bm,mathrsfs}
\usepackage{booktabs,longtable,calc}
\usepackage{graphicx}
\usepackage{placeins}
\usepackage{url}
\usepackage{microtype}
\microtypesetup{expansion=false}
\usepackage{hyperref}
\hypersetup{bookmarksnumbered=true}

\setcitestyle{numbers,square,comma,sort&compress}

\begin{document}
% Generated by scripts/update_crossrefs.py. Do not edit by hand.
% Values are read from SM.aux; only cross-document labels are mapped.

\expandafter\gdef\csname r@si-fig:si-indo-scaling-fit\endcsname{{S4}{30}{}{}{}}
\expandafter\gdef\csname r@si-fig:si-indo-stage-scaling\endcsname{{S5}{30}{}{}{}}
\expandafter\gdef\csname r@si-sec:si-ahpc-derivation\endcsname{{S2}{11}{}{}{}}
\expandafter\gdef\csname r@si-sec:si-benzene-validation\endcsname{{S6}{22}{}{}{}}
\expandafter\gdef\csname r@si-sec:si-cholesky-contractions\endcsname{{S2.6}{17}{}{}{}}
\expandafter\gdef\csname r@si-sec:si-commonorb-coefficients\endcsname{{S2.1}{11}{}{}{}}
\expandafter\gdef\csname r@si-sec:si-cost-memory\endcsname{{S5}{20}{}{}{}}
\expandafter\gdef\csname r@si-sec:si-ethylene-overlap-example\endcsname{{S2.3.2}{13}{}{}{}}
\expandafter\gdef\csname r@si-sec:si-exact-reuse\endcsname{{S3}{18}{}{}{}}
\expandafter\gdef\csname r@si-sec:si-full-spin-transition-density\endcsname{{S2.4}{16}{}{}{}}
\expandafter\gdef\csname r@si-sec:si-notation\endcsname{{S1}{4}{}{}{}}
\expandafter\gdef\csname r@si-sec:si-pddc-component-derivatives\endcsname{{S4.2}{20}{}{}{}}
\expandafter\gdef\csname r@si-sec:si-pddc-polynomials\endcsname{{S4.1}{19}{}{}{}}
\expandafter\gdef\csname r@si-sec:si-pddc-validation-data\endcsname{{S7}{25}{}{}{}}
\expandafter\gdef\csname r@si-sec:si-pentacene-caspt2-shifts\endcsname{{S10.3}{35}{}{}{}}
\expandafter\gdef\csname r@si-sec:si-pentacene-data\endcsname{{S10}{33}{}{}{}}
\expandafter\gdef\csname r@si-sec:si-performance-data\endcsname{{S8}{27}{}{}{}}
\expandafter\gdef\csname r@si-sec:si-reuse-data\endcsname{{S9}{31}{}{}{}}
\expandafter\gdef\csname r@si-sec:si-shared-spatial-construction\endcsname{{S2.3.1}{12}{}{}{}}
\expandafter\gdef\csname r@si-tab:si-notation\endcsname{{S1}{10}{}{}{}}
\expandafter\gdef\csname r@si-tab:si-production-dimensions\endcsname{{S3}{22}{}{}{}}

\title{Efficient Nonorthogonal Configuration Interaction via Active-Space Hamiltonian Precontraction and Polynomial Determinant-Derivative Contraction}

\author{Teng-Shuo Zhang}
\email{zhangts@zjut.edu.cn}
\affiliation{State Key Laboratory of Advanced Separation Membrane Materials, College of Chemical Engineering, Zhejiang University of Technology, Hangzhou, Zhejiang 310000, China}

\author{Yu Huang}
\affiliation{State Key Laboratory of Advanced Separation Membrane Materials, College of Chemical Engineering, Zhejiang University of Technology, Hangzhou, Zhejiang 310000, China}

\author{Dong-Yi Xiao}
\affiliation{Key Laboratory of Theoretical and Computational Photochemistry, Ministry of Education, College of Chemistry, Beijing Normal University, Beijing 100875, China}

\author{Chang-Le Wen}
\affiliation{State Key Laboratory of Advanced Separation Membrane Materials, College of Chemical Engineering, Zhejiang University of Technology, Hangzhou, Zhejiang 310000, China}

\author{Yuan-Bin She}
\affiliation{State Key Laboratory of Green Chemical Synthesis and Conversion Technology, College of Chemical Engineering, Zhejiang University of Technology, Hangzhou, Zhejiang 310000, China}

\author{Wei-Hai Fang}
\author{Ganglong Cui}
\email{ganglong.cui@bnu.edu.cn}
\affiliation{Key Laboratory of Theoretical and Computational Photochemistry, Ministry of Education, College of Chemistry, Beijing Normal University, Beijing 100875, China}

\begin{abstract}
Nonorthogonal configuration interaction (NOCI) allows different electronic states to retain independently optimized orbitals, capturing state-specific orbital relaxation without requiring chemically distinct references to share the same optimized orbital set. Its main computational bottleneck is the assembly of large numbers of nonorthogonal determinant-pair matrix elements. Here we introduce active-space Hamiltonian precontraction NOCI for fragments (AHPC-NOCI-F), which moves the expensive full-orbital-space Hamiltonian contractions from the determinant-pair level to the many-electron basis function (MEBF)-pair level. For each MEBF pair, a Schur-complement reduction separates the inactive contribution from the occupation-dependent active-space contribution. The resulting orbital factors are then used to precontract the one- and two-electron parts of the Hamiltonian into reusable constant, linear, and quadratic coefficients. The remaining small-matrix work is further reduced exactly by evaluating each unique ordered single-spin occupation-string pair only once and by polynomial determinant-derivative contraction (PDDC), which evaluates the required determinant derivatives through inversion-free matrix polynomials and contracts the second derivative directly with the corresponding same-spin Coulomb-minus-exchange coefficient tensor, without constructing the full second-cofactor tensor or invoking rank-dependent algebraic branches. Cholesky-decomposed electron-repulsion integrals provide an efficient route to the same precontracted coefficients. These methodological advances show that eliminating redundant contractions and cofactor evaluations can shift multi-configurational NOCI calculations from leadership-class supercomputers to modest computing resources while retaining the same accuracy. The resulting reduction in computational cost provides a practical route to calculating state-specific diabatic electronic couplings for electron and energy transfer, supporting singlet-fission studies of large molecular aggregates.
\end{abstract}

\keywords{Nonorthogonal configuration interaction; Hamiltonian precontraction; Complementary cofactors; Electronic coupling; Singlet fission}

\maketitle

\hypertarget{sec:manu-introduction}{%
\section{INTRODUCTION}\label{sec:manu-introduction}}

Intramolecular and intermolecular electron transfer, together with excitation energy transfer, underlie a wide range of natural phenomena and functional molecular processes\cite{congreve2013Science_sfPV,wan2015NatChem_excitonTransport}. Developing a molecular-level description of these processes requires a detailed understanding of relevant electronic states, including their energies, spatial characteristics, and mutual interactions. Studies of electron and energy transfer, particularly those involving singlet fission (SF) and triplet--triplet annihilation (TTA), have revealed strong connections between molecular structure and related electronic behavior\cite{musser2015NatPhys_sf,bakulin2016NatChem_sf,busby2015NatMater_ctSF,stern2017NatChem_endothermicSF,tayebjee2017NatPhys_quintet,ye2019JACS_TTAexcimer}. Consequently, accurately calculating relevant energies and couplings has become a central task in explaining the mechanisms and efficiency of these processes.

Locally excited states, charge-transfer states, and multiexciton states involve qualitatively different redistributions of electron density and are therefore most naturally described with independently relaxed orbital sets, often in combination with substantial multi-configurational character. In SF, a local singlet excitation interacts with a singlet-coupled triplet pair that exhibits pronounced double-excitation character, potentially via intermediate charge-transfer states\cite{zimmerman2011JACS_singletfission,feng2013JPCL_entangled,zeng2014JACS_multireference,casanova2018ChemRev_SFtheory}. Accurate wave-function methods\cite{coto2015JCTC_multireferenceGW,mayhall2016JCTC_multiexciton,lin2019JCTC_SFTTA_RASSF,xie2022JCTC_periodicSF}, density-functional theory (DFT) methods\cite{grotjahn2017JCTC_TDDFTscreen,elenewski2017JPCC_functionalmode,tsuneda2024JPCL_SFTDDFT}, many-body Green’s function methods\cite{refaelyabramson2017PRL_GWBSE}, and fragment-based coupling models\cite{wang2023JCTC_sfCoupling} address complementary aspects of this problem. Conventional complete-active-space methods provide a multi-configurational foundation,\cite{roos1980CP_casscf} whereas localized active-space methods extend the range of accessible systems and electronic states\cite{hermes2019JCTC_lasscf,pandharkar2022JCTC_lassi,hermes2025JCTC_lassis}. A continuing challenge is to retain electronic detail required to distinguish chemically distinct states while extending these approaches to large aggregates and to many structures needed to capture molecular motion. Affordable calculations of couplings across multiple structures remain essential for rate calculations and dynamics simulations\cite{reddy2018JPCL_quantumdynamics}.

Nonorthogonal configuration interaction (NOCI) is particularly well suited to this problem because interacting electronic states can be constructed from independently optimized orbital sets, thereby preserving state-specific relaxation and chemically identifiable electronic character. This flexibility has enabled NOCI treatments of multielectron excitations\cite{sundstrom2014JCP_noci}, strong correlation\cite{mayhall2014PCCP_spinflipnoci}, core-excited states\cite{oosterbaan2018JCP_core}, and electron transfer described through independently optimized quasidiabatic states\cite{jensen2018JCTC_quasidiabaticET}. Extensions incorporating perturbative correlation and selected configuration spaces have further broadened the scope of correlated NOCI calculations\cite{yost2018JCTC_nocimp2,burton2020JCTC_fullcorrelation,sun2024JCTC_selectednoci}. These developments rely on generalized nonorthogonal matrix-element theory, which provides a unified framework for evaluating matrix elements between independently optimized wave functions, including cases involving zero orbital overlap\cite{verbeek1991IJQC_slatercondon,verbeek1991THEOCHEM_evaluation,burton2021JCP_gnme}. A block-partitioned overlap-matrix formulation has also been developed for efficient cofactor evaluation between nonorthogonal determinants\cite{soncini2022PCCP_noncovalent}. Burton further extended the generalized nonorthogonal Wick's theorem to arbitrary excitations and introduced the LIBGNME implementation, in which precontracted intermediates constructed for a pair of reference determinants are reused to evaluate matrix elements between their excited configurations\cite{burton2022JCP_gnme}.

For molecular aggregates, NOCI for fragments (NOCI-F) constructs many-electron basis functions (MEBFs) as antisymmetrized and spin-coupled products of independently optimized multi-configurational fragment states, providing a diabatic representation of local excitations, ionic states, and spin-coupled multiexcitons and allowing their interactions to be obtained from the resulting Hamiltonian and overlap matrices\cite{degraaf2024CCC_nocif,straatsma2024CCC_tutorial,lopez2023JPCA_couplingstrategies}. The reduced common molecular orbital basis (CommonOrb) uses an orthonormal basis for each fragment and retains interfragment overlaps, substantially reducing integral storage requirements and the computational cost of subsequent integral contractions\cite{kathir2020JCTC_commonorb,straatsma2018ARCC_exascale,straatsma2020JCP_gronor,straatsma2022JCTC_gronor}. NOCI-F has consequently been applied to SF couplings, crystal-packing and thermal effects, triplet-pair separation, exciton delocalization and diffusion, overlapping fragments, and extended molecular stacks\cite{aguilarsuarez2019AQC_couplings,aguilarsuarez2021PCCP_crystalpacking,lopez2023JPCC_thermal,sousa2023JPCA_pdi,sousa2025JPCC_beyonddimer,sanchezmansilla2025JPCC_exciton,sousa2025PCCP_overlap,stan2026JCTC_fullstack}, with dynamical-correlation treatments developed for state energetics\cite{sanchezmansilla2022PCCP_dynamic}. The GronOR implementation has made such calculations feasible at larger scales through determinant-pair screening, CommonOrb integral reduction, distributed-memory parallelism, and CPU/GPU acceleration\cite{straatsma2018ARCC_exascale,straatsma2020JCP_gronor,straatsma2022JCTC_gronor}.

In NOCI-F, the main computational bottleneck is the evaluation of the large number of nonorthogonal determinant-pair matrix elements required to assemble Hamiltonian and overlap matrices. Because independently optimized orbital sets are mutually nonorthogonal, determinant pairs that would be uncoupled by excitation-rank selection rules in orthogonal CI can acquire nonzero matrix elements in NOCI. GronOR reconstructs the transition density and contracts it with the Hamiltonian for each retained determinant pair. Yet within a given MEBF pair, orbital sets and molecular integrals are fixed, whereas constituent determinants differ only in their active-space occupations. Thus, repeated full-space contractions are largely invariant across the determinant-pair sum, suggesting that they can instead be performed once per MEBF pair and reused in subsequent occupation-dependent evaluations.

Here, we introduce active-space Hamiltonian precontraction NOCI for fragments (AHPC-NOCI-F) to exploit this opportunity. AHPC moves full-orbital-space Hamiltonian contractions to the MEBF-pair level and produces reusable coefficients, leaving only small occupation-dependent active-space calculations for individual determinant pairs. Polynomial determinant-derivative contraction (PDDC) evaluates the remaining determinant derivatives and their required Hamiltonian contractions through matrix polynomials that also apply to singular overlap matrices. Each unique single-spin occupation-string pair is evaluated only once, and Cholesky-decomposed electron-repulsion integrals (ERIs) provide an efficient route to precontracted coefficients\cite{beebe1977IJQC_integrals,aquilante2007JCP_cholesky}. Together, these steps reduce redundant work while retaining established NOCI-F wave functions and all screened determinant-pair contributions.

We assess the numerical agreement between the present AHPC-NOCI-F implementation and the previous GronOR implementation for NOCI matrix elements and energies, as well as the accuracy and computational cost of PDDC and the computing resources required for large NOCI-F calculations. Applications to pentacene dimers and trimers examine how the computational cost changes with aggregate size while evaluating SF couplings and interactions between adjacent and spatially separated triplet-pair configurations.

\hypertarget{sec:manu-theory}{%
\section{THEORY AND ALGORITHM}\label{sec:manu-theory}}

\hypertarget{sec:manu-fragment-states}{%
\subsection{Fragment States and NOCI}\label{sec:manu-fragment-states}}

For each fragment \(f\) (a molecular monomer in assemblies considered here), independently optimized multi-configurational states are represented by determinant expansions. Antisymmetrized and spin-coupled products of fragment states define many-electron basis functions (MEBFs)\cite{degraaf2024CCC_nocif,straatsma2024CCC_tutorial}. For the matrix-element evaluation below, it is sufficient to write the two levels of expansion as
\begin{equation}
\left|\Psi_f^{(a)}\right\rangle
=\sum_{I=1}^{N_{\mathrm{SD},f}^{(a)}}c_{I,f}^{(a)}\left|d_{I,f}^{(a)}\right\rangle,
\qquad
\left|\Psi_\mu^{\mathrm{MEBF}}\right\rangle
=\sum_{I=1}^{N_{\mathrm{SD},\mu}}C_I^{(\mu)}\left|D_I^{(\mu)}\right\rangle .
\label{eq:manu-1}
\end{equation}
Here \(f\) labels a molecular fragment, \(a\) is an independently optimized fragment electronic state (typically \(S_0\), \(S_1\), \(T_1\), and the lowest cationic and anionic doublet fragment states \(D^+\) and \(D^-\)), \(\mu\) is an MEBF, and \(I\) is a retained Slater determinant within the corresponding expansion. The lowercase \(c_{I,f}^{(a)}\) and \(\left|d_{I,f}^{(a)}\right\rangle\) are the CI coefficients and Slater determinants, respectively, in the fragment-level expansion, and the uppercase \(C_I^{(\mu)}\) and \(\left|D_I^{(\mu)}\right\rangle\) are their MEBF-level counterparts. \(N_{\mathrm{SD},f}^{(a)}\) and \(N_{\mathrm{SD},\mu}\) denote the retained determinant counts at these two levels. Table~\ref{tab:manu-state-hierarchy} illustrates these definitions for a dimer with CAS(2,2) on each fragment.

\begin{table*}[!htbp]
\centering
\caption{Fragment-state and MEBF expansions in NOCI-F/AHPC-NOCI-F. Examples refer to a dimer with CAS(2,2) on each fragment, corresponding to CAS(2+2,2+2) at the MEBF level. Single-spin occupation strings show only the active-space orbitals; fixed doubly occupied inactive orbitals are omitted. In each dimer string, the first two bits refer to fragment \(f\) and the last two to fragment \(g\). The notation and abbreviations used throughout this work are summarized in Table~\ref*{si-tab:si-notation} of the supplementary material (SM).}
\label{tab:manu-state-hierarchy}
\small
\begin{tabular}{@{}lll p{0.52\textwidth}@{}}
\toprule
Level & Object & Symbol & Concrete example \\
\midrule
Fragment & Fragment state & \(\left|\Psi_f^{(a)}\right\rangle\) & \(\left|\Psi_f^{(S_1)}\right\rangle\), with fragment \(f\) described by CAS(2,2) \\
 & Fragment determinant & \(\left|d_{I,f}^{(a)}\right\rangle\) & \(\left|d_{I,f}^{(S_1)}\right\rangle:\;\alpha=(10),\;\beta=(01)\), one \(M_S=0\) Slater-determinant component of the \(S_1\) expansion \\
\addlinespace
MEBF & MEBF & \(\left|\Psi_\mu^{\mathrm{MEBF}}\right\rangle\) & \(\mu=S_1S_0\), constructed from two CAS(2,2) fragments [CAS(2+2,2+2)] \\
 & Dimer determinant & \(\left|D_I^{(\mu)}\right\rangle\) & one Slater determinant in the \(S_1S_0\) expansion: \(\alpha=(1010),\;\beta=(0110)\), using the \(S_1\) determinant above and the closed-shell \(S_0\) component \(\alpha_g=\beta_g=(10)\) \\
\addlinespace
MEBF pair & MEBF pair & \((\mu,\nu)\) & \(\left(S_1S_0,\;T_1T_1\right)\), with \(T_1T_1\) coupled to total singlet spin \\
 & Dimer determinant pair & \((I,J)\) & \(\left|D_I^{(S_1S_0)}\right\rangle:\alpha=(1010),\;\beta=(0110)\) and \(\left|D_J^{(T_1T_1)}\right\rangle:\alpha=(1100),\;\beta=(0011)\), the latter arising from the \(M_{S,f}=+1\), \(M_{S,g}=-1\) triplet product \\
\bottomrule
\end{tabular}
\end{table*}

An \textbf{MEBF pair} \((\mu,\nu)\) specifies the bra and ket basis functions entering \(H_{\mu\nu}\) and \(S_{\mu\nu}\). A \textbf{determinant pair} \(\left(D_I^{(\mu)},D_J^{(\nu)}\right)\), abbreviated as \((I,J)\), specifies one Slater determinant from each MEBF expansion. A \textbf{single-spin occupation string} records active-space orbital occupations in one spin channel, with 1 for occupied and 0 for unoccupied. For a specified MEBF orbital set, the \(\alpha\) and \(\beta\) strings together with the fixed inactive occupations specify one Slater determinant in the prescribed spin-orbital order\cite{knowles1984CPL_detfci,olsen1988JCP_detci}.

Because the fragment states are optimized independently, different MEBFs generally employ different orbital sets. Their Hamiltonian and overlap matrices, and the resulting NOCI eigenproblem, are therefore
\begin{equation}
H_{\mu\nu}=\left\langle\Psi_\mu^{\mathrm{MEBF}}\middle|\hat H\middle|\Psi_\nu^{\mathrm{MEBF}}\right\rangle,
\qquad
S_{\mu\nu}=\left\langle\Psi_\mu^{\mathrm{MEBF}}\middle|\Psi_\nu^{\mathrm{MEBF}}\right\rangle,
\qquad
\mathbf H\mathbf v_k=E_k\mathbf S\mathbf v_k .
\label{eq:manu-2}
\end{equation}
Here \(\mathbf H=[H_{\mu\nu}]\) and \(\mathbf S=[S_{\mu\nu}]\) are the NOCI Hamiltonian and overlap matrices, \(k\) indexes the NOCI roots, \(\mathbf v_k\) is the MEBF-basis expansion vector of the \(k\)th NOCI root, and \(E_k\) is the associated NOCI energy. For coupling evaluation, the matrices in the individually normalized MEBF basis are \(\bar H_{\mu\nu}=H_{\mu\nu}/\sqrt{S_{\mu\mu}S_{\nu\nu}}\) and \(\bar S_{\mu\nu}=S_{\mu\nu}/\sqrt{S_{\mu\mu}S_{\nu\nu}}\), with \(\bar S_{\mu\mu}=1\). When a two-state diabatic coupling is reported, we apply the symmetric-orthogonalization expression to these normalized matrices\cite{lowdin1950JCP_orthogonalization,lopez2023JPCA_couplingstrategies}
\begin{equation}
V_{\mu\nu}=\frac{\bar H_{\mu\nu}-\bar H_{\mu\nu}^{\mathrm{av}}\bar S_{\mu\nu}}{1-\bar S_{\mu\nu}^2},
\qquad
\bar H_{\mu\nu}^{\mathrm{av}}=\frac{\bar H_{\mu\mu}+\bar H_{\nu\nu}}{2}.
\label{eq:manu-3}
\end{equation}
Details of fragment-state construction, spin adaptation of fragment products, and phase conventions are summarized in Section~\ref*{si-sec:si-notation} of the supplementary material (SM).

\hypertarget{sec:manu-commonorb-cholesky}{%
\subsection{CommonOrb Representation and Cholesky ERIs}\label{sec:manu-commonorb-cholesky}}

The present AHPC-NOCI-F method employs the reduced CommonOrb strategy, which has already been implemented in the previous NOCI-F method\cite{kathir2020JCTC_commonorb,straatsma2020JCP_gronor,degraaf2024CCC_nocif}. Each fragment has a common orthonormal basis for its state-specific orbitals. If the target orbitals of fragment \(f\) are stacked as rows in \(\mathbf V_f\), their AO-overlap Gram matrix and its eigendecomposition are
\begin{equation}
\mathbf G_f=\mathbf V_f\mathbf S_{\mathrm{AO}}\mathbf V_f^{\mathrm T}
=\mathbf U_f\boldsymbol\Lambda_f\mathbf U_f^{\mathrm T},
\qquad
\lambda_{f,p}>\tau_{\mathrm{CO}} .
\label{eq:manu-4}
\end{equation}
Here \(\mathbf S_{\mathrm{AO}}\) is the AO overlap matrix, the columns of \(\mathbf U_f\) are eigenvectors of \(\mathbf G_f\), and \(\boldsymbol\Lambda_f=\operatorname{diag}(\lambda_{f,1},\lambda_{f,2},\ldots)\) contains the corresponding Gram eigenvalues. The CommonOrb retention threshold is denoted by \(\tau_{\mathrm{CO}}\); the subscript ``keep'' in Eq.~\ref{eq:manu-5} denotes the retained eigenvectors and eigenvalues satisfying \(\lambda_{f,p}>\tau_{\mathrm{CO}}\). Using an AO-by-MO column orientation, a convenient orthonormal basis matrix for fragment \(f\) in the CommonOrb representation is
\begin{equation}
\mathbf Q_f^{\mathrm{CO}}
=\mathbf V_f^{\mathrm T}\mathbf U_{f,\mathrm{keep}}\boldsymbol\Lambda_{f,\mathrm{keep}}^{-1/2},
\qquad
\left(\mathbf Q_f^{\mathrm{CO}}\right)^{\mathrm T}\mathbf S_{\mathrm{AO}}\mathbf Q_f^{\mathrm{CO}}=\mathbf I .
\label{eq:manu-5}
\end{equation}

Hereinafter, \(\mathbf Q^{\mathrm{CO}}\) denotes the CommonOrb basis coefficient matrix (with \(\mathbf Q_f^{\mathrm{CO}}\) its fragment-resolved form), while \(\mathbf C\) represents the state-specific MO-coefficient matrices in this basis. Each fragment basis is orthonormal, but interfragment overlaps are retained, so the aggregate CommonOrb basis is generally nonorthogonal. Its one-particle overlap matrix \(\mathbf S_{\mathrm{CO}}\) is therefore retained when evaluating orbital overlaps between the two sides of an MEBF pair as \((\mathbf C^{\mathrm L})^{\mathrm T}\mathbf S_{\mathrm{CO}}\mathbf C^{\mathrm R}\). The AO-to-CommonOrb projection and overlap matrix are detailed in Section~\ref*{si-sec:si-commonorb-coefficients} of the SM. To reduce storage and contraction costs of electron repulsion integrals (ERIs), they are represented by Cholesky factors\cite{beebe1977IJQC_integrals,aquilante2007JCP_cholesky}:
\begin{equation}
(pq|rs)\simeq\sum_{P=1}^{N_{\mathrm{Chol}}}L_{pq}^{P}L_{rs}^{P},
\qquad
\mathbf L^{P}=\left(\mathbf Q^{\mathrm{CO}}\right)^{\mathrm T}\mathbf L_{\mathrm{AO}}^{P}\mathbf Q^{\mathrm{CO}} .
\label{eq:manu-6}
\end{equation}
in which \(p,q,r,s\) index CommonOrb basis functions, \(\mathbf L_{\mathrm{AO}}^P\) is the \(P\)th AO-basis Cholesky matrix, and \(\mathbf L^P\) is its transformation to the CommonOrb basis; \(P=1,\ldots,N_{\mathrm{Chol}}\) labels the retained Cholesky vectors, and \(N_{\mathrm{Chol}}\) is their number. The Cholesky factors are used to construct precontracted Hamiltonian coefficients for each MEBF pair. The same AHPC coefficients can alternatively be constructed from conventional four-index ERIs. Details of system-specific CommonOrb dimensions, Cholesky settings, and integral transformation are collected in the SM.

\hypertarget{sec:manu-ahpc}{%
\subsection{MEBF-Pair AHPC}\label{sec:manu-ahpc}}

In the GronOR implementation of NOCI-F, one has to reconstruct full-orbital-space transition-density contributions in the CommonOrb representation for each retained determinant pair and then contract them with one- and two-electron integrals. For a fixed MEBF pair, however, orbital sets, inactive occupations, and one- and two-electron integrals are constant; only occupations of active-space orbitals change from one determinant pair to another. These fixed and occupation-dependent calculations can therefore be separated. The present AHPC-NOCI-F method performs fixed orbital and integral contractions once per MEBF pair, leaving only occupation-dependent active-space quantities in the determinant-pair evaluation.

The developed AHPC method has two main components: one is MEBF-pair Schur-complement reduction, and the other is Hamiltonian precontraction into reusable constant, linear, and quadratic coefficients.

For a determinant pair \((I,J)\) from an MEBF pair \((\mu,\nu)\), we use \(|D_L\rangle\equiv|D_I^{(\mu)}\rangle\) and \(|D_R\rangle\equiv|D_J^{(\nu)}\rangle\), in which \(L\) and \(R\) identify the two sides of the determinant-pair matrix element, while \(I\) and \(J\) retain their roles as determinant indices in CI assembly and screening. The left and right determinants are built from generally different occupied spin-orbital sets. Their \(N\times N\) overlap matrix \(\mathbf X\), with \(N=N_\alpha+N_\beta\) the total electron number, has entries \(X_{ij}=\langle\phi_i^{\mathrm L}|\phi_j^{\mathrm R}\rangle\). The scalar overlap of the two Slater determinants is \(S_{LR}=\det\mathbf X\), where \(\det\) denotes the matrix-determinant operation. The overlap and operator matrix elements are expressed through \(\det\mathbf X\) and its complementary cofactors,
\begin{equation}
\mathcal C^{(0)}(\mathbf X)=\det\mathbf X,
\qquad
\mathcal C^{(1)}_{ij}(\mathbf X)=\frac{\partial\det\mathbf X}{\partial X_{ij}},
\qquad
\mathcal C^{(2)}_{ij,kl}(\mathbf X)=\frac{\partial^2\det\mathbf X}{\partial X_{ij}\partial X_{kl}} .
\label{eq:manu-7}
\end{equation}

For a Hamiltonian containing only one- and two-electron operators, complementary cofactors are required only through second order. Most importantly, these polynomial quantities do not require \(\mathbf X^{-1}\) and remain well defined when \(\det\mathbf X=0\). As a result, the determinant-pair overlap and matrix elements of the one- and two-electron operators \(\hat O_1\) and \(\hat O_2\) can be written as
\begin{equation}
\begin{aligned}
\left\langle D_L\middle|D_R\right\rangle
&=\mathcal C^{(0)}(\mathbf X),\\
\left\langle D_L\middle|\hat O_1\middle|D_R\right\rangle
&=\sum_{ij}o_{ij}\mathcal C^{(1)}_{ij}(\mathbf X),\\
\left\langle D_L\middle|\hat O_2\middle|D_R\right\rangle
&=\frac12\sum_{ijkl}g_{ik,jl}\mathcal C^{(2)}_{ij,kl}(\mathbf X) .
\end{aligned}
\label{eq:manu-8}
\end{equation}
in which \(o_{ij}\equiv\langle\phi_i^{\mathrm L}|\hat o|\phi_j^{\mathrm R}\rangle\) and \(g_{ik,jl}\equiv\langle\phi_i^{\mathrm L}\phi_k^{\mathrm L}|\hat g|\phi_j^{\mathrm R}\phi_l^{\mathrm R}\rangle\); \(i,k\) label occupied spin orbitals of the left determinant and \(j,l\) those of the right determinant, while \(\hat o\) and \(\hat g\) are the one- and two-electron operator kernels. The \(ik,jl\) ordering matches the left/right derivative indices of \(\mathcal C_{ij,kl}^{(2)}\). These identities follow from standard nonorthogonal Slater-determinant algebra\cite{verbeek1991IJQC_slatercondon,verbeek1991THEOCHEM_evaluation}.

AHPC uses the Schur-complement reduction to separate inactive contribution from occupation-dependent active-space contribution in Eq.~\ref{eq:manu-8}. The resulting orbital and integral contractions are then organized into fixed coefficients that can be reused throughout the MEBF pair.

On each side, the \(\alpha\)- and \(\beta\)-spin orbitals are constructed from the same set of spatial orbitals, with orthonormal spin functions. After grouping the occupied orbitals by spin, the full matrix \(\mathbf X\) has two diagonal blocks \(\mathbf X_\alpha\) and \(\mathbf X_\beta\). The determinant pairs conserve particle number and \(M_S\), so each channel has the same electron number \(N_\sigma\) on the left and right. For each spin channel \(\sigma\in\{\alpha,\beta\}\), the \(N_\sigma\times N_\sigma\) occupied overlap matrix \(\mathbf X_\sigma\) is partitioned with inactive orbitals ordered before occupied active-space orbitals. The spin-channel index is omitted from the block matrices for clarity:
\begin{equation}
\begin{aligned}
\mathbf X_\sigma
&=\begin{pmatrix}
\mathbf X_{\mathrm{I,I}} & \mathbf X_{\mathrm{I,A}} \\
\mathbf X_{\mathrm{A,I}} & \mathbf X_{\mathrm{A,A}}
\end{pmatrix},\\[4pt]
\mathbf X_{\mathrm{A,A}}^{\mathrm{eff}}
&=\mathbf X_{\mathrm{A,A}}
-\mathbf X_{\mathrm{A,I}}
\mathbf X_{\mathrm{I,I}}^{-1}
\mathbf X_{\mathrm{I,A}},\\[4pt]
\det\mathbf X_\sigma
&=\det\mathbf X_{\mathrm{I,I}}\det\mathbf X_{\mathrm{A,A}}^{\mathrm{eff}} .
\end{aligned}
\label{eq:manu-9}
\end{equation}

In Eq.~\ref{eq:manu-9}, \(\mathrm I\) and \(\mathrm A\) denote inactive orbitals and active-space orbitals occupied in a selected spin channel, respectively; the first block subscript refers to the left orbital set and the second to the right. The effective active-space overlap matrix \(\mathbf X_{\mathrm{A,A}}^{\mathrm{eff}}\) is the Schur complement of the inactive block \(\mathbf X_{\mathrm{I,I}}\). As for the remaining block matrices, its spin-channel index is omitted. For \(n_{\mathrm I}\) doubly occupied inactive spatial orbitals on each side, the inactive block is shared by both spin channels and has order \(n_{\mathrm I}\), while its Schur complement has order \(n_{\mathrm A,\sigma}^{\mathrm{occ}}=N_\sigma-n_{\mathrm I}\).

\begin{figure*}[!t]
\centering
\includegraphics[width=0.95\textwidth]{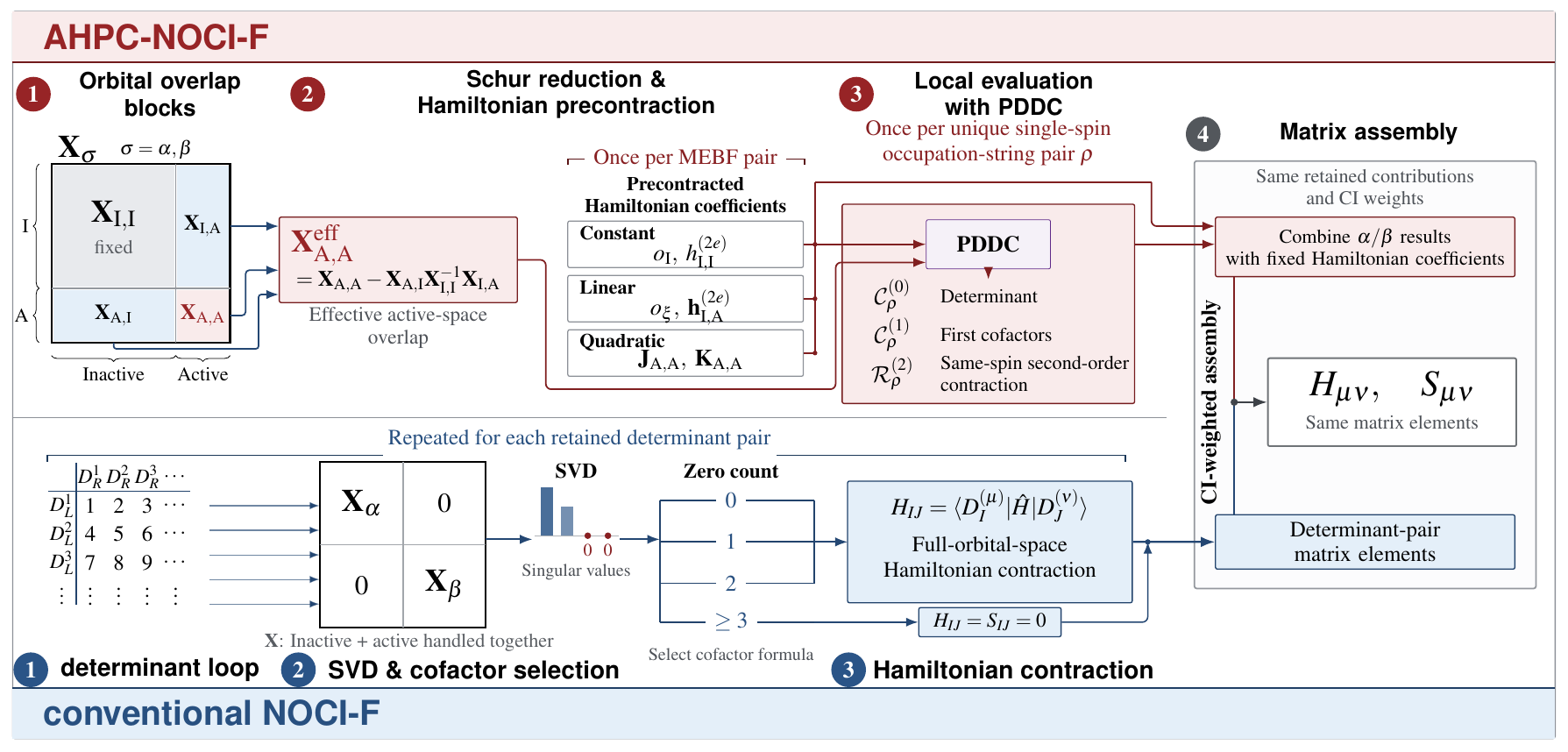}
\caption{Evaluation of Hamiltonian and overlap matrix elements for one MEBF pair. AHPC-NOCI-F precontracts the Hamiltonian once per MEBF pair and evaluates the remaining active-space cofactors with PDDC once per unique single-spin occupation-string pair. Conventional NOCI-F repeats singular value decomposition (SVD) of the occupied-orbital overlap matrix, nullity-dependent cofactor evaluation, and full-orbital-space Hamiltonian contractions for each retained determinant pair. Both routes retain the same screened determinant-pair contributions and CI weights.}
\label{fig:manu-ahpc-anatomy}
\end{figure*}

Schur-type block elimination has a long history in quantum chemistry, including L{\"o}wdin partitioning\cite{lowdin1951JCP_partitioning} and nonorthogonal-determinant formulations\cite{hayes1984MP_nonorthogonal,figari1985MP_cofactors,soncini2022PCCP_noncovalent}. The present AHPC formulation goes beyond block reduction by using the resulting active-space representation to precontract the Hamiltonian into reusable MEBF-pair coefficients (Fig.~\ref{fig:manu-ahpc-anatomy}).

For each MEBF pair, AHPC requires the fixed inactive block \(\mathbf X_{\mathrm{I,I}}\) to be nonsingular, whereas no nonsingularity condition is imposed on \(\mathbf X_{\mathrm{A,A}}^{\mathrm{eff}}\), because its complementary cofactors are polynomial quantities that remain well defined for full-rank, near-singular, and singular matrices. For each fragment, the same selection of inactive and active-space orbitals is used for all electronic states, and the corresponding inactive orbitals retain large overlaps after independent orbital optimization, resulting in a nonsingular inactive overlap block.

Next, we briefly discuss how to express the cofactor contributions in a form suitable for Hamiltonian precontraction at the MEBF-pair level. In the CommonOrb representation, the left and right state-specific MO-coefficient matrices contain inactive-orbital blocks \(\mathbf C_{\mathrm I}^{\mathrm L}\) and \(\mathbf C_{\mathrm I}^{\mathrm R}\), and active-space blocks \(\mathbf C_{\mathrm A}^{\mathrm L}\) and \(\mathbf C_{\mathrm A}^{\mathrm R}\). To construct Hamiltonian coefficients shared by all determinant pairs of a fixed MEBF pair, these active-space blocks include every active-space spatial orbital. For these shared spatial-orbital contractions, the overlap-block notation refers to the complete inactive and active-space orbital sets, with \(\mathbf X_{\mathrm{I,A}}\) and \(\mathbf X_{\mathrm{A,I}}\) evaluated between the corresponding coefficient blocks using the CommonOrb overlap matrix \(\mathbf S_{\mathrm{CO}}\); \(\mathbf X_{\mathrm{I,I}}\) is the same fixed inactive block as in Eq.~\ref{eq:manu-9}. The fixed coefficient matrix of the overlap-normalized inactive transition density is \(\mathbf P_{\mathrm I}=\mathbf C_{\mathrm I}^{\mathrm L}\mathbf X_{\mathrm{I,I}}^{-\mathrm T}\left(\mathbf C_{\mathrm I}^{\mathrm R}\right)^{\mathrm T}\). The left and right residual orbital coefficient matrices required for the Hamiltonian contractions are
\begin{equation}
\mathbf C_{\mathrm A}^{\mathrm{L,res}}
=\mathbf C_{\mathrm A}^{\mathrm L}
-\mathbf C_{\mathrm I}^{\mathrm L}
\left(\mathbf X_{\mathrm{A,I}}\mathbf X_{\mathrm{I,I}}^{-1}\right)^{\mathrm T},
\qquad
\mathbf C_{\mathrm A}^{\mathrm{R,res}}
=\mathbf C_{\mathrm A}^{\mathrm R}
-\mathbf C_{\mathrm I}^{\mathrm R}\mathbf X_{\mathrm{I,I}}^{-1}\mathbf X_{\mathrm{I,A}} .
\label{eq:manu-10}
\end{equation}

These residual orbital columns contain the remaining components after the inactive-mediated contribution has been removed algebraically. For the occupied active-space orbitals of a determinant pair, their left/right overlaps give \(\mathbf X_{\mathrm{A,A}}^{\mathrm{eff}}\), the Schur complement in Eq.~\ref{eq:manu-9}. All three coefficient matrices depend only on the MEBF pair. The shared spatial-orbital implementation of the reduction is detailed in Section~\ref*{si-sec:si-shared-spatial-construction} of the SM, with an ethylene example in Section~\ref*{si-sec:si-ethylene-overlap-example} of the SM.

For each spin channel \(\sigma\in\{\alpha,\beta\}\) of a determinant pair, the ordered occupied-orbital index lists \(\mathbf t_{\mathrm L}^{\sigma}\) and \(\mathbf u_{\mathrm R}^{\sigma}\) specify the occupied active-space orbitals on the two sides. Their entries are \(t_i^\sigma\) and \(u_j^\sigma\), and their equal length is \(n_{\mathrm A,\sigma}^{\mathrm{occ}}\equiv|\mathbf t_{\mathrm L}^{\sigma}|=|\mathbf u_{\mathrm R}^{\sigma}|\), where \(|\cdot|\) denotes list length. With \(\mathbf c_t^{\mathrm{L,res}}\) and \(\mathbf c_u^{\mathrm{R,res}}\) the columns \(t\) and \(u\) of \(\mathbf C_{\mathrm A}^{\mathrm{L,res}}\) and \(\mathbf C_{\mathrm A}^{\mathrm{R,res}}\), respectively, the effective active-space overlap and its cofactors are
\begin{equation}
\begin{aligned}
[\mathbf X_{\mathrm{A,A}}^{\mathrm{eff}}]_{ij}
&=\left(\mathbf c_{t_i^\sigma}^{\mathrm{L,res}}\right)^{\mathrm T}
\mathbf S_{\mathrm{CO}}\mathbf c_{u_j^\sigma}^{\mathrm{R,res}},\\
\left(\mathcal C_\sigma^{(0)},\mathcal C_\sigma^{(1)},\mathcal C_\sigma^{(2)}\right)
&\equiv
\left(\mathcal C^{(0)}(\mathbf X_{\mathrm{A,A}}^{\mathrm{eff}}),\mathcal C^{(1)}(\mathbf X_{\mathrm{A,A}}^{\mathrm{eff}}),\mathcal C^{(2)}(\mathbf X_{\mathrm{A,A}}^{\mathrm{eff}})\right),
\end{aligned}
\label{eq:manu-11}
\end{equation}
in which \(n_{\mathrm A,\sigma}^{\mathrm{occ}}\) is the number of occupied active-space orbitals and hence the order of the effective active-space overlap matrix in the selected spin channel.

With \(\mathcal C_\sigma^{(0)}=\det\mathbf X_{\mathrm{A,A}}^{\mathrm{eff}}\) for a selected spin channel, Eq.~\ref{eq:manu-9} gives the single-spin overlap factor \(\det\mathbf X_\sigma=\det\mathbf X_{\mathrm{I,I}}\mathcal C_\sigma^{(0)}\). Taking the product of \(\det\mathbf X_\alpha\) and \(\det\mathbf X_\beta\) therefore gives
\begin{equation}
\begin{aligned}
S_{LR}&=\det\mathbf X
=\det\mathbf X_\alpha\det\mathbf X_\beta\\
&=\left(\det\mathbf X_{\mathrm{I,I}}\right)^2
\mathcal C_\alpha^{(0)}\mathcal C_\beta^{(0)} .
\end{aligned}
\label{eq:manu-12}
\end{equation}
The corresponding single-spin cofactor contributions and full transition-density coefficient matrices are derived in Section~\ref*{si-sec:si-full-spin-transition-density} of the SM.

Using these residual coefficient columns, we introduce the fixed outer-product matrix for each ordered left/right active-space orbital pair
\begin{equation}
\mathbf B_{\xi}
\equiv
\mathbf c_{t}^{\mathrm{L,res}}
\left(\mathbf c_{u}^{\mathrm{R,res}}\right)^{\mathrm T},
\qquad
\xi\equiv(t,u),
\label{eq:manu-13}
\end{equation}
in which the coordinate space contains \(n_\xi=n_{\mathrm A}^{\mathrm L}n_{\mathrm A}^{\mathrm R}\) orbital pairs, with \(n_{\mathrm A}^{\mathrm L}\) and \(n_{\mathrm A}^{\mathrm R}\) the complete active-space orbital counts on the left and right. As a result, the fixed matrices \(\mathbf P_{\mathrm I}\) and \(\mathbf B_\xi\) allow any spin-independent one-electron operator represented by \(\mathbf o\) in the CommonOrb basis to be precontracted as
\begin{equation}
o_{\mathrm I}=\operatorname{Tr}(\mathbf o^{\mathrm T}\mathbf P_{\mathrm I}),
\qquad
o_{\xi}=\operatorname{Tr}(\mathbf o^{\mathrm T}\mathbf B_{\xi}) .
\label{eq:manu-14}
\end{equation}

For the occupation lists introduced above, \(\xi_{ij}^{\sigma}\equiv(t_i^{\sigma},u_j^{\sigma})\) identifies an occupied left/right orbital pair. Thus, the cofactors are embedded into the complete active-space orbital-pair coordinates as
\begin{equation}
\mathcal C_{\sigma,\xi}^{(1)}
=[\mathcal C_\sigma^{(1)}]_{ij}
\quad\text{for}\quad
\xi=\xi_{ij}^{\sigma},
\qquad
\mathcal C_{\sigma,\xi\eta}^{(2)}
=[\mathcal C_\sigma^{(2)}]_{ij,kl}
\quad\text{for}\quad
\xi=\xi_{ij}^{\sigma},\;\eta=\xi_{kl}^{\sigma},
\label{eq:manu-15}
\end{equation}
with zero entries at coordinates not selected by the current occupation lists. With \(O_{LR}^{(1e)}\equiv\langle D_L|\hat O_1|D_R\rangle\), combining these embedded first-order cofactors with the precontracted coefficients gives
\begin{equation}
\frac{O_{LR}^{(1e)}}{\left(\det\mathbf X_{\mathrm{I,I}}\right)^2}
=2o_{\mathrm I}\mathcal C_\alpha^{(0)}\mathcal C_\beta^{(0)}
+\sum_{\xi}o_{\xi}\left(
\mathcal C_{\alpha,\xi}^{(1)}\mathcal C_\beta^{(0)}
+\mathcal C_\alpha^{(0)}\mathcal C_{\beta,\xi}^{(1)}
\right) .
\label{eq:manu-17}
\end{equation}

Furthermore, the same fixed orbital matrices organize the two-electron Hamiltonian. Its quadratic coefficients involve two ordered orbital pairs, \(\xi\equiv(t,u)\) and \(\eta\equiv(v,w)\). The Coulomb and exchange contractions for one-particle coefficient matrices \(\boldsymbol\Theta\) and \(\boldsymbol\Pi\) in the CommonOrb basis are
\begin{equation}
\begin{aligned}
J[\boldsymbol\Theta,\boldsymbol\Pi]
&\equiv\sum_{pqrs}\Theta_{pq}\Pi_{rs}(pq|rs),
&
K[\boldsymbol\Theta,\boldsymbol\Pi]
&\equiv\sum_{pqrs}\Theta_{pq}\Pi_{rs}(ps|rq),\\[3pt]
J_{\mathrm{I,I}}&=J[\mathbf P_{\mathrm I},\mathbf P_{\mathrm I}],
&K_{\mathrm{I,I}}&=K[\mathbf P_{\mathrm I},\mathbf P_{\mathrm I}],\\
[\mathbf J_{\mathrm{I,A}}]_{\xi}&=J[\mathbf P_{\mathrm I},\mathbf B_{\xi}],
&[\mathbf K_{\mathrm{I,A}}]_{\xi}&=K[\mathbf P_{\mathrm I},\mathbf B_{\xi}],\\
J_{\xi\eta}&=J[\mathbf B_\xi,\mathbf B_\eta],
&K_{\xi\eta}&=K[\mathbf B_\xi,\mathbf B_\eta].
\end{aligned}
\label{eq:manu-18}
\end{equation}

As a result, the inactive--inactive contractions yield scalars, the inactive--residual contractions yield coefficient vectors, and the residual--residual contractions yield coefficient matrices \(\mathbf J_{\mathrm{A,A}}=[J_{\xi\eta}]\) and \(\mathbf K_{\mathrm{A,A}}=[K_{\xi\eta}]\).

Using the Cholesky representation in Eq.~\ref{eq:manu-6}, these contractions can be evaluated directly from the Cholesky factors. First, a one-particle coefficient matrix is projected onto each Cholesky vector,
\begin{equation}
Z_P[\boldsymbol\Theta]\equiv\sum_{pq}L_{pq}^{P}\Theta_{pq},
\qquad
Z_P^{\mathrm I}\equiv Z_P[\mathbf P_{\mathrm I}],
\qquad
Z_{P\xi}\equiv Z_P[\mathbf B_\xi] ,
\label{eq:manu-cholesky-projections}
\end{equation}
in which \(Z_P^{\mathrm I}\) and \(Z_{P\xi}\) are the projections of the inactive transition-density coefficient matrix and the residual-orbital outer-product matrices, respectively. These projections reduce Coulomb contractions to scalar products over the Cholesky index, whereas exchange contractions retain the crossed orbital-index connectivity. The detailed contraction formulas are given in Section~\ref*{si-sec:si-cholesky-contractions} of the SM. These integral contractions are performed once per MEBF pair and reused for subsequent occupation selections.

Finally, after combining the inactive terms as
\begin{equation}
h_{\mathrm{I,I}}^{(2e)}=2J_{\mathrm{I,I}}-K_{\mathrm{I,I}},
\qquad
\left[\mathbf h_{\mathrm{I,A}}^{(2e)}\right]_{\xi}
=2\left[\mathbf J_{\mathrm{I,A}}\right]_{\xi}
-\left[\mathbf K_{\mathrm{I,A}}\right]_{\xi} ,
\label{eq:manu-19}
\end{equation}
we obtain the nonorthogonal two-electron matrix element
\begin{equation}
\begin{aligned}
\frac{H_{LR}^{(2e)}}{\left(\det\mathbf X_{\mathrm{I,I}}\right)^2}={}&
h_{\mathrm{I,I}}^{(2e)}\mathcal C_\alpha^{(0)}\mathcal C_\beta^{(0)}
+\sum_{\xi}\left[\mathbf h_{\mathrm{I,A}}^{(2e)}\right]_{\xi}
\left(\mathcal C_{\alpha,\xi}^{(1)}\mathcal C_\beta^{(0)}
+\mathcal C_\alpha^{(0)}\mathcal C_{\beta,\xi}^{(1)}\right)\\
&+\frac14\mathcal C_\beta^{(0)}\sum_{\xi\eta}(J_{\xi\eta}-K_{\xi\eta})\mathcal C_{\alpha,\xi\eta}^{(2)}
+\frac14\mathcal C_\alpha^{(0)}\sum_{\xi\eta}(J_{\xi\eta}-K_{\xi\eta})\mathcal C_{\beta,\xi\eta}^{(2)}
+\sum_{\xi\eta}\mathcal C_{\alpha,\xi}^{(1)}J_{\xi\eta}\mathcal C_{\beta,\eta}^{(1)} ,
\end{aligned}
\label{eq:manu-20}
\end{equation}
in which the five terms correspond to the inactive--inactive contribution, the inactive--residual contribution, the separate same-spin \(\alpha\alpha\) and \(\beta\beta\) residual contributions, and the opposite-spin residual Coulomb contribution. The factor \(1/4\) in each same-spin term follows from two-electron pair counting and the anti-symmetrization represented by the Coulomb-minus-exchange combination.

Taking \(\hat O_1\) as the electronic one-electron Hamiltonian gives \(H_{LR}^{(1e)}\equiv O_{LR}^{(1e)}\) in Eq.~\ref{eq:manu-17}. The complete Hamiltonian matrix element is \(H_{LR}=H_{LR}^{(1e)}+H_{LR}^{(2e)}+E_{NN}S_{LR}\), where \(E_{NN}\) is the nuclear--nuclear repulsion energy at the fixed aggregate geometry.

Equation~\ref{eq:manu-20} is the main working equation of AHPC-NOCI-F and highlights two computational features. First, all full-orbital-space one- and two-electron Hamiltonian contractions are performed once per MEBF pair, leaving only active-space cofactors and their contractions in the determinant-pair evaluation. Second, the same-spin second-order contributions require only scalar contractions, so the full second-cofactor tensor \(\mathcal C^{(2)}\) need not be constructed explicitly. Supporting derivations of AHPC are collected in Section~\ref*{si-sec:si-ahpc-derivation} of the SM.

Within a fixed MEBF pair, determinant pairs with the same left and right active-space orbital occupations in a spin channel share the same effective active-space overlap matrix and selected Hamiltonian coefficients. The corresponding quantities can therefore be evaluated once per unique single-spin occupation-string pair and reused in the CI assembly. This exact regrouping is detailed in Section~\ref*{si-sec:si-exact-reuse} of the SM. PDDC evaluates these quantities, as described in the next section.

\hypertarget{sec:manu-pddc}{%
\subsection{PDDC}\label{sec:manu-pddc}}

Complementary-cofactor formulations for nonorthogonal Slater-determinant matrix elements, including singular or zero-overlap cases, were established in previous works\cite{figari1985MP_cofactors,verbeek1991THEOCHEM_evaluation,burton2021JCP_gnme}. GronOR builds on the earlier GNOME (General Non-Orthogonal Matrix Element) program\cite{straatsma2022JCTC_gronor} and evaluates these cofactors after a corresponding-orbital transformation obtained by singular-value decomposition of the full occupied left/right orbital overlap matrix. Importantly, the number \(\omega\) of zero or numerically classified-zero corresponding overlaps determines the algebraic branch: for \(\omega=0\), regular formulas use determinant products and reciprocal corresponding-overlap factors; for \(\omega=1\) and \(\omega=2\), dedicated singular formulas use products of the surviving corresponding overlaps; for \(\omega\ge3\), the determinant and all first- and second-order cofactors vanish\cite{straatsma2020JCP_gronor,kathir2020JCTC_commonorb}. The nullity selection rule is summarized in Table~\ref{tab:manu-cofactor-nullity}. The conventional evaluation therefore proceeds through a corresponding-orbital transformation, nullity classification, and branch-specific cofactor formulas.

\begin{table}[htbp]
\centering
\caption{Nullity selection rule for complementary cofactors of the full $N\times N$ occupied spin-orbital overlap matrix $\mathbf X$, with $N\ge2$ the total electron number. ``Possible'' means that an individual cofactor may be zero or nonzero; at least one entry of the corresponding cofactor matrix or tensor is nonzero. The same rule applies to single-spin occupied overlap matrices and effective active-space overlap matrices of order at least two.}
\label{tab:manu-cofactor-nullity}
\begin{tabular}{@{}cccc@{}}
\toprule
$\omega=N-\operatorname{rank}(\mathbf X)$ & $\mathcal C^{(0)}$ & $\mathcal C^{(1)}$ & $\mathcal C^{(2)}$ \\
\midrule
0 & nonzero & possible & possible \\
1 & 0 & possible & possible \\
2 & 0 & 0 & possible \\
$\ge3$ & 0 & 0 & 0 \\
\bottomrule
\end{tabular}
\end{table}

Instead, in the present method, we use the PDDC method to evaluate exactly the derivatives of relevant determinants. After AHPC, each unique single-spin occupation-string pair requires the determinant, the first cofactors, and the contracted same-spin second-order scalar entering Eq.~\ref{eq:manu-20}. PDDC evaluates these quantities in two steps. A matrix-polynomial recurrence provides the determinant and its first cofactors; differentiation of the polynomial followed by direct contraction with the selected Hamiltonian coefficients provides the second-order scalar, without constructing the full second-cofactor tensor.

The first step evaluates \(\det\mathbf M\) and \(\operatorname{adj}(\mathbf M)\) through the Faddeev--LeVerrier/Newton recurrence\cite{hou1998SIREV_faddeev}, where \(\mathbf M\) is a general \(n\times n\) matrix with \(n\ge1\). Its elementary symmetric coefficients \(e_m\) and Newton matrices \(\mathbf N_m\) are determined by
\begin{equation}
\begin{aligned}
e_0&=1,\qquad \mathbf N_0=\mathbf I,\\
e_m&=\frac{1}{m}\operatorname{Tr}(\mathbf M\mathbf N_{m-1}),
\qquad m=1,\ldots,n,\\
\mathbf N_m&=e_m\mathbf I-\mathbf M\mathbf N_{m-1}\\
&=\sum_{\ell=0}^{m}(-1)^\ell e_{m-\ell}\mathbf M^\ell,
\qquad m=1,\ldots,n-1,\\
\det\mathbf M&=e_n,\qquad
\operatorname{adj}(\mathbf M)=\mathbf N_{n-1}.
\end{aligned}
\label{eq:manu-28}
\end{equation}

For the present NOCI calculation, applying the recurrence to \(\mathbf M=\mathbf X_{\mathrm{A,A}}^{\mathrm{eff}}\) from Eq.~\ref{eq:manu-11}, with \(n=n_{\mathrm A,\sigma}^{\mathrm{occ}}\), gives \(\mathcal C_\sigma^{(0)}=e_n\) and \(\mathcal C_\sigma^{(1)}=\mathbf N_{n-1}^{\mathrm T}\); the transpose follows the first-cofactor index convention in Eq.~\ref{eq:manu-7}. Equation~\ref{eq:manu-28} contains only matrix products, traces, additions, and divisions by positive integers and requires no matrix inversion. It applies to regular, near-singular, and singular effective active-space overlap matrices without requiring a numerical rank threshold to select specific formulas. This rank-uniformity makes the remaining small-matrix evaluation amenable to uniform batched evaluation. The characteristic-polynomial definition of \(e_m\) and the empty-matrix case are given in Section~\ref*{si-sec:si-pddc-polynomials} of the SM.

The second step evaluates the second derivative of the determinant contracted with a fixed four-index coefficient tensor. For a general matrix \(\mathbf M\), the required scalar is
\begin{equation}
\mathcal R^{(2)}(\mathbf M,\mathbf R)
\equiv
\sum_{ij,kl}
[\mathbf R]_{(i,j),(k,l)}
\frac{\partial^2\det\mathbf M}
{\partial M_{ij}\partial M_{kl}},
\label{eq:manu-26}
\end{equation}
where \(\mathbf R\) is held fixed during differentiation. This scalar can be obtained by differentiating the first-cofactor polynomial and contracting its derivatives directly with \(\mathbf R\).

For a matrix direction \(\mathbf E\), \(DF(\mathbf M)[\mathbf E]\) denotes the directional derivative of \(F\) along \(\mathbf E\). The identities required to differentiate the Newton polynomial are
\begin{equation}
D e_m(\mathbf M)[\mathbf E]
=\operatorname{Tr}(\mathbf N_{m-1}\mathbf E),
\qquad
D(\mathbf M^m)[\mathbf E]
=\sum_{\ell=0}^{m-1}
\mathbf M^\ell\mathbf E\mathbf M^{m-1-\ell},
\qquad m\ge1.
\label{eq:manu-30}
\end{equation}
Since the first-cofactor matrix is \((\operatorname{adj}\mathbf M)^{\mathrm T}=\mathbf N_{n-1}^{\mathrm T}\), its component derivatives give the second derivatives of \(\det\mathbf M\). Differentiating the Newton polynomial produces two types of terms, arising from the elementary symmetric coefficients and the matrix powers, respectively. Their contractions with \(\mathbf R\) are expressed through
\begin{equation}
\begin{aligned}
\mathscr B_{\mathbf R}(\mathbf U,\mathbf V)
&\equiv
\sum_{ij,kl}
[\mathbf R]_{(i,j),(k,l)}U_{ji}V_{lk},\\
\mathscr P_{\mathbf R}(\mathbf U,\mathbf V)
&\equiv
\sum_{ij,kl}
[\mathbf R]_{(i,j),(k,l)}U_{jk}V_{li},
\end{aligned}
\label{eq:manu-31}
\end{equation}
in which \(\mathbf U\) and \(\mathbf V\) are \(n\times n\) matrices from the polynomial construction. The first contraction collects the terms generated by differentiating \(e_m\), and the second collects those generated by differentiating \(\mathbf M^m\).

For the NOCI calculation, \(\mathbf M=\mathbf X_{\mathrm{A,A}}^{\mathrm{eff}}\) for the selected spin channel and \(n=n_{\mathrm A,\sigma}^{\mathrm{occ}}\). The coefficient tensor is selected from the fixed AHPC Coulomb-minus-exchange coefficients according to the occupied active-space orbital lists:
\begin{equation}
[\mathbf R_\sigma]_{(i,j),(k,l)}
\equiv
[\mathbf J_{\mathrm{A,A}}-\mathbf K_{\mathrm{A,A}}]
_{\xi_{ij}^{\sigma},\xi_{kl}^{\sigma}},
\label{eq:manu-29}
\end{equation}
where \(\xi_{ij}^{\sigma}=(t_i^\sigma,u_j^\sigma)\). Applying the polynomial derivatives and the two contractions above gives the same-spin second-order scalar required by Eq.~\ref{eq:manu-20}:
\begin{equation}
\begin{aligned}
\mathcal R_\sigma^{(2)}={}&
\sum_{m=0}^{n_{\mathrm A,\sigma}^{\mathrm{occ}}-2}
(-1)^m
\mathscr B_{\mathbf R_\sigma}\!\left(
(\mathbf X_{\mathrm{A,A}}^{\mathrm{eff}})^m,
\mathbf N_{n_{\mathrm A,\sigma}^{\mathrm{occ}}-2-m}
\right)\\
&+
\sum_{m=1}^{n_{\mathrm A,\sigma}^{\mathrm{occ}}-1}
(-1)^m e_{n_{\mathrm A,\sigma}^{\mathrm{occ}}-1-m}
\sum_{\ell=0}^{m-1}
\mathscr P_{\mathbf R_\sigma}\!\left(
(\mathbf X_{\mathrm{A,A}}^{\mathrm{eff}})^\ell,
(\mathbf X_{\mathrm{A,A}}^{\mathrm{eff}})^{m-1-\ell}
\right),
\qquad n_{\mathrm A,\sigma}^{\mathrm{occ}}\ge2,
\end{aligned}
\label{eq:manu-32}
\end{equation}
in which \(e_m\) and \(\mathbf N_m\) are evaluated for \(\mathbf X_{\mathrm{A,A}}^{\mathrm{eff}}\) in the selected spin channel using the recurrence above. The two sums arise from differentiating the elementary symmetric coefficients and the matrix powers, respectively; their limits follow from \(D e_0=0\) and \(D(\mathbf M^0)=0\). For \(n_{\mathrm A,\sigma}^{\mathrm{occ}}<2\), \(\mathcal R_\sigma^{(2)}=0\).

The resulting scalar supplies the same-spin second-order contribution to the AHPC Hamiltonian expression. Its evaluation can be organized through partial contractions with the required matrix powers, without constructing the complete second-cofactor tensor. Along with the determinant and its first cofactors obtained in the first step, it completes the PDDC evaluation. Component derivatives and index ordering are given in Section~\ref*{si-sec:si-pddc-component-derivatives} of the SM, together with the operation count and storage requirements in Section~\ref*{si-sec:si-cost-memory} of the SM.

\hypertarget{sec:manu-computational-details}{%
\section{COMPUTATIONAL DETAILS}\label{sec:manu-computational-details}}

Fragment multi-configurational states are generated with OpenMolcas 26.02\cite{aquilante2020JCP_openmolcas} following the established GronOR/NOCI-F workflow\cite{straatsma2020JCP_gronor,straatsma2024CCC_tutorial}, and the present AHPC-NOCI-F method is implemented in NOCI.jl (\url{https://github.com/zhangtengshuo/NOCI.jl}) in the Julia language\cite{bezanson2017SIREV_julia}. Unless explicitly noted, two-electron information is supplied as SEWARD Cholesky-decomposed ERIs, transformed to the CommonOrb representation, and contracted without constructing a complete four-index CommonOrb ERI tensor. For the benzene dimer, an additional calculation uses the same packed four-index CommonOrb integrals as the GronOR reference in order to separate the matrix-element formulation from the integral representation.

Four sets of calculations are used to evaluate AHPC-NOCI-F. The benzene dimer provides a comparison with GronOR for the complete NOCI overlap and Hamiltonian matrices. Controlled PDDC tests span well-conditioned, near-singular, and exactly rank-deficient selected effective active-space overlap matrices and are compared with an independent high-precision reference; PDDC times are examined for numbers of occupied active-space orbitals in one spin channel up to \(n_{\mathrm A,\sigma}^{\mathrm{occ}}=24\). The seven-state indolonaphthyridine (INDO) dimer provides a parallel-performance benchmark with the fixed molecular input data, while pentacene dimer and trimer calculations provide chemically representative multistate applications. The computational dimensions of the molecular systems are summarized in Table~\ref*{si-tab:si-production-dimensions} of the SM. Detailed geometries, fragment-state preparation, validation protocols, and system-specific integral settings are given in the SM.

The INDO dimer and pentacene calculations use Julia 1.12.6 on a single Gigabyte G292-Z20 server equipped with one AMD EPYC 7542 processor (32 physical cores), eight NVIDIA Tesla V100 GPUs, and 256~GB of memory. The laptop measurement uses the same software on a 12-core AMD Ryzen AI 9 HX 370 CPU with 32~GB of memory. CPU allocations refer to distinct physical cores, with one BLAS thread per process. NOCI solution time runs from initialization through the solution of the generalized eigenvalue problem. Full-process time also includes Julia startup, output and termination. The server timings reported for the INDO dimer in Section~\ref{sec:manu-performance-scaling} are full-process times, whereas the pentacene application times refer to the NOCI solution. Timing definitions, resource allocations, PDDC timing protocol, and stage-resolved measurements are reported in the SM.

For the INDO dimer and pentacene calculations, the CommonOrb threshold is \(10^{-5}\). The diagonal/off-diagonal CI coefficient-product screening thresholds are \(10^{-5}/10^{-5}\) for INDO dimer and the pentacene aggregates. Additional system-specific numerical parameters, including the integral-decomposition settings, are documented in the SM. The unshifted NOCI matrices are constructed from state-specific CASSCF fragment wave functions\cite{roos1980CP_casscf} within the common molecular electronic Hamiltonian. The pentacene application additionally uses fragment-level CASPT2 energy corrections, as described in Section~\ref*{si-sec:si-pentacene-caspt2-shifts} of the SM.

\hypertarget{sec:manu-results}{%
\section{RESULTS AND DISCUSSION}\label{sec:manu-results}}

\hypertarget{sec:manu-ahpc-validation}{%
\subsection{AHPC-NOCI-F}\label{sec:manu-ahpc-validation}}

We designed a symmetry-derived benzene-dimer benchmark system to provide a validation of AHPC-NOCI-F across different matrix-element magnitudes and rank-deficiency classes of the occupied-orbital overlap matrix. The five-state construction simultaneously produces diagonal, strongly and moderately nonzero, and numerically vanishing off-diagonal matrix elements, while its screened determinant pairs span all GronOR cofactor classes \(\omega=0,1,2,\geq3\). The two benzene fragments are stacked at an interplanar separation of 3.000~\AA, and the NOCI basis comprises the \(S_0S_0\), \(S_1S_0\), \(T_1T_1\), \(D^+D^-\), and \(D^-D^+\) MEBFs. GronOR provides the independent determinant-pair reference. Detailed wave-function preparation, OpenMolcas/GronOR settings, and the complete validation data are given in Section~\ref*{si-sec:si-benzene-validation} of the SM.

The 15 distinct MEBF pairs contain 2,811,766 retained Slater-determinant pairs under identical CI-coefficient screening settings of \(10^{-4}\), selected from 478,255,128 formal determinant pairs. The symmetry-derived wave functions make this a stringent rank-deficient test. With its corresponding-orbital singularity threshold of \(10^{-12}\), GronOR classifies 37,266, 137,134, 846,828, and 1,790,538 retained determinant pairs with \(\omega=0\), 1, 2, and \(\geq3\), respectively. Thus 98.7\% of the retained determinant pairs have rank-deficient occupied-orbital overlap matrices by this criterion. These \(\omega\) values refer to the full occupied-orbital overlap matrices. PDDC uses the same polynomial algorithm for the effective active-space overlap matrices at every rank.

The comparison separates matrix-element algebra from integral representation. In the first comparison, GronOR and AHPC-NOCI-F use the same packed four-index two-electron integrals in the 84-orbital CommonOrb basis, while using the same fragment wave functions, one-electron integrals, MEBFs, and screened determinant-pair domain. This comparison therefore changes the matrix-element formulation while holding the integral values fixed. In the second AHPC-NOCI-F calculation, the same NOCI problem is evaluated by direct contraction of CommonOrb-basis factors generated by Cholesky decomposition in SEWARD with the same settings used for the packed four-index data. The two AHPC calculations thus differ in how the two-electron integrals are represented and contracted.

\begin{table}[!htbp]
\centering
\caption{Representative unnormalized $S$ and $H$ matrix elements for the benzene-dimer validation.}
\label{tab:manu-gronor-validation}
\footnotesize
\setlength{\tabcolsep}{0.8pt}
\begin{tabular*}{\textwidth}{@{\extracolsep{\fill}}lrrrrrr@{}}
\toprule
& \multicolumn{2}{c}{\shortstack{GronOR\\(4-index ERIs)}}
& \multicolumn{2}{c}{\shortstack{AHPC-NOCI-F\\(4-index ERIs)}}
& \multicolumn{2}{c}{\shortstack{AHPC-NOCI-F\\(Cholesky ERIs)}} \\
\cmidrule(lr){2-3}\cmidrule(lr){4-5}\cmidrule(lr){6-7}
MEBF pair
& $S$ & $H$ ($E_{\mathrm h}$)
& $S$ & $H$ ($E_{\mathrm h}$)
& $S$ & $H$ ($E_{\mathrm h}$) \\
\midrule
$S_1S_0/S_1S_0$
& 0.8409942661 & -387.8543214286
& 0.8409942661 & -387.8543214286
& 0.8409942661 & -387.8543214267 \\
$S_1S_0/D^+D^-$
& 0.0776681252 & -35.8342644014
& 0.0776681252 & -35.8342644014
& 0.0776681252 & -35.8342644010 \\
$S_1S_0/D^-D^+$
& -0.0756906737 & 34.9224268961
& -0.0756906737 & 34.9224268961
& -0.0756906737 & 34.9224268961 \\
$S_1S_0/T_1T_1$
& 0.0000000000 & 0.0000000001
& 0.0000000000 & 0.0000000001
& 0.0000000000 & -0.0000000001 \\
$D^+D^-/D^-D^+$
& -0.0167105792 & 7.7129399803
& -0.0167105792 & 7.7129399803
& -0.0167105792 & 7.7129399803 \\
\bottomrule
\end{tabular*}
\end{table}

Table~\ref{tab:manu-gronor-validation} reports representative unnormalized matrix elements from all three calculations. The selected entries deliberately span a diagonal element, large and moderate nonzero off-diagonal elements, and a near-zero block. With the identical packed four-index ERIs, AHPC-NOCI-F reproduces the complete GronOR overlap matrix to \(4.8\times10^{-11}\), the Hamiltonian matrix to \(3.6\times10^{-9}\ E_{\mathrm h}\), and the five generalized-eigenvalue energies to \(3.3\times10^{-11}\ E_{\mathrm h}\). The direct Cholesky path retains agreement with GronOR at \(4.8\times10^{-11}\), \(3.6\times10^{-9}\ E_{\mathrm h}\), and \(2.2\times10^{-9}\ E_{\mathrm h}\), respectively. The two AHPC integral routes have identical overlap matrices; their Hamiltonian matrices and generalized eigenvalues differ by at most \(1.9\times10^{-9}\ E_{\mathrm h}\) and \(2.2\times10^{-9}\ E_{\mathrm h}\), respectively. These results show that AHPC-NOCI-F reproduces the GronOR reference to numerical precision, validating the combined use of active-space Hamiltonian precontraction, exact single-spin occupation-string-pair reuse, and the new rank-uniform cofactor evaluation within the complete NOCI calculation.

\hypertarget{sec:manu-pddc-accuracy-cost}{%
\subsection{PDDC}\label{sec:manu-pddc-accuracy-cost}}

Following the above AHPC-NOCI-F comparison with GronOR, here we test PDDC independently under the overlap conditions relevant to NOCI. Controlled effective active-space overlap matrices were chosen to cover well-conditioned, near-singular, and exactly rank-deficient cases, and the resulting determinant, first-cofactor, and contracted second-order quantities were compared with independent high-precision references. These tests change the number of occupied active-space orbitals in one spin channel from \(n_{\mathrm A,\sigma}^{\mathrm{occ}}=6\) to 24; the detailed constructions, reference procedures, and numerical tables are given in Section~\ref*{si-sec:si-pddc-validation-data} of the SM.

\begin{figure*}[!htbp]
\centering
\includegraphics[width=0.98\textwidth]{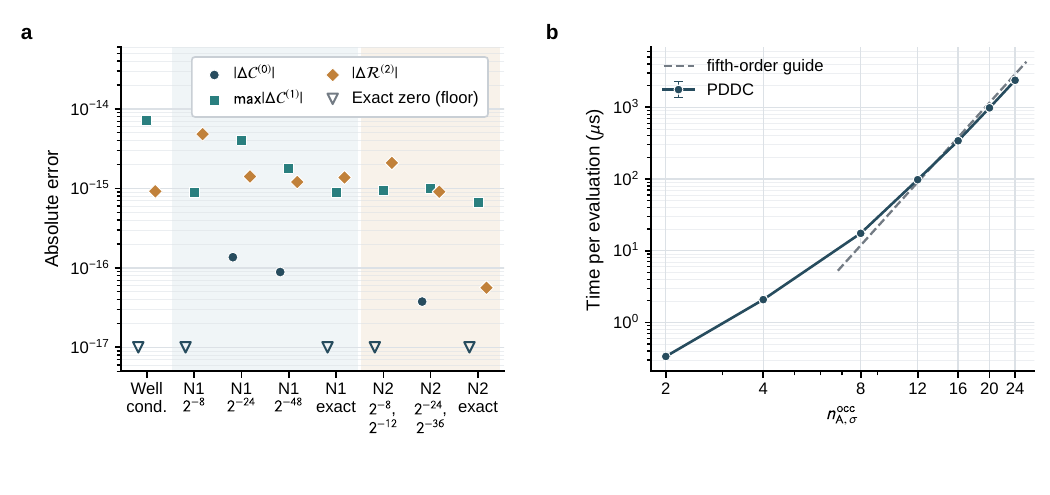}
\caption{Accuracy and computational cost of PDDC. (a) Absolute errors in the determinant, first cofactors, and contracted second-order scalar for eight controlled \(n_{\mathrm A,\sigma}^{\mathrm{occ}}=6\) test cases. N1 and N2 denote test families in which one or two diagonal entries of \(D\) in the \(LDU\) construction are reduced; the label \textit{exact} denotes entries set to zero. Exact-zero errors are plotted at \(10^{-17}\). (b) Median single-core time per evaluation versus the number of occupied active-space orbitals per spin channel, \(n_{\mathrm A,\sigma}^{\mathrm{occ}}\). Error bars show the range of five measurements, and the dashed curve gives a fifth-power visual guide. Test constructions and numerical data are given in Section~\ref*{si-sec:si-pddc-validation-data} of the SM.}
\label{fig:manu-pddc-validation-scaling}
\end{figure*}

Across the 28 controlled cases, the largest deviation among the tested quantities is \(2.53\times10^{-10}\), reached at the largest tested dimension. Panel a of Fig.~\ref{fig:manu-pddc-validation-scaling} summarizes the accuracy for the eight well-conditioned, near-singular, and exactly rank-deficient test cases with \(n_{\mathrm A,\sigma}^{\mathrm{occ}}=6\). These results show that PDDC supplies the cofactor information required by AHPC-NOCI-F using the same polynomial expressions at every rank.

The computational cost of the PDDC implementation used in the molecular calculations was assessed over \(n_{\mathrm A,\sigma}^{\mathrm{occ}}=2\)--24. On one AMD EPYC 7542 CPU core, the median time remains below \(2.4~\mathrm{ms}\) per PDDC evaluation even at the largest tested dimension. Panel b of Fig.~\ref{fig:manu-pddc-validation-scaling} shows the measured single-core timings. The dimension controlling the PDDC evaluation is the occupied active-space size in one spin channel, while AHPC has moved the contractions involving the large orbital and integral dimensions to the MEBF-pair level. Complete timing statistics together with the formal operation count and separate polynomial-workspace and coefficient-tensor storage requirements are reported in Sections~\ref*{si-sec:si-pddc-validation-data} and~\ref*{si-sec:si-cost-memory} of the SM.

\FloatBarrier

\hypertarget{sec:manu-performance-scaling}{%
\subsection{CPU/GPU Performance}\label{sec:manu-performance-scaling}}

To evaluate AHPC-NOCI-F on a chemically representative multistate problem, we use a seven-state indolonaphthyridine (INDO) dimer that was used as a benchmark in the GronOR study of Straatsma and co-workers\cite{straatsma2022JCTC_gronor}. The MEBFs include locally excited, charge-transfer, and singlet-coupled triplet-pair configurations relevant to singlet fission. The present calculation uses the CAS(8+8, 8+8) wave-function expansion as done in that benchmark: each neutral monomer contributes an active space of eight electrons in eight orbitals, while the cationic and anionic fragment states are described by CAS(7,8) and CAS(9,8), respectively (Section~\ref*{si-sec:si-performance-data} in the SM). With the present determinant-pair screening, 182,241,130 determinant pairs are retained for the 28 distinct MEBF-pair matrix elements. Server timings refer to the full NOCI process (Section~\ref*{si-sec:si-performance-data} in the SM).

\begin{figure}[!htbp]
\centering
\includegraphics[width=0.95\textwidth]{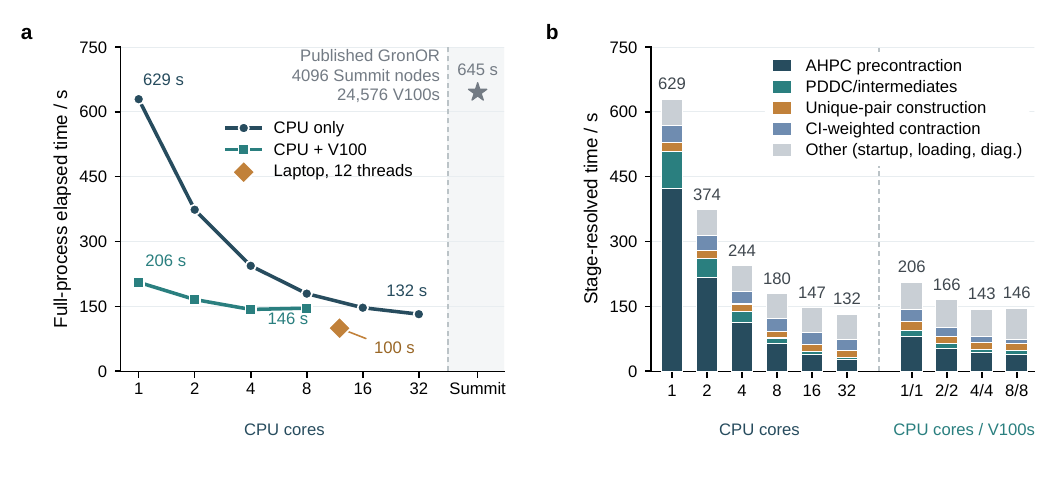}
\caption{Computational performance for the seven-state INDO dimer. (a) Wall times for CPU-only and equal-count CPU/V100 allocations on a single EPYC 7542 server. The diamond denotes the twelve-core laptop calculation, and the star denotes the published GronOR result on 4096 Summit nodes\cite{straatsma2022JCTC_gronor}. (b) Stage contributions to the full-process wall time; numbers above the bars give the totals. Timing definitions are provided in Section~\ref*{si-sec:si-performance-data} of the SM.}
\label{fig:manu-indo-performance}
\end{figure}

On the single EPYC 7542 server equipped with eight V100 GPUs, as described above, the complete NOCI run requires 629~s of full-process time using one physical CPU core (Fig.~\ref{fig:manu-indo-performance}). For the same molecular problem, i.e., the identical INDO dimer geometry, CAS(8+8, 8+8) wave-function expansion, and seven-state MEBFs, the published GronOR calculation required 645~s on 4096 Summit nodes with 24,576 V100 GPUs\cite{straatsma2022JCTC_gronor}. The comparison highlights the reduction in computing resources required for the same seven-state NOCI calculation (Section~\ref*{si-sec:si-performance-data} in the SM).

Strong scaling within AHPC-NOCI-F can be assessed directly with the INDO dimer input unchanged. Increasing the allocation from one to 32 physical CPU cores on the same node reduces the full-process time from 629 to 132~s. With eight CPU cores, adding eight V100 GPUs reduces the corresponding time from 180 to 146~s. The same INDO dimer calculation requires 100~s on a twelve-core laptop. Complete timings for all allocations, including the equal-count CPU/GPU series, are reported in Section~\ref*{si-sec:si-performance-data} of the SM; the peak host-process memory remains below 6.5~GiB throughout these calculations.

The stage-resolved timings show that MEBF-pair precontraction is the principal component benefiting from additional CPU resources. Its contribution decreases from 422~s on one core to 27~s on 32 cores, whereas construction of unique occupation-string pairs changes from 19 to 15~s and CI-weighted assembly from 41 to 26~s (panel b of Fig.~\ref{fig:manu-indo-performance} and Fig.~\ref*{si-fig:si-indo-stage-scaling} in the SM). Across the equal-count CPU/V100 series, increasing the allocation from one CPU core and one V100 to eight CPU cores and eight V100s lowers the full-process time from 206 to 146~s; over the same allocations, MEBF-pair precontraction decreases from 81 to 39~s and CI-weighted assembly from 29 to 11~s. An empirical fit of the six CPU-only NOCI-solution times to \(T(N_{\mathrm{core}})=c+a/N_{\mathrm{core}}\), with \(N_{\mathrm{core}}\) the number of physical CPU cores, gives \(c=74~\mathrm{s}\) (Fig.~\ref*{si-fig:si-indo-scaling-fit} in the SM). This fitted offset describes the time plateau approached over the measured allocations. As the MEBF-pair precontractions are reduced to a few tens of seconds, construction of unique occupation-string pairs and CI-weighted assembly account for an increasing fraction of the total elapsed time and limit further strong scaling for this benchmark. The extent to which repeated occupation patterns reduce the residual active-space cofactor work is examined next.

\FloatBarrier

\hypertarget{sec:manu-reuse-results}{%
\subsection{Occupation-String-Pair Reuse}\label{sec:manu-reuse-results}}

The exact reuse, as discussed in Section~\ref*{si-sec:si-exact-reuse} of the SM, reduces repeated cofactor evaluations within each MEBF pair. Each retained determinant pair contributes two occupation-string-pair occurrences, one in each spin channel. Within a fixed MEBF pair, repeated occurrences of the same occupation-string pair select the same effective active-space overlap matrix and require the same cofactors. These quantities are evaluated once for each unique occupation-string pair and reused throughout the screened determinant-pair sum.

\begin{figure}[!htbp]
\centering
\includegraphics[width=0.95\textwidth]{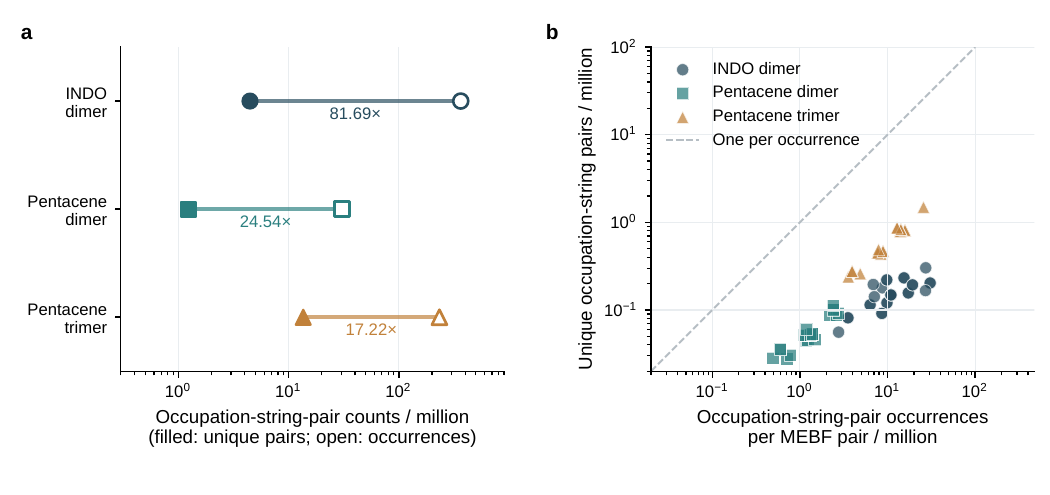}
\caption{Occupation-string-pair reuse in the INDO dimer and pentacene aggregates. (a) Total occurrence counts (open symbols) and unique-pair counts (filled symbols), summed over MEBF pairs; labels give the corresponding reductions in cofactor evaluations. (b) Counts for individual MEBF pairs. The dashed line denotes equal occurrence and unique-pair counts.}
\label{fig:manu-occupation-reuse}
\end{figure}

For each MEBF pair \((\mu,\nu)\), \(N_{\mathrm{SD\text{-}pair}}^{\mu\nu}\) is the number of determinant pairs retained after CI-product screening, and \(|\mathcal U^{\mu\nu}|\) counts the unique occupation-string pairs across the two spin channels, including any pairs shared between them. Pairs belonging to different MEBF pairs are counted separately because their orbital quantities and precontracted Hamiltonian coefficients differ. We quantify the reduction from one evaluation per occurrence to one per unique occupation-string pair by
\begin{equation}
R_{\mathrm{reuse}}=
\frac{2\sum_{\mu\ge\nu}N_{\mathrm{SD\text{-}pair}}^{\mu\nu}}
{\sum_{\mu\ge\nu}|\mathcal U^{\mu\nu}|}.
\label{eq:manu-33}
\end{equation}
This ratio measures the reduction in the number of evaluations; the total solution time also includes precontraction, construction of the unique-pair sets, and CI-weighted assembly. The factor of two counts the \(\alpha\)- and \(\beta\)-channel occupation-string-pair occurrences associated with each retained determinant pair. Matching pairs across the two channels share one PDDC evaluation under the spin-independent orbital and closed-shell inactive-space conditions used here; the precise sharing and counting rules are given in Section~\ref*{si-sec:si-exact-reuse} of the SM. Every screened determinant-pair contribution and its CI weight remains present in the final NOCI matrix element.

In the INDO dimer calculation, 182.24 million retained determinant pairs correspond to 364.48 million occupation-string-pair occurrences but only 4.46 million unique occupation-string pairs, giving \(R_{\mathrm{reuse}}=81.69\) (see panel a of Fig.~\ref{fig:manu-occupation-reuse}). The pentacene dimer and trimer retain 15.30 and 116.77 million determinant pairs and require 1.25 and 13.56 million unique occupation-string pairs, giving reuse factors of 24.54 and 17.22, respectively. Panel b of Fig.~\ref{fig:manu-occupation-reuse} further shows that the degree of reuse varies among individual MEBF pairs, whereas the system-level ratios aggregate the pair-specific counts, with effective active-space overlap matrices and their cofactors evaluated separately for each MEBF pair. Detailed spin-resolved and union unique-pair counts are given in Section~\ref*{si-sec:si-reuse-data} of the SM.

The number of unique occupation-string pairs characterizes the remaining cofactor evaluation workload and can be much smaller than the number of occupation-string-pair occurrences. With reuse applied, evaluation of all 4.46 million unique single-spin occupation-string pairs for the INDO dimer, together with construction of the required two-electron coefficient tensors, requires 86~s on one core and 5~s on 32 cores.

\FloatBarrier

\hypertarget{sec:manu-pentacene-applications}{%
\subsection{Preliminary Application to SF Couplings}\label{sec:manu-pentacene-applications}}

Extending SF calculations beyond a molecular pair brings additional electronic interactions into consideration, together with a substantial increase in the number of determinant pairs. Pentacene dimers and trimers provide a representative application in which AHPC-NOCI-F can resolve these interactions at different aggregate sizes. The solution time increases only 2.9-fold from the dimer to the trimer, despite a 7.6-fold increase in retained determinant pairs. This modest increase in solution time enables repeated coupling evaluations across molecular geometries, providing electronic-structure parameters for rate calculations and dynamics simulations. Both aggregates contain locally excited (LE), charge-transfer (CT), and overall singlet-coupled triplet-pair (TT) configurations. Here, we extend earlier studies at ground-state crystal geometries\cite{lopez2023JPCC_thermal,sousa2025JPCC_beyonddimer} using an \(S_1\)-optimized initially excited fragment and \(S_0\)-optimized remaining fragments.

\begin{figure}[!htbp]
\centering
\includegraphics[width=0.98\textwidth]{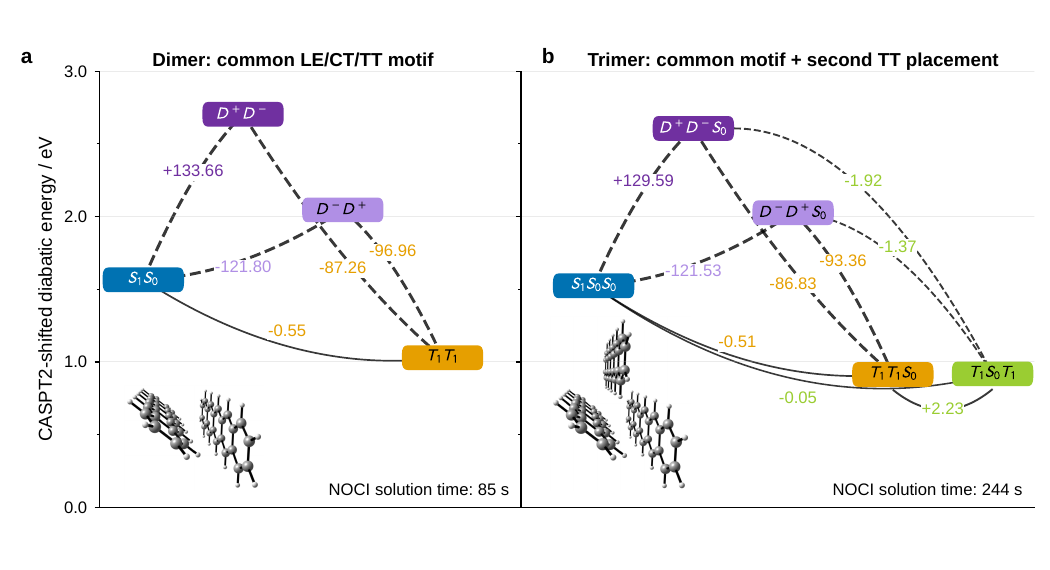}
\caption{LE/CT/TT state energies and couplings for the pentacene (a) dimer and (b) trimer. Vertical positions show CASPT2-shifted diabatic energies (eV); edge labels give signed pairwise couplings (meV). Dashed edges denote CT-connected couplings; solid edges denote direct LE--TT and TT--TT couplings.}
\label{fig:manu-pentacene-couplings}
\end{figure}

Fig.~\ref{fig:manu-pentacene-couplings} presents the LE/CT/TT state energies and couplings. Vertical positions use CASPT2-shifted diabatic energies, and edge labels give signed pairwise symmetrically orthogonalized couplings \(V_{\mu\nu}\) of Eq.~\ref{eq:manu-3}, evaluated with the shifted Hamiltonian. CASPT2 corrections, Hamiltonian and overlap matrices, and complete pairwise coupling matrices are given in Section~\ref*{si-sec:si-pentacene-data} of the SM\cite{sanchezmansilla2022PCCP_dynamic}.

For the dimer, the coupling magnitudes are \(0.55\)~meV for the direct \(S_1S_0\)--\(T_1T_1\) interaction, \(133.66\) and \(121.80\)~meV for the two \(S_1S_0\)--CT interactions, and \(87.26\) and \(96.96\)~meV for the corresponding CT--\(T_1T_1\) interactions. Previous NOCI-F calculations at ground-state crystal geometries gave direct couplings of \(1.76\) and \(0.025\)~meV with CASPT2-corrected energies\cite{lopez2023JPCC_thermal}, while Sousa et al. reported direct couplings of approximately \(0.13\)--\(1.66\)~meV across pentacene dimer/trimer contacts\cite{sousa2025JPCC_beyonddimer}. Thus, the direct coupling at the relaxed LE geometry remains close to values reported in the literature. The larger LE--CT and CT--triplet-pair values are individual pairwise couplings; the CT-dressed effective LE--triplet-pair coupling is a separate quantity involving the intermediate CT states.

The trimer retains the couplings between adjacent fragments and introduces the spatially separated \(T_1S_0T_1\) configuration. The direct \(S_1S_0S_0\)--\(T_1T_1S_0\) coupling has a magnitude of \(0.51\)~meV, whereas that to \(T_1S_0T_1\) has a magnitude of \(0.05\)~meV. The \(T_1T_1S_0\leftrightarrow T_1S_0T_1\) coupling magnitude is \(2.23\)~meV, within the \(0.13\)--\(3.85\)~meV range reported for triplet-pair interconversion in crystalline-pentacene trimers\cite{sousa2025JPCC_beyonddimer}. These results show weak direct LE--triplet-pair couplings in both aggregates, with much larger CT-connected matrix elements in the dimer. In the trimer, the coupling between adjacent and spatially separated triplet-pair configurations is larger than the direct LE coupling to the separated configuration.

Note that the dimer contains 15.30 million retained determinant pairs and reaches the complete NOCI solution in \(85\)~s, while the six-state trimer contains 116.77 million retained determinant pairs and requires \(244\)~s on the same node. Detailed occupation-string-pair counts are given in Section~\ref*{si-sec:si-reuse-data} of the SM.

\FloatBarrier

\hypertarget{sec:manu-conclusions}{%
\section{CONCLUSIONS}\label{sec:manu-conclusions}}

AHPC-NOCI-F significantly reduces the computational cost of evaluating multi-configurational NOCI matrix elements while preserving the established construction of MEBFs and the CommonOrb representation. AHPC performs the expensive orbital and integral contractions once per MEBF pair, producing fixed Hamiltonian coefficients that are reused across its determinant pairs. The remaining occupation-dependent work involves small effective active-space overlap matrices and the PDDC results needed to combine those coefficients.

PDDC evaluates the determinant and first-order cofactors using a matrix-polynomial recurrence and directly contracts the second-order cofactors with the same-spin Coulomb-minus-exchange coefficient tensor. Independent high-precision tests validate PDDC for regular, near-singular, and rank-deficient effective active-space overlap matrices. Exact occupation-string-pair reuse allows these quantities to be evaluated once per unique single-spin occupation-string pair while preserving all retained determinant-pair contributions to the CI sum. Cholesky-decomposed ERIs provide an efficient route to the AHPC coefficients without constructing the complete transformed four-index integral tensor.

With AHPC-NOCI-F, the complete seven-state NOCI calculation for the INDO dimer can be performed on modest computing resources. Upon extending the calculations from the pentacene dimer to the trimer, the NOCI solution time increases only moderately despite a several-fold increase in the number of retained determinant pairs. These advances pave the way for efficient multi-configurational NOCI calculations on larger molecular aggregates and systematic studies of how molecular packing influences electronic couplings relevant to electron and energy transfer.

\section*{SUPPLEMENTARY MATERIAL}

Symbols and abbreviations; construction of spin-adapted many-electron basis functions; supplementary derivations of AHPC, PDDC, and exact occupation-string-pair reuse; computational cost and memory analysis; benzene-dimer and PDDC validation data; CPU/GPU timings and occupation-string-pair counts; pentacene diabatic energies, CASPT2 corrections, Hamiltonian and overlap matrices, and electronic couplings; and molecular geometries and computational settings.

\section*{ACKNOWLEDGMENTS}
This work was supported by the National Natural Science Foundation of China (22503083, T.-S.Z.; 22595404 and 22233001, G.C.; 22138011, Y.-B.S.) and the Zhejiang Provincial Natural Science Foundation of China (LQ23B030009, T.-S.Z.). The authors gratefully acknowledge the GronOR development team for establishing the methodological framework and for releasing GronOR as open-source software. T.-S.Z. is especially grateful to members of the GronOR team for the generous direct assistance he received when first adopting NOCI-F for singlet-fission studies, including guidance on compiling and using the software.

\section*{Author Declarations}

\subsection*{Conflict of Interest}
The authors have no conflicts to disclose.

\subsection*{Author Contributions}
\textbf{Teng-Shuo Zhang:} Methodology; Formal analysis; Software; Writing.
\textbf{Yu Huang:} Validation; Review. 
\textbf{Dong-Yi Xiao:} Validation; Review.
\textbf{Chang-Le Wen:} Validation; Review.
\textbf{Yuan-Bin She:} Review.
\textbf{Wei-Hai Fang:} Review.
\textbf{Ganglong Cui:} Methodology; Formal analysis; Software; Writing.

\section*{Data Availability Statement}
The data supporting this study are available in the GitHub repository at \url{https://github.com/zhangtengshuo/ahpc-noci-f-data}.

\bibliographystyle{cjcp}
\bibliography{references}

\end{document}

% Generated by scripts/update_crossrefs.py. Do not edit by hand.
% Values are read from Manuscript.aux; only cross-document labels are mapped.

\expandafter\gdef\csname r@manu-eq:manu-1\endcsname{{1}{5}{}{}{}}
\expandafter\gdef\csname r@manu-eq:manu-10\endcsname{{10}{11}{}{}{}}
\expandafter\gdef\csname r@manu-eq:manu-11\endcsname{{11}{12}{}{}{}}
\expandafter\gdef\csname r@manu-eq:manu-12\endcsname{{12}{12}{}{}{}}
\expandafter\gdef\csname r@manu-eq:manu-13\endcsname{{13}{12}{}{}{}}
\expandafter\gdef\csname r@manu-eq:manu-14\endcsname{{14}{12}{}{}{}}
\expandafter\gdef\csname r@manu-eq:manu-15\endcsname{{15}{12}{}{}{}}
\expandafter\gdef\csname r@manu-eq:manu-17\endcsname{{16}{12}{}{}{}}
\expandafter\gdef\csname r@manu-eq:manu-18\endcsname{{17}{13}{}{}{}}
\expandafter\gdef\csname r@manu-eq:manu-19\endcsname{{19}{13}{}{}{}}
\expandafter\gdef\csname r@manu-eq:manu-2\endcsname{{2}{7}{}{}{}}
\expandafter\gdef\csname r@manu-eq:manu-20\endcsname{{20}{13}{}{}{}}
\expandafter\gdef\csname r@manu-eq:manu-26\endcsname{{22}{16}{}{}{}}
\expandafter\gdef\csname r@manu-eq:manu-28\endcsname{{21}{15}{}{}{}}
\expandafter\gdef\csname r@manu-eq:manu-29\endcsname{{25}{16}{}{}{}}
\expandafter\gdef\csname r@manu-eq:manu-3\endcsname{{3}{7}{}{}{}}
\expandafter\gdef\csname r@manu-eq:manu-30\endcsname{{23}{16}{}{}{}}
\expandafter\gdef\csname r@manu-eq:manu-31\endcsname{{24}{16}{}{}{}}
\expandafter\gdef\csname r@manu-eq:manu-32\endcsname{{26}{17}{}{}{}}
\expandafter\gdef\csname r@manu-eq:manu-33\endcsname{{27}{24}{}{}{}}
\expandafter\gdef\csname r@manu-eq:manu-4\endcsname{{4}{7}{}{}{}}
\expandafter\gdef\csname r@manu-eq:manu-5\endcsname{{5}{7}{}{}{}}
\expandafter\gdef\csname r@manu-eq:manu-7\endcsname{{7}{9}{}{}{}}
\expandafter\gdef\csname r@manu-eq:manu-8\endcsname{{8}{9}{}{}{}}
\expandafter\gdef\csname r@manu-eq:manu-9\endcsname{{9}{10}{}{}{}}
\expandafter\gdef\csname r@manu-eq:manu-cholesky-projections\endcsname{{18}{13}{}{}{}}
\expandafter\gdef\csname r@manu-fig:manu-indo-performance\endcsname{{3}{22}{}{}{}}
\expandafter\gdef\csname r@manu-fig:manu-pentacene-couplings\endcsname{{5}{26}{}{}{}}
\expandafter\gdef\csname r@manu-sec:manu-ahpc\endcsname{{II\,C}{8}{}{}{}}
\expandafter\gdef\csname r@manu-sec:manu-fragment-states\endcsname{{II\,A}{5}{}{}{}}
\expandafter\gdef\csname r@manu-sec:manu-pddc\endcsname{{II\,D}{14}{}{}{}}
\expandafter\gdef\csname r@manu-sec:manu-pddc-accuracy-cost\endcsname{{IV\,B}{20}{}{}{}}
\expandafter\gdef\csname r@manu-sec:manu-reuse-results\endcsname{{IV\,D}{23}{}{}{}}
\expandafter\gdef\csname r@manu-tab:manu-cofactor-nullity\endcsname{{II}{15}{}{}{}}
\expandafter\gdef\csname r@manu-tab:manu-gronor-validation\endcsname{{III}{20}{}{}{}}

\title{Supplementary Material for: Efficient Nonorthogonal Configuration Interaction via Active-Space Hamiltonian Precontraction and Polynomial Determinant-Derivative Contraction}
\author{Teng-Shuo Zhang}
\email{zhangts@zjut.edu.cn}
\affiliation{State Key Laboratory of Advanced Separation Membrane Materials, College of Chemical Engineering, Zhejiang University of Technology, Hangzhou, Zhejiang 310000, China}

\author{Yu Huang}
\affiliation{State Key Laboratory of Advanced Separation Membrane Materials, College of Chemical Engineering, Zhejiang University of Technology, Hangzhou, Zhejiang 310000, China}

\author{Dong-Yi Xiao}
\affiliation{Key Laboratory of Theoretical and Computational Photochemistry, Ministry of Education, College of Chemistry, Beijing Normal University, Beijing 100875, China}

\author{Chang-Le Wen}
\affiliation{State Key Laboratory of Advanced Separation Membrane Materials, College of Chemical Engineering, Zhejiang University of Technology, Hangzhou, Zhejiang 310000, China}

\author{Yuan-Bin She}
\affiliation{State Key Laboratory of Green Chemical Synthesis and Conversion Technology, College of Chemical Engineering, Zhejiang University of Technology, Hangzhou, Zhejiang 310000, China}

\author{Wei-Hai Fang}
\author{Ganglong Cui}
\email{ganglong.cui@bnu.edu.cn}
\affiliation{Key Laboratory of Theoretical and Computational Photochemistry, Ministry of Education, College of Chemistry, Beijing Normal University, Beijing 100875, China}

\maketitle

\setcounter{tocdepth}{2}
\tableofcontents
\clearpage

\hypertarget{sec:si-notation}{%
\section{Notation, Spin Coupling, and Phase Conventions}\label{sec:si-notation}}

\hypertarget{sec:si-notation-conventions}{%
\subsection{General Notation Conventions}\label{sec:si-notation-conventions}}

Throughout this Supplementary Material, \(\det\) denotes the mathematical matrix-determinant operator, whereas an unqualified determinant in prose denotes a many-electron Slater determinant. MEBFs are indexed by \(\mu,\nu\), and their constituent molecular Slater determinants by \(I,J\). For a given determinant pair we use \(|D_L\rangle\equiv|D_I^{(\mu)}\rangle\) and \(|D_R\rangle\equiv|D_J^{(\nu)}\rangle\). Roman \(\mathrm I\) and \(\mathrm A\) denote the inactive and active spaces. In occupied-overlap matrices, the active-space block contains only the active-space orbitals occupied in the selected determinant; the fixed spatial-orbital coefficient and overlap blocks span all active-space orbitals of the MEBF pair. The total number of left/right active-space orbital pairs \(n_\xi=n_{\mathrm A}^{\mathrm L}n_{\mathrm A}^{\mathrm R}\) is distinct from the number of occupied active-space orbitals in one spin channel \(n_{\mathrm A,\sigma}^{\mathrm{occ}}\), which is the order of the effective active-space overlap matrix \(\mathbf X_{\mathrm{A,A}}^{\mathrm{eff}}\) for the selected spin channel.

A single-spin occupation string records active-space orbital occupations in one spin channel, with 1 for occupied and 0 for unoccupied. Its occupied-orbital index list gives the occupied positions in canonical orbital order; for example, \(\texttt{1010}\) corresponds to \((1,3)\). An occupation-string pair comprises a left and a right single-spin string in the same spin channel, with the left/right order retained. Each retained determinant pair produces two occupation-string-pair occurrences. Repeated occurrences of the same pair within a fixed MEBF pair share one label and one evaluation. The labels \(\kappa\) and \(\lambda\) refer to pairs in the \(\alpha\) and \(\beta\) channels, respectively, and \(\rho\) is a generic pair label.

\hypertarget{sec:si-notation-symbols}{%
\subsection{Symbols and Abbreviations}\label{sec:si-notation-symbols}}

\setstretch{1.0}\small
\begin{longtable}{@{}l l@{}}
\caption{Notation and abbreviations used throughout this work.}\ArxivSaveLongtableLabel\\
\toprule
Symbol & Meaning \\
\midrule
\endfirsthead
\toprule
Symbol & Meaning \\
\midrule
\endhead
\midrule
\multicolumn{2}{r}{Continued on next page} \\
\endfoot
\bottomrule
\endlastfoot
\multicolumn{2}{@{}l}{\textit{Indices and state labels}} \\
\addlinespace[2pt]
\parbox[t]{0.22\textwidth}{\raggedright $f,g$} & \parbox[t]{0.70\textwidth}{\raggedright Fragment labels.} \\
\parbox[t]{0.22\textwidth}{\raggedright $a$} & \parbox[t]{0.70\textwidth}{\raggedright Independently optimized fragment electronic-state label in main-text Eq.~\ref*{manu-eq:manu-1}; \(a_\mu\) and \(b_\mu\) specify the fragment states used to construct MEBF \(\mu\).} \\
\parbox[t]{0.22\textwidth}{\raggedright $|\Psi_f^{(a)}\rangle$} & \parbox[t]{0.70\textwidth}{\raggedright Multi-configurational electronic state \(a\) of fragment \(f\).} \\
\parbox[t]{0.22\textwidth}{\raggedright $c_{I,f}^{(a)},|d_{I,f}^{(a)}\rangle$} & \parbox[t]{0.70\textwidth}{\raggedright CI coefficient and Slater determinant, respectively, in the fragment-state expansion of main-text Eq.~\ref*{manu-eq:manu-1}. The determinant index refers to the corresponding fragment-state expansion.} \\
\parbox[t]{0.22\textwidth}{\raggedright $\mu,\nu$} & \parbox[t]{0.70\textwidth}{\raggedright Bra and ket MEBF labels in \(H_{\mu\nu}\) and \(S_{\mu\nu}\); \((\mu,\nu)\) is an MEBF pair, including \(\mu=\nu\).} \\
\parbox[t]{0.22\textwidth}{\raggedright $|\Psi_\mu^{\mathrm{MEBF}}\rangle$} & \parbox[t]{0.70\textwidth}{\raggedright Many-electron basis function \(\mu\), constructed from antisymmetrized and, where required, spin-coupled fragment states.} \\
\parbox[t]{0.22\textwidth}{\raggedright $C_I^{(\mu)}$} & \parbox[t]{0.70\textwidth}{\raggedright CI coefficient of \(|D_I^{(\mu)}\rangle\) in the MEBF expansion of main-text Eq.~\ref*{manu-eq:manu-1}; distinct from the bold orbital-coefficient matrix \(\mathbf C\).} \\
\parbox[t]{0.22\textwidth}{\raggedright $I,J$} & \parbox[t]{0.70\textwidth}{\raggedright Capital italic determinant indices within MEBF expansions; for \((I,J)\in\mathcal E_{\mu\nu}\), \(I\) belongs to MEBF \(\mu\) and \(J\) to MEBF \(\nu\).} \\
\parbox[t]{0.22\textwidth}{\raggedright $|D_I^{(\mu)}\rangle$} & \parbox[t]{0.70\textwidth}{\raggedright Many-electron Slater-determinant wave function \(I\) in the expansion of MEBF \(\mu\); this explicit notation is used for CI expansion, screening, and assembly.} \\
\parbox[t]{0.22\textwidth}{\raggedright $i,j,k,l$} & \parbox[t]{0.70\textwidth}{\raggedright Lowercase orbital or matrix-entry indices; their index ranges are specified where they are introduced.} \\
\parbox[t]{0.22\textwidth}{\raggedright $p,q,r,s$} & \parbox[t]{0.70\textwidth}{\raggedright CommonOrb basis-function indices in the one- and two-electron contractions.} \\
\parbox[t]{0.22\textwidth}{\raggedright $t,u,v,w$} & \parbox[t]{0.70\textwidth}{\raggedright Active-space spatial-orbital indices used in the ordered left/right orbital-pair coordinates \(\xi=(t,u)\) and \(\eta=(v,w)\).} \\
\parbox[t]{0.22\textwidth}{\raggedright $L,R$; $|D_L\rangle,|D_R\rangle$} & \parbox[t]{0.70\textwidth}{\raggedright Labels for the left and right determinants. For a selected determinant pair, \(|D_L\rangle\equiv|D_I^{(\mu)}\rangle\) and \(|D_R\rangle\equiv|D_J^{(\nu)}\rangle\). The same \(L/R\) notation is retained for general two-determinant algebra when no particular MEBF indices are required.} \\
\parbox[t]{0.22\textwidth}{\raggedright $\sigma\in\{\alpha,\beta\}$} & \parbox[t]{0.70\textwidth}{\raggedright Spin-channel label.} \\
\parbox[t]{0.22\textwidth}{\raggedright \(\mathbf t_{\mathrm L}^{\sigma},\mathbf u_{\mathrm R}^{\sigma}\)} & \parbox[t]{0.70\textwidth}{\raggedright Occupied-orbital index lists for the left and right single-spin occupation strings, in canonical orbital order; their ordered pair specifies the rows and columns selected from \(\mathbf X_{\mathrm{A,A}}^{\mathrm{eff}}\).} \\
\parbox[t]{0.22\textwidth}{\raggedright $S,S_f,S_g$} & \parbox[t]{0.70\textwidth}{\raggedright Total-spin quantum numbers of the MEBF and fragments \(f,g\), respectively.} \\
\parbox[t]{0.22\textwidth}{\raggedright $M_S,M_{S,f},M_{S,g}$} & \parbox[t]{0.70\textwidth}{\raggedright Spin-projection quantum numbers of the MEBF and fragments \(f,g\), respectively; \(M_S=M_{S,f}+M_{S,g}\) for a contributing fragment product.} \\
\addlinespace[4pt]
\multicolumn{2}{@{}l}{\textit{Orbital coefficients, overlap matrices, and transition-density quantities}} \\
\addlinespace[2pt]
\parbox[t]{0.22\textwidth}{\raggedright $\mathrm I,\mathrm A$} & \parbox[t]{0.70\textwidth}{\raggedright Inactive and active spaces; \(\mathrm I\) is distinct from determinant index \(I\). In occupied-overlap matrices, \(\mathrm A\) covers only occupied active-space orbitals; in fixed spatial-orbital coefficient and overlap blocks, it covers all active-space orbitals.} \\
\parbox[t]{0.22\textwidth}{\raggedright $\mathbf C_{f,\mathrm{AO}}^{(a)},\mathbf C_f^{(a)}$} & \parbox[t]{0.70\textwidth}{\raggedright Original AO and retained CommonOrb coefficient matrices, respectively, for electronic state \(a\) of fragment \(f\). Columns label state-specific orbitals; rows label AOs or fragment CommonOrb functions. With both AO matrices embedded in the aggregate AO space, \(\mathbf C_f^{(a)}=(\mathbf Q_f^{\mathrm{CO}})^{\mathrm T}\mathbf S_{\mathrm{AO}}\mathbf C_{f,\mathrm{AO}}^{(a)}\); reconstruction is approximate when the retained span omits orbital components.} \\
\parbox[t]{0.22\textwidth}{\raggedright $\mathbf C$} & \parbox[t]{0.70\textwidth}{\raggedright State-specific MEBF spatial-orbital coefficient matrix in the aggregate CommonOrb representation, assembled from the selected fragment-state matrices. Rows label CommonOrb functions and columns label inactive spatial orbitals and active-space orbitals; superscripts \(\mathrm L,\mathrm R\) identify the two sides of an MEBF pair.} \\
\parbox[t]{0.22\textwidth}{\raggedright $\mathbf Q_f^{\mathrm{CO}}$} & \parbox[t]{0.70\textwidth}{\raggedright AO coefficient matrix of the retained common representation basis for fragment \(f\); its columns are orthonormal under \(\mathbf S_{\mathrm{AO}}\), as defined in main-text Eq.~\ref*{manu-eq:manu-5}.} \\
\parbox[t]{0.22\textwidth}{\raggedright $\mathbf Q^{\mathrm{CO}}$} & \parbox[t]{0.70\textwidth}{\raggedright Aggregate CommonOrb basis matrix, formed by concatenating the fragment matrices \([\mathbf Q_f^{\mathrm{CO}}\;\mathbf Q_g^{\mathrm{CO}}\;\cdots]\) in the aggregate AO space; interfragment overlaps are retained.} \\
\parbox[t]{0.22\textwidth}{\raggedright $n_{\mathrm{orb}}$} & \parbox[t]{0.70\textwidth}{\raggedright Total number of retained CommonOrb basis functions for the aggregate; the row dimension of the orbital-coefficient matrix \(\mathbf C\).} \\
\parbox[t]{0.22\textwidth}{\raggedright $\mathbf S_{\mathrm{AO}},\mathbf S_{\mathrm{CO}}$} & \parbox[t]{0.70\textwidth}{\raggedright AO and CommonOrb one-particle overlap matrices, respectively, with \(\mathbf S_{\mathrm{CO}}=(\mathbf Q^{\mathrm{CO}})^{\mathrm T}\mathbf S_{\mathrm{AO}}\mathbf Q^{\mathrm{CO}}\). The CommonOrb overlap has identity diagonal fragment blocks and generally nonzero interfragment blocks.} \\
\parbox[t]{0.22\textwidth}{\raggedright $\mathbf X$} & \parbox[t]{0.70\textwidth}{\raggedright Numerical \(N\times N\) overlap matrix between the occupied spin orbitals of the full left/right Slater-determinant pair; \(N=N_\alpha+N_\beta\). The spatial-orbital factors in its entries are evaluated with the CommonOrb overlap matrix \(\mathbf S_{\mathrm{CO}}\).} \\
\parbox[t]{0.22\textwidth}{\raggedright $\det\mathbf X$} & \parbox[t]{0.70\textwidth}{\raggedright Scalar overlap of the full determinant pair, \(\det\mathbf X=S_{LR}=\langle D_L|D_R\rangle\).} \\
\parbox[t]{0.22\textwidth}{\raggedright $\mathbf S=[S_{\mu\nu}]$} & \parbox[t]{0.70\textwidth}{\raggedright Many-electron overlap matrix in the MEBF basis; its entries are CI-weighted sums of determinant-pair overlaps.} \\
\parbox[t]{0.22\textwidth}{\raggedright $\mathbf H=[H_{\mu\nu}]$} & \parbox[t]{0.70\textwidth}{\raggedright NOCI Hamiltonian matrix in the MEBF basis.} \\
\parbox[t]{0.22\textwidth}{\raggedright $E_k,\mathbf v_k$} & \parbox[t]{0.70\textwidth}{\raggedright NOCI energy and MEBF-basis expansion vector of root \(k\), satisfying \(\mathbf H\mathbf v_k=E_k\mathbf S\mathbf v_k\) in main-text Eq.~\ref*{manu-eq:manu-2}.} \\
\parbox[t]{0.22\textwidth}{\raggedright $V_{\mu\nu}$} & \parbox[t]{0.70\textwidth}{\raggedright Two-state diabatic coupling obtained from the individually normalized MEBF Hamiltonian and overlap matrices using main-text Eq.~\ref*{manu-eq:manu-3}.} \\
\parbox[t]{0.22\textwidth}{\raggedright $\mathbf X_\sigma$} & \parbox[t]{0.70\textwidth}{\raggedright \(N_\sigma\times N_\sigma\) overlap matrix between the spatial orbitals occupied in spin channel \(\sigma\), including inactive and occupied active-space orbitals. In spin-grouped ordering, \(\mathbf X=\operatorname{diag}(\mathbf X_\alpha,\mathbf X_\beta)\).} \\
\parbox[t]{0.22\textwidth}{\raggedright $N,N_\sigma,n_{\mathrm I}$} & \parbox[t]{0.70\textwidth}{\raggedright Total electron number, electron number in spin channel \(\sigma\), and number of doubly occupied inactive spatial orbitals on each side, respectively; \(N=N_\alpha+N_\beta\) and \(N_\sigma=n_{\mathrm I}+n_{\mathrm A,\sigma}^{\mathrm{occ}}\).} \\
\parbox[t]{0.22\textwidth}{\raggedright $\mathbf X_{\mathrm{sp}}$} & \parbox[t]{0.70\textwidth}{\raggedright Shared spatial-orbital overlap matrix used in the implementation, containing all inactive and active-space orbitals of a fixed MEBF pair before occupation selection; its four blocks are shown in Eq.~\ref{eq:si-shared-spatial-schur}. Its dimensions are \((n_{\mathrm I}+n_{\mathrm A}^{\mathrm L})\times(n_{\mathrm I}+n_{\mathrm A}^{\mathrm R})\).} \\
\parbox[t]{0.22\textwidth}{\raggedright $\mathbf X_{\mathrm{I,I}}$} & \parbox[t]{0.70\textwidth}{\raggedright \(n_{\mathrm I}\times n_{\mathrm I}\) overlap matrix between left and right inactive spatial orbitals; common to the \(\alpha\) and \(\beta\) channels. Its nonsingularity and conditioning are checked before LU solves, with one factorization per MEBF pair. Left and right orbital sets may differ.} \\
\parbox[t]{0.22\textwidth}{\raggedright $\mathbf X_{\mathrm{I,A}},\mathbf X_{\mathrm{A,I}}$} & \parbox[t]{0.70\textwidth}{\raggedright Mixed inactive/active-space overlap blocks. In the occupied single-spin reduction of main-text Eq.~\ref*{manu-eq:manu-9}, the active-space indices are selected by the orbital occupations and the spin-channel index is suppressed. In the shared spatial-orbital construction of Eq.~\ref{eq:si-shared-spatial-schur}, they span the complete left or right active space.} \\
\parbox[t]{0.22\textwidth}{\raggedright $\mathbf X_{\mathrm{A,A}}$} & \parbox[t]{0.70\textwidth}{\raggedright Overlap block between the left and right active spaces before inactive-block elimination. In main-text Eq.~\ref*{manu-eq:manu-9}, it is the \(n_{\mathrm A,\sigma}^{\mathrm{occ}}\times n_{\mathrm A,\sigma}^{\mathrm{occ}}\) occupied block of \(\mathbf X_\sigma\). In Eq.~\ref{eq:si-shared-spatial-schur}, it spans all active-space orbitals, has dimensions \(n_{\mathrm A}^{\mathrm L}\times n_{\mathrm A}^{\mathrm R}\), and may be rectangular.} \\
\parbox[t]{0.22\textwidth}{\raggedright $\mathbf X_{\mathrm{A,A}}^{\mathrm{eff}}$} & \parbox[t]{0.70\textwidth}{\raggedright Effective active-space overlap matrix obtained as the Schur complement of \(\mathbf X_{\mathrm{I,I}}\). In main-text Eqs.~\ref*{manu-eq:manu-9} and~\ref*{manu-eq:manu-11}, it contains the occupied active-space orbitals of the selected spin channel and has order \(n_{\mathrm A,\sigma}^{\mathrm{occ}}\). In the shared spatial-orbital construction of Eq.~\ref{eq:si-shared-spatial-schur}, it spans all active-space orbitals of the left and right MEBFs and may be rectangular; occupied rows and columns are then selected with \(\mathbf t_{\mathrm L}^{\sigma}\) and \(\mathbf u_{\mathrm R}^{\sigma}\). The spin-channel index is omitted consistently with the other block matrices.} \\
\parbox[t]{0.22\textwidth}{\raggedright $\mathbf C_{\mathrm A}^{\mathrm{L,res}},\mathbf C_{\mathrm A}^{\mathrm{R,res}}$} & \parbox[t]{0.70\textwidth}{\raggedright Coefficient matrices of the residual orbitals obtained from all active-space orbitals by subtracting inactive-mediated components, as defined in main-text Eq.~\ref*{manu-eq:manu-10}.} \\
\parbox[t]{0.22\textwidth}{\raggedright $\mathbf C_{\mathrm A,\sigma}^{\mathrm{L,res}},\mathbf C_{\mathrm A,\sigma}^{\mathrm{R,res}}$} & \parbox[t]{0.70\textwidth}{\raggedright Columns selected from those residual coefficient matrices by the occupied active-space orbital lists of spin channel \(\sigma\).} \\
\parbox[t]{0.22\textwidth}{\raggedright $\mathbf c_t^{\mathrm{L,res}},\mathbf c_u^{\mathrm{R,res}}$} & \parbox[t]{0.70\textwidth}{\raggedright Individual columns of the residual orbital coefficient matrices; used to form \(\mathbf B_\xi\), with \(\xi=(t,u)\).} \\
\parbox[t]{0.22\textwidth}{\raggedright $S_{LR}$} & \parbox[t]{0.70\textwidth}{\raggedright Total many-electron overlap of the current left/right Slater-determinant pair, \(\langle D_L|D_R\rangle\).} \\
\parbox[t]{0.22\textwidth}{\raggedright $\bar{\mathbf H},\bar{\mathbf S}$} & \parbox[t]{0.70\textwidth}{\raggedright Hamiltonian and overlap matrices after normalization by the individual MEBF norms.} \\
\parbox[t]{0.22\textwidth}{\raggedright $\mathbf T$} & \parbox[t]{0.70\textwidth}{\raggedright Symmetric L\"owdin orthogonalization matrix for the normalized MEBF basis, \(\mathbf T=\bar{\mathbf S}^{-1/2}\), used in Eq.~\ref{eq:si-S44}.} \\
\parbox[t]{0.22\textwidth}{\raggedright $\widetilde{\mathbf H}$} & \parbox[t]{0.70\textwidth}{\raggedright Full-state L\"owdin-orthogonalized Hamiltonian, $\bar{\mathbf S}^{-1/2}\bar{\mathbf H}\bar{\mathbf S}^{-1/2}$.} \\
\parbox[t]{0.22\textwidth}{\raggedright $\mathbf P_{\mathrm I}$} & \parbox[t]{0.70\textwidth}{\raggedright MEBF-pair-fixed coefficient matrix of the overlap-normalized inactive transition density in the nonorthogonal CommonOrb basis. It is generally non-Hermitian.} \\
\parbox[t]{0.22\textwidth}{\raggedright $\mathbf B_\xi$} & \parbox[t]{0.70\textwidth}{\raggedright Fixed outer-product matrix \(\mathbf B_\xi=\mathbf c_t^{\mathrm{L,res}}(\mathbf c_u^{\mathrm{R,res}})^{\mathrm T}\), with \(\xi=(t,u)\); dimension \(n_{\mathrm{orb}}\times n_{\mathrm{orb}}\) in CommonOrb coefficient space. It provides a fixed matrix for the cofactor-weighted expansion of the residual-orbital contribution to the one-particle transition density.} \\
\parbox[t]{0.22\textwidth}{\raggedright $\xi,\eta$} & \parbox[t]{0.70\textwidth}{\raggedright Composite active-space orbital-pair coordinates, each representing an ordered left/right active-space orbital pair.} \\
\parbox[t]{0.22\textwidth}{\raggedright $n_{\mathrm A}^{\mathrm L},n_{\mathrm A}^{\mathrm R}$} & \parbox[t]{0.70\textwidth}{\raggedright Numbers of all active-space orbitals of the left and right MEBFs, respectively.} \\
\parbox[t]{0.22\textwidth}{\raggedright $n_\xi$} & \parbox[t]{0.70\textwidth}{\raggedright Number of ordered left/right active-space orbital pairs, \(n_\xi=n_{\mathrm A}^{\mathrm L}n_{\mathrm A}^{\mathrm R}\).} \\
\parbox[t]{0.22\textwidth}{\raggedright $n_{\mathrm A,\sigma}^{\mathrm{occ}}$} & \parbox[t]{0.70\textwidth}{\raggedright Number of occupied active-space orbitals in one spin channel of one selected single-spin occupation-string pair, defined by \(n_{\mathrm A,\sigma}^{\mathrm{occ}}\equiv|\mathbf t_{\mathrm L}^{\sigma}|=|\mathbf u_{\mathrm R}^{\sigma}|\); equivalently, the order of the occupation-selected \(\mathbf X_{\mathrm{A,A}}^{\mathrm{eff}}\). It is distinct from the numbers of all active-space orbitals on the left and right \(n_{\mathrm A}^{\mathrm L},n_{\mathrm A}^{\mathrm R}\) and from \(n_\xi\).} \\
\parbox[t]{0.22\textwidth}{\raggedright $n_{\mathrm A,\rho}^{\mathrm{occ}}$} & \parbox[t]{0.70\textwidth}{\raggedright Number of occupied active-space orbitals in the unique occupation-string pair labeled by \(\rho\); the pair-resolved counterpart of \(n_{\mathrm A,\sigma}^{\mathrm{occ}}\) used in the reuse and PDDC cost estimates.} \\
\addlinespace[4pt]
\multicolumn{2}{@{}l}{\textit{Hamiltonian and Cholesky quantities}} \\
\addlinespace[2pt]
\parbox[t]{0.22\textwidth}{\raggedright $J[\boldsymbol\Theta,\boldsymbol\Pi]$, $K[\boldsymbol\Theta,\boldsymbol\Pi]$} & \parbox[t]{0.70\textwidth}{\raggedright Coulomb and exchange contractions of two one-particle coefficient matrices.} \\
\parbox[t]{0.22\textwidth}{\raggedright $\mathbf o$} & \parbox[t]{0.70\textwidth}{\raggedright CommonOrb-basis matrix of a spin-independent one-electron operator.} \\
\parbox[t]{0.22\textwidth}{\raggedright $o_{\mathrm I},o_\xi$} & \parbox[t]{0.70\textwidth}{\raggedright Fixed inactive and residual-orbital one-electron coefficients obtained by contracting \(\mathbf o\) with \(\mathbf P_{\mathrm I}\) and \(\mathbf B_\xi\), respectively, in main-text Eq.~\ref*{manu-eq:manu-14}.} \\
\parbox[t]{0.22\textwidth}{\raggedright $J_{\mathrm{I,I}},K_{\mathrm{I,I}}$} & \parbox[t]{0.70\textwidth}{\raggedright Fixed inactive--inactive Coulomb and exchange scalars in main-text Eq.~\ref*{manu-eq:manu-18}.} \\
\parbox[t]{0.22\textwidth}{\raggedright $\mathbf J_{\mathrm{I,A}},\mathbf K_{\mathrm{I,A}}$} & \parbox[t]{0.70\textwidth}{\raggedright Fixed inactive--residual Coulomb and exchange coefficient vectors indexed by \(\xi\).} \\
\parbox[t]{0.22\textwidth}{\raggedright $\mathbf J_{\mathrm{A,A}},\mathbf K_{\mathrm{A,A}}$} & \parbox[t]{0.70\textwidth}{\raggedright Fixed residual--residual Coulomb and exchange coefficient matrices, with entries \(J_{\xi\eta}\) and \(K_{\xi\eta}\), spanning all left/right active-space orbital pairs.} \\
\parbox[t]{0.22\textwidth}{\raggedright $h_{\mathrm{I,I}}^{(2e)},\mathbf h_{\mathrm{I,A}}^{(2e)}$} & \parbox[t]{0.70\textwidth}{\raggedright Inactive--inactive and inactive--residual two-electron coefficients formed as \(2J-K\) in main-text Eq.~\ref*{manu-eq:manu-19}.} \\
\parbox[t]{0.22\textwidth}{\raggedright $\mathbf L^P$} & \parbox[t]{0.70\textwidth}{\raggedright Transformed Cholesky factor in the retained CommonOrb representation.} \\
\parbox[t]{0.22\textwidth}{\raggedright $P$, $N_{\mathrm{Chol}}$} & \parbox[t]{0.70\textwidth}{\raggedright Cholesky-vector index and number of retained Cholesky vectors.} \\
\parbox[t]{0.22\textwidth}{\raggedright $Z_P[\boldsymbol\Theta]$} & \parbox[t]{0.70\textwidth}{\raggedright Scalar contraction of a one-particle coefficient matrix \(\boldsymbol\Theta\) with the \(P\)th Cholesky factor.} \\
\parbox[t]{0.22\textwidth}{\raggedright $Z_P^{\mathrm I},Z_{P\xi}$} & \parbox[t]{0.70\textwidth}{\raggedright Cholesky-vector projections of \(\mathbf P_{\mathrm I}\) and \(\mathbf B_\xi\), respectively, defined in main-text Eq.~\ref*{manu-eq:manu-cholesky-projections}.} \\
\parbox[t]{0.22\textwidth}{\raggedright $E_{NN}$} & \parbox[t]{0.70\textwidth}{\raggedright Nuclear--nuclear repulsion energy for the fixed nuclear geometry.} \\
\addlinespace[4pt]
\multicolumn{2}{@{}l}{\textit{Screening, unique pairs, and reuse}} \\
\addlinespace[2pt]
\parbox[t]{0.22\textwidth}{\raggedright $N_{\mathrm{SD}}$} & \parbox[t]{0.70\textwidth}{\raggedright Retained Slater-determinant count; \(N_{\mathrm{SD},f}^{(a)}\) counts determinants in a fragment-state expansion and \(N_{\mathrm{SD},\mu}\) in an MEBF expansion, as in main-text Eq.~\ref*{manu-eq:manu-1}.} \\
\parbox[t]{0.22\textwidth}{\raggedright $N_{\mathrm{SD\text{-}pair}}$} & \parbox[t]{0.70\textwidth}{\raggedright Retained Slater-determinant-pair count. For MEBF pair \((\mu,\nu)\), \(N_{\mathrm{SD\text{-}pair}}^{\mu\nu}=|\mathcal E_{\mu\nu}|\) after CI-product screening.} \\
\parbox[t]{0.22\textwidth}{\raggedright $\tau_{\mathrm{CO}}$} & \parbox[t]{0.70\textwidth}{\raggedright Common-orbital linear-dependence threshold.} \\
\parbox[t]{0.22\textwidth}{\raggedright $\tau_{\mathrm{SD\text{-}pair}}$} & \parbox[t]{0.70\textwidth}{\raggedright CI-coefficient-product screening threshold for retained determinant pairs; superscripts \(\mathrm{diag}\) and \(\mathrm{off}\) distinguish diagonal and off-diagonal MEBF blocks.} \\
\parbox[t]{0.22\textwidth}{\raggedright $\mathcal E_{\mu\nu}$} & \parbox[t]{0.70\textwidth}{\raggedright Set of determinant pairs retained after screening for MEBF pair \((\mu,\nu)\).} \\
\parbox[t]{0.22\textwidth}{\raggedright $\mathcal U_\alpha,\mathcal U_\beta,\mathcal U$} & \parbox[t]{0.70\textwidth}{\raggedright Sets of labels of unique occupation-string pairs in the \(\alpha\) and \(\beta\) channels, and their union, within one fixed MEBF pair.} \\
\parbox[t]{0.22\textwidth}{\raggedright $\kappa,\lambda,\rho$} & \parbox[t]{0.70\textwidth}{\raggedright Occupation-string-pair labels: \(\kappa\in\mathcal U_\alpha\), \(\lambda\in\mathcal U_\beta\), and generic \(\rho\in\mathcal U\).} \\
\parbox[t]{0.22\textwidth}{\raggedright $\mathbf W$} & \parbox[t]{0.70\textwidth}{\raggedright Aggregated CI-weight matrix indexed by the \(\alpha\) pair label \(\kappa\) and \(\beta\) pair label \(\lambda\); each entry sums the retained CI coefficient products weighted by their fermionic signs and symmetry multiplicities.} \\
\parbox[t]{0.22\textwidth}{\raggedright $R_{\mathrm{reuse}}$} & \parbox[t]{0.70\textwidth}{\raggedright Ratio of occupation-string-pair occurrences to evaluations of unique occupation-string pairs. Main-text Eq.~\ref*{manu-eq:manu-33} sums over MEBF pairs; \(R_{\mathrm{reuse}}^{\mu\nu}\) is the corresponding factor for one MEBF pair, and \(R_{\mathrm{reuse}}^{\mathrm{eval}}\) denotes the evaluation-count factor in the validation data.} \\
\addlinespace[4pt]
\multicolumn{2}{@{}l}{\textit{PDDC quantities}} \\
\addlinespace[2pt]
\parbox[t]{0.22\textwidth}{\raggedright $\mathcal C^{(0/1/2)}$} & \parbox[t]{0.70\textwidth}{\raggedright Zeroth-, first-, and second-order complementary cofactors of a specified square matrix: \(\mathcal C^{(0)}(\mathbf M)=\det\mathbf M\), with \(\mathcal C^{(1)}\) and \(\mathcal C^{(2)}\) its first and second entry derivatives, as in main-text Eq.~\ref*{manu-eq:manu-7}.} \\
\parbox[t]{0.22\textwidth}{\raggedright $\mathcal C_\sigma^{(0/1/2)}$} & \parbox[t]{0.70\textwidth}{\raggedright Complementary cofactors of the occupation-selected effective active-space overlap matrix \(\mathbf X_{\mathrm{A,A}}^{\mathrm{eff}}\), defined in main-text Eq.~\ref*{manu-eq:manu-11}.} \\
\parbox[t]{0.22\textwidth}{\raggedright $\mathcal C_{\sigma,\xi}^{(1)},\mathcal C_{\sigma,\xi\eta}^{(2)}$} & \parbox[t]{0.70\textwidth}{\raggedright First- and second-cofactor entries embedded into complete active-space orbital-pair coordinates by main-text Eq.~\ref*{manu-eq:manu-15}; entries at unselected coordinates are zero.} \\
\parbox[t]{0.22\textwidth}{\raggedright $\mathcal C_\rho^{(0)},\mathcal C_\rho^{(1)}$} & \parbox[t]{0.70\textwidth}{\raggedright Determinant value and first-cofactor matrix associated with the selected effective active-space overlap for occupation-string pair \(\rho\). They are the same quantities as \(\mathcal C_\sigma^{(0)}\) and \(\mathcal C_\sigma^{(1)}\), with a unique-pair label replacing the spin-channel label in the reuse description.} \\
\parbox[t]{0.22\textwidth}{\raggedright $\mathcal C_{\rho,\xi}^{(1)}$} & \parbox[t]{0.70\textwidth}{\raggedright First-cofactor entries for pair \(\rho\), embedded using main-text Eq.~\ref*{manu-eq:manu-15}; unselected coordinates are zero. They form an \(n_\xi\)-component vector for contraction with the fixed coefficients.} \\
\parbox[t]{0.22\textwidth}{\raggedright $\omega$} & \parbox[t]{0.70\textwidth}{\raggedright Nullity of an overlap matrix; the GronOR validation statistics use the reported singularity threshold to classify corresponding overlaps as zero. The cofactor selection rule is summarized in main-text Table~\ref*{manu-tab:manu-cofactor-nullity}.} \\
\parbox[t]{0.22\textwidth}{\raggedright $\mathbf R_\sigma$} & \parbox[t]{0.70\textwidth}{\raggedright Same-spin Coulomb-minus-exchange coefficient tensor selected from \(\mathbf J_{\mathrm{A,A}}-\mathbf K_{\mathrm{A,A}}\) by the occupied orbital-pair indices, as in main-text Eq.~\ref*{manu-eq:manu-29}.} \\
\parbox[t]{0.22\textwidth}{\raggedright $\mathbf R$} & \parbox[t]{0.70\textwidth}{\raggedright Fixed coefficient tensor in the general determinant second-derivative contraction; its compound-index matrix has dimensions \(n^2\times n^2\). In the NOCI application it is \(\mathbf R_\sigma\).} \\
\parbox[t]{0.22\textwidth}{\raggedright $\mathcal R_\sigma^{(2)}$} & \parbox[t]{0.70\textwidth}{\raggedright Direct contraction of the second cofactors of the occupation-selected \(\mathbf X_{\mathrm{A,A}}^{\mathrm{eff}}\) with \(\mathbf R_\sigma\), evaluated in main-text Eq.~\ref*{manu-eq:manu-32}; the same-spin scalar entering the two-electron matrix element.} \\
\parbox[t]{0.22\textwidth}{\raggedright $\mathcal R_\rho^{(2)}$} & \parbox[t]{0.70\textwidth}{\raggedright The same directly contracted second-order scalar, labeled by the unique occupation-string pair \(\rho\) for reuse.} \\
\parbox[t]{0.22\textwidth}{\raggedright $\mathbf M$, $n$} & \parbox[t]{0.70\textwidth}{\raggedright General matrix and its order used to present PDDC; in the NOCI application, \(\mathbf M=\mathbf X_{\mathrm{A,A}}^{\mathrm{eff}}\) for the selected spin channel and \(n=n_{\mathrm A,\sigma}^{\mathrm{occ}}\).} \\
\parbox[t]{0.22\textwidth}{\raggedright $\mathcal R^{(2)}(\mathbf M,\mathbf R)$} & \parbox[t]{0.70\textwidth}{\raggedright General determinant second-derivative contraction with a fixed coefficient tensor, defined in main-text Eq.~\ref*{manu-eq:manu-26}; its NOCI value is \(\mathcal R_\sigma^{(2)}\) for \(\mathbf M=\mathbf X_{\mathrm{A,A}}^{\mathrm{eff}}\) in the selected spin channel and \(\mathbf R=\mathbf R_\sigma\).} \\
\parbox[t]{0.22\textwidth}{\raggedright $\mathscr B_{\mathbf R},\mathscr P_{\mathbf R}$} & \parbox[t]{0.70\textwidth}{\raggedright The two contractions defined in main-text Eq.~\ref*{manu-eq:manu-31}, collecting the contributions from derivatives of elementary symmetric coefficients and matrix powers, respectively.} \\
\parbox[t]{0.22\textwidth}{\raggedright $\mathbf U,\mathbf V$} & \parbox[t]{0.70\textwidth}{\raggedright \(n\times n\) matrices from the polynomial construction used as arguments of \(\mathscr B_{\mathbf R}\) and \(\mathscr P_{\mathbf R}\).} \\
\parbox[t]{0.22\textwidth}{\raggedright $e_m$} & \parbox[t]{0.70\textwidth}{\raggedright Elementary symmetric coefficient generated by the Faddeev--LeVerrier/Newton recurrence.} \\
\parbox[t]{0.22\textwidth}{\raggedright $\mathbf N_m$} & \parbox[t]{0.70\textwidth}{\raggedright Newton transformation used to construct \(\det\) and first cofactors polynomially.} \\
\parbox[t]{0.22\textwidth}{\raggedright $DF(\mathbf M)[\mathbf E]$} & \parbox[t]{0.70\textwidth}{\raggedright Directional derivative of \(F\) at \(\mathbf M\) along the \(n\times n\) matrix direction \(\mathbf E\), as used in main-text Eq.~\ref*{manu-eq:manu-30}.} \\
\addlinespace[4pt]
\multicolumn{2}{@{}l}{\textit{Computational resources}} \\
\addlinespace[2pt]
\parbox[t]{0.22\textwidth}{\raggedright $N_{\mathrm{core}}$} & \parbox[t]{0.70\textwidth}{\raggedright Physical CPU-core count in the main-text resource-scaling fit. The SM scaling subsection uses \(N\) for this same count.} \\
\addlinespace[4pt]
\multicolumn{2}{@{}l}{\textit{Abbreviations}} \\
\addlinespace[2pt]
\parbox[t]{0.22\textwidth}{\raggedright MEBF} & \parbox[t]{0.70\textwidth}{\raggedright Many-electron basis function.} \\
\parbox[t]{0.22\textwidth}{\raggedright AHPC} & \parbox[t]{0.70\textwidth}{\raggedright Active-space Hamiltonian precontraction.} \\
\parbox[t]{0.22\textwidth}{\raggedright PDDC} & \parbox[t]{0.70\textwidth}{\raggedright Polynomial determinant-derivative contraction.} \\
\parbox[t]{0.22\textwidth}{\raggedright CommonOrb/CO} & \parbox[t]{0.70\textwidth}{\raggedright Reduced common molecular-orbital representation.} \\
\parbox[t]{0.22\textwidth}{\raggedright NOCI} & \parbox[t]{0.70\textwidth}{\raggedright Nonorthogonal configuration interaction.} \\
\parbox[t]{0.22\textwidth}{\raggedright NOCI-F} & \parbox[t]{0.70\textwidth}{\raggedright Nonorthogonal configuration interaction for fragments.} \\
\parbox[t]{0.22\textwidth}{\raggedright CI} & \parbox[t]{0.70\textwidth}{\raggedright Configuration interaction.} \\
\parbox[t]{0.22\textwidth}{\raggedright SD} & \parbox[t]{0.70\textwidth}{\raggedright Slater determinant (in count and threshold subscripts).} \\
\parbox[t]{0.22\textwidth}{\raggedright AO} & \parbox[t]{0.70\textwidth}{\raggedright Atomic orbital.} \\
\parbox[t]{0.22\textwidth}{\raggedright ERI} & \parbox[t]{0.70\textwidth}{\raggedright Electron-repulsion integral.} \\
\parbox[t]{0.22\textwidth}{\raggedright GNOME} & \parbox[t]{0.70\textwidth}{\raggedright General Non-Orthogonal Matrix Element program, the predecessor of GronOR.} \\
\parbox[t]{0.22\textwidth}{\raggedright LE, CT, TT} & \parbox[t]{0.70\textwidth}{\raggedright Local excitation, charge transfer, and triplet pair, respectively.} \\
\parbox[t]{0.22\textwidth}{\raggedright INDO dimer} & \parbox[t]{0.70\textwidth}{\raggedright Indolonaphthyridine dimer used for the seven-state molecular benchmark.} \\
\end{longtable}
\ArxivRestoreLongtableLabel{tab:si-notation}

\normalsize

\subsection{Spin Coupling and Molecular-Determinant Phases}\label{sec:si-spin-coupling-phases}

The fragment-state and MEBF determinant expansions are defined in Section~\ref*{manu-sec:manu-fragment-states} of the main text. The additional convention required here is the construction of a spin-adapted fragment product. For fragments \(f\) and \(g\) with spin quantum numbers \(S_f\) and \(S_g\), an MEBF with total-spin quantum number \(S\) and spin projection \(M_S\) is formed as

\begin{equation}
\left|\Psi_\mu^{\mathrm{MEBF},S,M_S}\right\rangle
=\hat{\mathcal A}\sum_{M_{S,f},M_{S,g}}
\langle S_f,M_{S,f};S_g,M_{S,g}\mid S,M_S\rangle
\left|\Psi_f^{(a_\mu;S_f,M_{S,f})}\right\rangle
\left|\Psi_g^{(b_\mu;S_g,M_{S,g})}\right\rangle .
\label{eq:si-S1}
\end{equation}
Here \(a_\mu\) and \(b_\mu\) identify the fragment states used to construct MEBF \(\mu\), and \(\hat{\mathcal A}\) antisymmetrizes their product. The bracketed quantity is the Clebsch--Gordan coefficient coupling the fragment spins to \((S,M_S)\); only terms with \(M_{S,f}+M_{S,g}=M_S\) contribute. The fragment spin projections range from \(-S_f\) to \(S_f\) and from \(-S_g\) to \(S_g\) in unit steps.

A fixed ordering of fragment orbitals, spin functions, and assembled molecular orbitals defines the determinant phase convention. Every permutation required during MEBF construction contributes its fermionic sign to the corresponding MEBF coefficient. The CI coefficient retains this sign when occupied orbitals are listed in canonical order.

For determinant \(I\) in MEBF \(\mu\), canonical ordering gives the phase \(s_I^{(\mu)}=s_{I,\alpha}^{(\mu)}s_{I,\beta}^{(\mu)}\), where each spin-channel phase is \(\pm1\), so that \(|D_I^{(\mu),\mathrm{orig}}\rangle=s_I^{(\mu)}|D_I^{(\mu),\mathrm{canon}}\rangle\).

The same definitions apply to determinant \(J\) in MEBF \(\nu\). The product \(s_I^{(\mu)}s_J^{(\nu)}\) is included with the CI-coefficient product in the aggregated CI weight. When a diagonal MEBF block is represented by one Hermitian triangle, the corresponding off-diagonal determinant-pair term additionally carries its symmetry multiplicity.

\hypertarget{sec:si-ahpc-derivation}{%
\section{Supplementary Derivation Details for AHPC}\label{sec:si-ahpc-derivation}}

\subsection{CommonOrb Coefficients and the Overlap Matrix}\label{sec:si-commonorb-coefficients}

The retained fragment basis \(\mathbf Q_f^{\mathrm{CO}}\) is constructed by the Gram eigendecomposition in main-text Eqs.~\ref*{manu-eq:manu-4}--\ref*{manu-eq:manu-5}. The matrix \(\mathbf C_{f,\mathrm{AO}}^{(a)}\) contains the original AO coefficients for state \(a\) of fragment \(f\), with orbitals arranged as columns. The columns of \(\mathbf Q_f^{\mathrm{CO}}\) and \(\mathbf C_{f,\mathrm{AO}}^{(a)}\) are expressed in the same aggregate AO basis. Projection onto the orthonormal retained fragment basis gives

\begin{equation}
\mathbf C_f^{(a)}
=\left(\mathbf Q_f^{\mathrm{CO}}\right)^{\mathrm T}
\mathbf S_{\mathrm{AO}}\mathbf C_{f,\mathrm{AO}}^{(a)},
\qquad
\mathbf C_{f,\mathrm{AO}}^{(a)}
\approx\mathbf Q_f^{\mathrm{CO}}\mathbf C_f^{(a)} .
\label{eq:si-commonorb-projection}
\end{equation}

The rows of \(\mathbf C_{f,\mathrm{AO}}^{(a)}\) index AOs, whereas those of \(\mathbf C_f^{(a)}\) index retained fragment CommonOrb functions; their columns label the same state-specific orbitals. Reconstruction is exact when the original orbitals lie within the retained span; otherwise, it reflects the truncation controlled by \(\tau_{\mathrm{CO}}\).

Concatenating the retained fragment basis matrices defines the aggregate basis and its overlap matrix,

\begin{equation}
\mathbf Q^{\mathrm{CO}}
=\left[\mathbf Q_f^{\mathrm{CO}}\;\mathbf Q_g^{\mathrm{CO}}\;\cdots\right],
\qquad
\mathbf S_{\mathrm{CO}}
=\left(\mathbf Q^{\mathrm{CO}}\right)^{\mathrm T}
\mathbf S_{\mathrm{AO}}\mathbf Q^{\mathrm{CO}} .
\label{eq:si-commonorb-metric}
\end{equation}

For a dimer, this overlap matrix has the block structure

\begin{equation}
\mathbf S_{\mathrm{CO}}
=\begin{pmatrix}
\mathbf I & \left(\mathbf Q_f^{\mathrm{CO}}\right)^{\mathrm T}\mathbf S_{\mathrm{AO}}\mathbf Q_g^{\mathrm{CO}} \\
\left(\mathbf Q_g^{\mathrm{CO}}\right)^{\mathrm T}\mathbf S_{\mathrm{AO}}\mathbf Q_f^{\mathrm{CO}} & \mathbf I
\end{pmatrix} .
\label{eq:si-commonorb-dimer-metric}
\end{equation}

The diagonal blocks are identities because each fragment basis is orthonormal. The interfragment blocks are generally nonzero, so the aggregate basis is nonorthogonal. For an MEBF, the selected fragment-state coefficient matrices are embedded into their respective CommonOrb row blocks, with zeros in the other blocks, to form \(\mathbf C\). All orbital overlaps in this representation retain \(\mathbf S_{\mathrm{CO}}\). Within the same fragment basis, the overlap matrix is the identity, so orbital overlaps reduce to ordinary coefficient-matrix products.

\subsection{Complementary-Minor Sign and Index Convention}\label{sec:si-cofactor-sign-indices}

The generalized nonorthogonal Slater--Condon expressions are given in Section~\ref*{manu-sec:manu-ahpc} of the main text. Here we record the complementary-minor convention needed to remove ambiguity from the two-electron and component-level PDDC derivations. For the full determinant-pair matrix \(\mathbf X\) in main-text Eqs.~\ref*{manu-eq:manu-7}--\ref*{manu-eq:manu-8}, rows label left occupied spin orbitals and columns label right occupied spin orbitals; its order \(N=N_\alpha+N_\beta\) is the total electron number. Its determinant is the scalar many-electron overlap. The same polynomial cofactor definitions apply to each square single-spin occupied matrix or selected effective active-space overlap matrix using that matrix's own row and column indices. The derivative definitions are those of main-text Eq.~\ref*{manu-eq:manu-7}.

The first derivative is \(\mathcal C^{(1)}_{ij}=(-1)^{i+j}\det\mathbf X[\bar i|\bar j]\). For ordered deleted rows and columns,

\begin{equation}
\mathcal C^{(2)}_{ij,kl}=(-1)^{i+k+j+l}\det\mathbf X[\overline{i,k}|\overline{j,l}],
\label{eq:si-S10}
\end{equation}
with a sign reversal upon interchanging the two row indices or the two column indices. The second derivative vanishes if the two derivatives refer to the same row or the same column. For nonsingular matrices, \(\mathcal C^{(1)}=\det(\mathbf X)\mathbf X^{-\mathrm T}\), but this identity is used only as a diagnostic; the derivative definition remains valid at singular \(\mathbf X\).

\subsection{Spin Factorization and Inactive-Block Reduction}\label{sec:si-spin-schur-reduction}

The main text groups occupied spin orbitals by spin and applies Schur reduction to each occupied matrix \(\mathbf X_\sigma\) in Eq.~\ref*{manu-eq:manu-9}. Its active-space indices refer to orbitals occupied in the selected spin channel; the inactive block is shared by both channels. The construction below evaluates the same occupation-selected Schur complements by first treating the complete active spaces of a fixed MEBF pair.

\subsubsection{Shared Spatial-Orbital Construction}\label{sec:si-shared-spatial-construction}

Before selecting any occupations, the fixed MEBF pair defines the overlaps between its inactive orbitals and all its active-space orbitals. Throughout this shared construction, the overlap blocks containing \(\mathrm A\) span the complete active spaces; the blocks in main-text Eq.~\ref*{manu-eq:manu-9} are their occupation-selected submatrices. The inactive block is unchanged. In CommonOrb coordinates, representative blocks are

\begin{equation}
\mathbf X_{\mathrm{I,I}}
=\left(\mathbf C_{\mathrm I}^{\mathrm L}\right)^{\mathrm T}
\mathbf S_{\mathrm{CO}}\mathbf C_{\mathrm I}^{\mathrm R},
\qquad
\mathbf X_{\mathrm{A,A}}
=\left(\mathbf C_{\mathrm A}^{\mathrm L}\right)^{\mathrm T}
\mathbf S_{\mathrm{CO}}\mathbf C_{\mathrm A}^{\mathrm R} .
\label{eq:si-orbital-overlap-blocks}
\end{equation}

The mixed blocks use the corresponding coefficient columns of the inactive and active-space orbitals on the two sides. These blocks form the shared spatial-orbital overlap matrix and its effective active-space overlap,

\begin{equation}
\begin{aligned}
\mathbf X_{\mathrm{sp}}
&=\begin{pmatrix}
\mathbf X_{\mathrm{I,I}}&\mathbf X_{\mathrm{I,A}}\\
\mathbf X_{\mathrm{A,I}}&\mathbf X_{\mathrm{A,A}}
\end{pmatrix},\\[4pt]
\mathbf X_{\mathrm{A,A}}^{\mathrm{eff}}
&=\mathbf X_{\mathrm{A,A}}
-\mathbf X_{\mathrm{A,I}}\mathbf X_{\mathrm{I,I}}^{-1}\mathbf X_{\mathrm{I,A}}.
\end{aligned}
\label{eq:si-shared-spatial-schur}
\end{equation}

The shared \(n_{\mathrm I}\times n_{\mathrm I}\) inactive spatial-orbital block contributes to both spin channels, although the left and right inactive-orbital sets may differ. Its nonsingularity and numerical conditioning are checked for each MEBF pair, and the products involving its inverse in main-text Eq.~\ref*{manu-eq:manu-10} and the spatial-orbital implementation of main-text Eq.~\ref*{manu-eq:manu-9} are evaluated by solving linear equations with a single LU factorization.

Substituting the residual coefficient matrices from main-text Eq.~\ref*{manu-eq:manu-10} into their overlap gives

\begin{equation}
\left(\mathbf C_{\mathrm A}^{\mathrm{L,res}}\right)^{\mathrm T}
\mathbf S_{\mathrm{CO}}\mathbf C_{\mathrm A}^{\mathrm{R,res}}
=\mathbf X_{\mathrm{A,A}}^{\mathrm{eff}} .
\label{eq:si-residual-overlap}
\end{equation}

The two subtractions remove the inactive-mediated overlap twice, while their product restores it once, leaving the Schur complement. This identity applies to all left and right active-space orbitals before occupation selection; the resulting matrix may be rectangular.

For one determinant pair, the occupied-orbital lists select the residual columns

\begin{equation}
\mathbf C_{\mathrm A,\sigma}^{\mathrm{L,res}}
=\mathbf C_{\mathrm A}^{\mathrm{L,res}}\left[:,\mathbf t_{\mathrm L}^{\sigma}\right],
\qquad
\mathbf C_{\mathrm A,\sigma}^{\mathrm{R,res}}
=\mathbf C_{\mathrm A}^{\mathrm{R,res}}\left[:,\mathbf u_{\mathrm R}^{\sigma}\right],
\label{eq:si-selected-residual-columns}
\end{equation}

Their square overlap matrix is the occupation-selected \(\mathbf X_{\mathrm{A,A}}^{\mathrm{eff}}\) defined in main-text Eq.~\ref*{manu-eq:manu-11}. Selecting occupied rows and columns after Schur reduction gives the same matrix as reducing the occupied block directly:

\begin{equation}
\begin{aligned}
\mathbf X_{\mathrm{A,A}}^{\mathrm{eff}}
[\mathbf t_{\mathrm L}^{\sigma},\mathbf u_{\mathrm R}^{\sigma}]
&=\mathbf X_{\mathrm{A,A}}[\mathbf t_{\mathrm L}^{\sigma},\mathbf u_{\mathrm R}^{\sigma}]
-\mathbf X_{\mathrm{A,I}}[\mathbf t_{\mathrm L}^{\sigma},:]
\mathbf X_{\mathrm{I,I}}^{-1}
\mathbf X_{\mathrm{I,A}}[:,\mathbf u_{\mathrm R}^{\sigma}].
\end{aligned}
\label{eq:si-selection-schur-equivalence}
\end{equation}

All inactive orbitals are retained for every occupation pattern, so the inactive block and its LU factorization are unchanged by active-space orbital occupation selection. The right-hand side of Eq.~\ref{eq:si-selection-schur-equivalence} is therefore the Schur complement of the occupied single-spin matrix in main-text Eq.~\ref*{manu-eq:manu-9}. Combining the two spin-channel determinant identities gives the squared inactive determinant factor in the main-text overlap expression. This factorization remains valid when an occupation-selected effective active-space overlap matrix is singular.

\subsubsection{Ethylene Monomer and Dimer Example}\label{sec:si-ethylene-overlap-example}

The ethylene test illustrates the distinction between the full occupied spin-orbital overlap, the shared spatial-orbital overlap matrix, and its occupation-selected submatrices. Each neutral monomer has seven doubly occupied inactive spatial orbitals and two electrons in two active-space orbitals, CAS(2,2), giving 16 electrons in total. For a neutral monomer determinant with \(M_S=0\), each spin channel contains seven inactive orbitals and one occupied active-space orbital. The dimer is assembled from two such fragment active spaces, giving 14 inactive spatial orbitals, four active-space orbitals, and four active electrons. Every determinant in the total-singlet dimer expansion has \(N_\alpha=N_\beta=16\), including the spin-coupled triplet-pair and charge-transfer configurations. The matrix dimensions are summarized in Table~\ref{tab:si-ethylene-overlap-dimensions}.

\begin{table}[!htbp]
\small
\caption{Overlap matrices for the total-singlet ethylene dimer with CAS(2,2) on each fragment.}\label{tab:si-ethylene-overlap-dimensions}
\begin{tabular}{@{}p{0.15\linewidth}p{0.70\linewidth}c@{}}
\toprule
Matrix & Orbital content & Dimensions \\
\midrule
\(\mathbf X\) & All occupied spin orbitals of a determinant pair. & \(32\times32\) \\
\(\mathbf X_\sigma\) & All inactive and occupied active-space orbitals in one spin channel. & \(16\times16\) \\
\(\mathbf X_{\mathrm{I,I}}\) & Left and right inactive spatial orbitals; shared by both spin channels and both constructions. & \(14\times14\) \\
\multicolumn{3}{@{}l}{\textit{Occupied single-spin blocks in main-text Eq.~\ref*{manu-eq:manu-9}}} \\
\(\mathbf X_{\mathrm{I,A}}\) & Left inactive and right occupied active-space orbitals in channel \(\sigma\). & \(14\times2\) \\
\(\mathbf X_{\mathrm{A,I}}\) & Left occupied active-space and right inactive orbitals in channel \(\sigma\). & \(2\times14\) \\
\(\mathbf X_{\mathrm{A,A}}\) & Left and right occupied active-space orbitals in channel \(\sigma\). & \(2\times2\) \\
\(\mathbf X_{\mathrm{A,A}}^{\mathrm{eff}}\) & Effective active-space overlap matrix for the occupied residual orbitals in one spin channel; the PDDC input. & \(2\times2\) \\
\multicolumn{3}{@{}l}{\textit{Shared spatial-orbital construction before occupation selection}} \\
\(\mathbf X_{\mathrm{sp}}\) & All inactive and all active-space spatial orbitals. & \(18\times18\) \\
\(\mathbf X_{\mathrm{I,A}}\) & Left inactive and all right active-space orbitals. & \(14\times4\) \\
\(\mathbf X_{\mathrm{A,I}}\) & All left active-space and right inactive orbitals. & \(4\times14\) \\
\(\mathbf X_{\mathrm{A,A}}\) & All left and right active-space orbitals before inactive-block elimination. & \(4\times4\) \\
\(\mathbf X_{\mathrm{A,A}}^{\mathrm{eff}}\) & All residual active-space orbitals after inactive-block elimination. & \(4\times4\) \\
\bottomrule
\end{tabular}
\end{table}

For the monomer, the spatial-orbital overlap matrix contains all nine inactive and active-space orbitals on each side:
\[
\underbrace{\mathbf X_{\mathrm{sp}}}_{9\times9}
=\begin{pmatrix}
\underbrace{\mathbf X_{\mathrm{I,I}}}_{7\times7}
&\underbrace{\mathbf X_{\mathrm{I,A}}}_{7\times2}\\[4pt]
\underbrace{\mathbf X_{\mathrm{A,I}}}_{2\times7}
&\underbrace{\mathbf X_{\mathrm{A,A}}}_{2\times2}
\end{pmatrix}.
\]

The monomer ground-state expansion used in the ethylene test contains the active-space orbital occupation patterns \(\texttt{20}\) and \(\texttt{02}\), where 2 denotes double occupation and 0 denotes an empty orbital. For a left determinant with pattern \(\texttt{20}\) and a right determinant with pattern \(\texttt{02}\), both spin channels select active-space orbital 1 on the left and active-space orbital 2 on the right. Thus
\[
\underbrace{\mathbf X_\alpha}_{8\times8}
=\begin{pmatrix}
\underbrace{\mathbf X_{\mathrm{I,I}}}_{7\times7}
&\underbrace{\mathbf X_{\mathrm{I,A}}[:,2]}_{7\times1}\\[4pt]
\underbrace{\mathbf X_{\mathrm{A,I}}[1,:]}_{1\times7}
&\underbrace{X_{\mathrm{A,A}}[1,2]}_{1\times1}
\end{pmatrix},
\qquad
\mathbf X_\beta=\mathbf X_\alpha.
\]
The equality of the two occupied blocks holds for this particular pair of closed-shell occupation patterns. More generally, the two channels can select different active-space orbitals from the same spatial-orbital matrix. Their combination gives the full occupied spin-orbital overlap used in main-text Eqs.~\ref*{manu-eq:manu-7}--\ref*{manu-eq:manu-8}:
\[
\underbrace{\mathbf X}_{16\times16}
=\begin{pmatrix}
\underbrace{\mathbf X_\alpha}_{8\times8}&\mathbf 0\\[4pt]
\mathbf 0&\underbrace{\mathbf X_\beta}_{8\times8}
\end{pmatrix}.
\]
Each inactive spatial orbital contributes one occupied \(\alpha\) and one occupied \(\beta\) spin orbital. The two spin blocks are obtained by occupation selection from \(\mathbf X_{\mathrm{sp}}\); duplicating the entire \(\mathbf X_{\mathrm{sp}}\) would also include active-space spin orbitals that are unoccupied in the selected determinant.

The shared spatial-orbital implementation of AHPC eliminates the inactive block before selecting the active-space orbital occupations:
\[
\underbrace{\mathbf X_{\mathrm{A,A}}^{\mathrm{eff}}}_{2\times2}
=\underbrace{\mathbf X_{\mathrm{A,A}}}_{2\times2}
-\underbrace{\mathbf X_{\mathrm{A,I}}}_{2\times7}
\underbrace{\mathbf X_{\mathrm{I,I}}^{-1}}_{7\times7}
\underbrace{\mathbf X_{\mathrm{I,A}}}_{7\times2}.
\]
For the \(\texttt{20}\)/\(\texttt{02}\) determinant pair, the resulting single-spin matrices are
\[
\mathbf X_\alpha^{\mathrm{eff}}
=\mathbf X_\beta^{\mathrm{eff}}
=\underbrace{\big[X_{\mathrm{A,A}}^{\mathrm{eff}}[1,2]\big]}_{1\times1},
\qquad
S_{LR}=\left(\det\mathbf X_{\mathrm{I,I}}\right)^2
\left(X_{\mathrm{A,A}}^{\mathrm{eff}}[1,2]\right)^2.
\]
The inactive-block factorization is shared by all determinant pairs within the same pair of monomer states; the occupied active-space orbital indices determine which entry of the effective matrix is selected.

For the actual ethylene dimer, main-text Eq.~\ref*{manu-eq:manu-9} eliminates 14 inactive orbitals from each \(16\times16\) occupied single-spin matrix, leaving two occupied active-space orbitals:
\[
\underbrace{\mathbf X_\sigma}_{16\times16}
=\begin{pmatrix}
\underbrace{\mathbf X_{\mathrm{I,I}}}_{14\times14}
&\underbrace{\mathbf X_{\mathrm{I,A}}}_{14\times2}\\[4pt]
\underbrace{\mathbf X_{\mathrm{A,I}}}_{2\times14}
&\underbrace{\mathbf X_{\mathrm{A,A}}}_{2\times2}
\end{pmatrix},
\]
\[
\underbrace{\mathbf X_{\mathrm{A,A}}^{\mathrm{eff}}}_{2\times2}
=\underbrace{\mathbf X_{\mathrm{A,A}}}_{2\times2}
-\underbrace{\mathbf X_{\mathrm{A,I}}}_{2\times14}
\underbrace{\mathbf X_{\mathrm{I,I}}^{-1}}_{14\times14}
\underbrace{\mathbf X_{\mathrm{I,A}}}_{14\times2}.
\]
Here the active-space blocks contain only the orbitals occupied in channel \(\sigma\). In the shared spatial-orbital construction, they instead contain all four active-space orbitals:
\[
\underbrace{\mathbf X_{\mathrm{sp}}}_{18\times18}
=\begin{pmatrix}
\underbrace{\mathbf X_{\mathrm{I,I}}}_{14\times14}
&\underbrace{\mathbf X_{\mathrm{I,A}}}_{14\times4}\\[4pt]
\underbrace{\mathbf X_{\mathrm{A,I}}}_{4\times14}
&\underbrace{\mathbf X_{\mathrm{A,A}}}_{4\times4}
\end{pmatrix},
\]
\[
\underbrace{\mathbf X}_{32\times32}
=\begin{pmatrix}
\underbrace{\mathbf X_\alpha}_{16\times16}&\mathbf 0\\[4pt]
\mathbf 0&\underbrace{\mathbf X_\beta}_{16\times16}
\end{pmatrix}.
\]
Each channel has two occupied active-space orbitals. For example, the \(S_0S_0\) expansion contains the molecular occupation patterns \(\texttt{0202}\) and \(\texttt{2020}\). A left/right pair with these patterns has \(\mathbf t_{\mathrm L}^{\sigma}=(2,4)\) and \(\mathbf u_{\mathrm R}^{\sigma}=(1,3)\) in both channels, giving
\[
\mathbf X_{\mathrm{A,A}}^{\mathrm{eff}}[(2,4),(1,3)]
=\underbrace{\begin{pmatrix}
X_{\mathrm{A,A}}^{\mathrm{eff}}[2,1]&X_{\mathrm{A,A}}^{\mathrm{eff}}[2,3]\\
X_{\mathrm{A,A}}^{\mathrm{eff}}[4,1]&X_{\mathrm{A,A}}^{\mathrm{eff}}[4,3]
\end{pmatrix}}_{2\times2}.
\]
The implementation therefore proceeds from a shared \(18\times18\) spatial-orbital overlap matrix to a shared \(4\times4\) effective active-space matrix and then to occupation-selected \(2\times2\) matrices for PDDC:
\[
\underbrace{\mathbf X_{\mathrm{sp}}}_{18\times18}
\xrightarrow{\text{Schur reduction}}
\underbrace{\mathbf X_{\mathrm{A,A}}^{\mathrm{eff}}}_{4\times4}
\xrightarrow{\text{occupation selection}}
\underbrace{\mathbf X_{\mathrm{A,A}}^{\mathrm{eff}}[(2,4),(1,3)]}_{2\times2}.
\]
The shared \(4\times4\) matrix \(\mathbf X_{\mathrm{A,A}}^{\mathrm{eff}}\) spans all four active-space spatial orbitals, while each selected \(2\times2\) submatrix contains only occupied residual orbitals in one spin channel. Equation~\ref{eq:si-selection-schur-equivalence} relates each selected submatrix to the corresponding occupied matrix \(\mathbf X_\sigma\) through its Schur complement.

For a fixed MEBF pair, \(\mathbf X_{\mathrm{sp}}\), its four blocks, and the form of \(\mathbf X_{\mathrm{A,A}}^{\mathrm{eff}}\) spanning the complete active space are shared by all determinant pairs and both spin channels. The full occupied matrix \(\mathbf X\) and the occupation-selected submatrices of \(\mathbf X_{\mathrm{A,A}}^{\mathrm{eff}}\) depend on the occupation lists. Changing either MEBF generally changes the spatial-orbital matrices as well. The ethylene dimer uses 38 retained CommonOrb functions, so \(\mathbf C^{\mathrm L}\) and \(\mathbf C^{\mathrm R}\) are \(38\times18\), \(\mathbf S_{\mathrm{CO}}\) is \(38\times38\), and \(\mathbf X_{\mathrm{sp}}=(\mathbf C^{\mathrm L})^{\mathrm T}\mathbf S_{\mathrm{CO}}\mathbf C^{\mathrm R}\) is \(18\times18\).

\subsection{Full Spin-Resolved Transition Densities}\label{sec:si-full-spin-transition-density}

Using the residual columns selected in Eq.~\ref{eq:si-selected-residual-columns} and the cofactor definitions in main-text Eq.~\ref*{manu-eq:manu-11}, the single-spin one-particle cofactor contribution is

\begin{equation}
\boldsymbol\gamma_{\sigma}
=\det\mathbf X_{\mathrm{I,I}}
\left[
\mathcal C_\sigma^{(0)}\mathbf P_{\mathrm I}
+\mathbf C_{\mathrm A,\sigma}^{\mathrm{L,res}}
\mathcal C_\sigma^{(1)}
\left(\mathbf C_{\mathrm A,\sigma}^{\mathrm{R,res}}\right)^{\mathrm T}
\right].
\label{eq:si-single-spin-cofactor-contribution}
\end{equation}

The matrix \(\boldsymbol\gamma_\sigma\) contains one factor of the inactive-block determinant. The selected residual-orbital contribution can be expanded in the fixed outer-product matrices defined in main-text Eq.~\ref*{manu-eq:manu-13},

\begin{equation}
\mathbf C_{\mathrm A,\sigma}^{\mathrm{L,res}}
\mathcal C_\sigma^{(1)}
\left(\mathbf C_{\mathrm A,\sigma}^{\mathrm{R,res}}\right)^{\mathrm T}
=\sum_\xi\mathcal C_{\sigma,\xi}^{(1)}\mathbf B_\xi .
\label{eq:si-residual-outer-product-expansion}
\end{equation}

The embedded cofactor entries are defined in main-text Eq.~\ref*{manu-eq:manu-15}, with zeros at unselected orbital-pair coordinates. Each \(\mathbf B_\xi\) is fixed for the MEBF pair, while its cofactor weight depends on the selected occupations. Multiplying \(\boldsymbol\gamma_\sigma\) by the overlap of the other spin channel gives the coefficient matrices of the full unnormalized spin-resolved one-particle transition densities and the spin-independent one-electron matrix element,

\begin{equation}
\boldsymbol\Gamma_{\alpha}
=\det\mathbf X_{\mathrm{I,I}}\,\mathcal C_{\beta}^{(0)}\boldsymbol\gamma_{\alpha},
\qquad
\boldsymbol\Gamma_{\beta}
=\det\mathbf X_{\mathrm{I,I}}\,\mathcal C_{\alpha}^{(0)}\boldsymbol\gamma_{\beta},
\qquad
O_{LR}^{(1e)}
=\operatorname{Tr}\!\left[\mathbf o^{\mathrm T}\left(\boldsymbol\Gamma_{\alpha}+\boldsymbol\Gamma_{\beta}\right)\right].
\label{eq:si-full-spin-transition-density}
\end{equation}
Thus each term contains two inactive determinant factors and the zeroth cofactor of the other spin channel. Expanding the selected residual-orbital contribution into the fixed outer-product matrices, as in Eq.~\ref{eq:si-residual-outer-product-expansion}, and contracting with the one-electron integrals gives the precontracted matrix element in main-text Eq.~\ref*{manu-eq:manu-17}. The cofactor form avoids division by the full determinant-pair overlap and remains defined at zero overlap.

\subsection{Same-Spin Antisymmetry and the Two-Electron Prefactor}\label{sec:si-same-spin-prefactor}

We use the inactive transition-density coefficient matrix \(\mathbf P_{\mathrm I}\), fixed residual orbital outer-product matrices \(\mathbf B_\xi\), and Coulomb and exchange coefficients defined in Section~\ref*{manu-sec:manu-ahpc}. The main text gives the resulting precontracted two-electron expression. The additional step recorded here explains the same-spin Coulomb-minus-exchange form and its prefactor.

The second cofactor changes sign upon interchange of the two deleted left indices and independently upon interchange of the two deleted right indices. Consequently, for either spin channel \(\sigma\), using the embedded entries defined in main-text Eq.~\ref*{manu-eq:manu-15} and relabeling the exchange contribution gives

\begin{equation}
\frac12\sum_{\xi\eta}J_{\xi\eta}\mathcal C_{\sigma,\xi\eta}^{(2)}
=\frac14\sum_{\xi\eta}(J_{\xi\eta}-K_{\xi\eta})\mathcal C_{\sigma,\xi\eta}^{(2)}.
\label{eq:si-same-spin-prefactor}
\end{equation}

One factor of one half is the usual two-electron pair-counting factor. Antisymmetrizing the same-spin contribution supplies the second factor of one half and produces the Coulomb-minus-exchange coefficient. This gives the one-quarter coefficients of the \(\alpha\alpha\) and \(\beta\beta\) terms in main-text Eq.~\ref*{manu-eq:manu-20}. The opposite-spin term is the Coulomb contraction of the two embedded first-cofactor vectors. PDDC contracts the same-spin second cofactors directly with the Coulomb-minus-exchange coefficient tensor.

\subsection{Coulomb and Exchange Contractions with Cholesky Factors}\label{sec:si-cholesky-contractions}

The main text defines the fixed Coulomb and exchange coefficients and their Cholesky projections in Eqs.~\ref*{manu-eq:manu-18} and~\ref*{manu-eq:manu-cholesky-projections}. Here we give their evaluation from the CommonOrb Cholesky factors.

The inactive projections \(Z_P^{\mathrm I}\) and active-space orbital-pair projections \(Z_{P\xi}\) depend only on the fixed MEBF pair. Substitution of the Cholesky ERI factorization into the Coulomb and exchange definitions gives

\begin{equation}
\begin{aligned}
J[\boldsymbol\Theta,\boldsymbol\Pi]
&\simeq\sum_P Z_P[\boldsymbol\Theta]Z_P[\boldsymbol\Pi],\\
K[\boldsymbol\Theta,\boldsymbol\Pi]
&\simeq\sum_P\operatorname{Tr}\!\left[
\boldsymbol\Theta^{\mathrm T}\mathbf L^P
\boldsymbol\Pi^{\mathrm T}\mathbf L^P
\right].
\end{aligned}
\label{eq:si-exchange-cholesky}
\end{equation}

Coulomb reduces to scalar products over the Cholesky index, while exchange retains the crossed orbital-index contraction. Substituting \(\boldsymbol\Theta,\boldsymbol\Pi\in\{\mathbf P_{\mathrm I},\mathbf B_\xi,\mathbf B_\eta\}\) into Eq.~\ref{eq:si-exchange-cholesky} gives the inactive--inactive, inactive--residual, and residual--residual coefficients defined in the main text.

All coefficients are constructed once per MEBF pair. Their dependence on the inactive and residual orbital coefficients is fixed; only the cofactor weights change with the selected occupations. These expressions use the same Cholesky approximation as the underlying ERI factorization and avoid constructing and storing the complete transformed four-index integral tensor.

\hypertarget{sec:si-exact-reuse}{%
\section{Exact Reuse over Single-Spin Occupation-String Pairs}\label{sec:si-exact-reuse}}

\begin{figure*}[!t]
\centering
\includegraphics[width=0.62\textwidth]{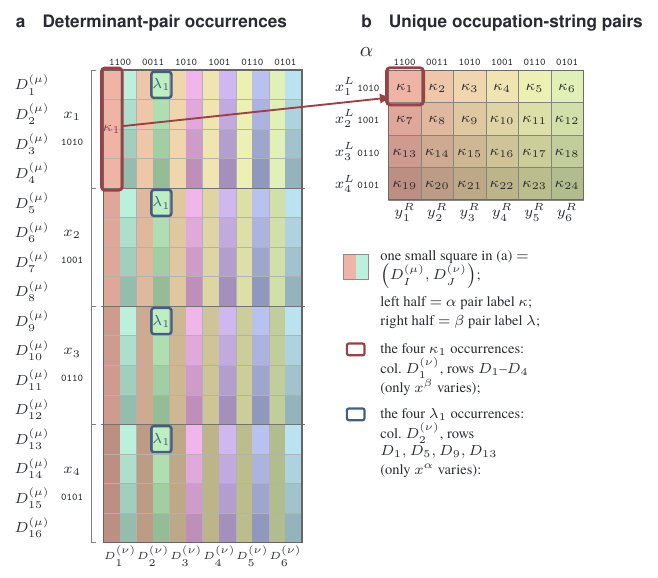}
\caption{Exact occupation-string-pair reuse for an illustrative CAS(2+2,2+2) dimer MEBF pair, \(S_1S_0\)--\(T_1T_1\), with the triplet pair coupled to total singlet spin and all determinant components retained. (a) The \(16\times6=96\) determinant pairs. Each square's left and right halves identify its \(\alpha\) and \(\beta\) occupation-string pairs; hue encodes the right string and lightness the left string. The red and blue boxes highlight repeated occurrences of the pairs labeled \(\kappa_1\) and \(\lambda_1\). (b) The 24 unique \(\alpha\) pairs. The \(\beta\) channel contains the same pairs in this example, so the 192 occurrences require only 24 PDDC evaluations.}
\label{fig:si-string-reuse}
\end{figure*}

After AHPC, different determinant pairs can require the same cofactor evaluation. Each string follows the orbital order of its own MEBF. Each retained determinant pair produces two occurrences, one in each spin channel. A repeated pair selects the same effective active-space overlap matrix and the same selected Hamiltonian coefficients, so the corresponding PDDC results can be evaluated once and reused. Figure~\ref{fig:si-string-reuse} illustrates this reduction: 96 determinant pairs generate 192 single-spin pair occurrences but only 24 unique pairs.

For each unique pair labeled by \(\rho\), we retain the determinant \(\mathcal C_\rho^{(0)}\), the first-cofactor matrix \(\mathcal C_\rho^{(1)}\), and the directly contracted same-spin second-order scalar \(\mathcal R_\rho^{(2)}\). These quantities are defined in main-text Section~\ref*{manu-sec:manu-pddc}, with \(\rho\) identifying the selected occupation-string pair instead of the spin-channel label \(\sigma\). The first-cofactor entries are embedded according to main-text Eq.~\ref*{manu-eq:manu-15}; the overlap, one-electron, and two-electron matrix elements follow main-text Eqs.~\ref*{manu-eq:manu-12}, \ref*{manu-eq:manu-17}, and~\ref*{manu-eq:manu-20}. PDDC results are reused only within one MEBF pair. Under the spin-independent spatial-orbital and closed-shell inactive-space conditions of main-text Section~\ref*{manu-sec:manu-ahpc}, the two spin channels share a cofactor evaluation when both the left and the right occupied-orbital lists coincide.

For a fixed MEBF pair \((\mu,\nu)\), \(\mathcal E_{\mu\nu}\) contains the determinant pairs retained after CI-product screening, with \(N_{\mathrm{SD\text{-}pair}}^{\mu\nu}=|\mathcal E_{\mu\nu}|\). Each retained pair \((I,J)\) determines an \(\alpha\) occupation-string pair labeled by \(\kappa(I,J)\) and a \(\beta\) pair labeled by \(\lambda(I,J)\). The sets \(\mathcal U_\alpha\) and \(\mathcal U_\beta\) contain the unique labels in the two channels. The MEBF-pair superscript on these sets is suppressed below. Summing the CI contributions with the same combination of pair labels gives

\begin{equation}
W_{\kappa\lambda}^{\mu\nu}
=\sum_{\substack{(I,J)\in\mathcal E_{\mu\nu}\\
\kappa(I,J)=\kappa,\;\lambda(I,J)=\lambda}}
m_{IJ}^{\mu\nu}C_I^{(\mu)}C_J^{(\nu)}s_I^{(\mu)}s_J^{(\nu)}.
\label{eq:si-reuse-weight}
\end{equation}
Here \(s_I^{(\mu)}s_J^{(\nu)}\) retains the fermionic phases associated with canonical occupation ordering, and \(m_{IJ}^{\mu\nu}\) is the symmetry multiplicity when only one triangle of a Hermitian diagonal MEBF block is stored; it is unity otherwise. For \(\hat O\in\{\hat H,\hat 1\}\), the determinant-pair matrix element \(\mathcal M_{\kappa\lambda}^{(O)}\) is assembled from the reusable PDDC results and the fixed AHPC coefficients. The MEBF matrix element is then

\begin{equation}
O_{\mu\nu}
=\sum_{\kappa\in\mathcal U_\alpha}
\sum_{\lambda\in\mathcal U_\beta}
W_{\kappa\lambda}^{\mu\nu}\mathcal M_{\kappa\lambda}^{(O)}.
\label{eq:si-reuse-assembly}
\end{equation}

Every retained determinant pair enters its corresponding weight with its original CI coefficients, phase, and multiplicity. Equation~\ref{eq:si-reuse-assembly} is therefore an exact regrouping of the screened CI sum. A single-spin pair can recur in several combinations \((\kappa,\lambda)\) with different partners in the other spin channel.

The evaluations of unique occupation-string pairs are indexed by \(\mathcal U=\mathcal U_\alpha\cup\mathcal U_\beta\), with \(|\mathcal U|=|\mathcal U_\alpha|+|\mathcal U_\beta|-|\mathcal U_\alpha\cap\mathcal U_\beta|\). Thus the number of evaluations decreases from \(2N_{\mathrm{SD\text{-}pair}}^{\mu\nu}\) to \(|\mathcal U|\), while all retained CI-weighted contributions remain in the assembly. Pairs from different MEBF pairs are counted and evaluated separately. Main-text Section~\ref*{manu-sec:manu-reuse-results} reports the measured count reductions, Section~\ref{sec:si-reuse-data} gives the detailed statistics, and Section~\ref{sec:si-cost-pddc} gives the cost and storage estimates.

\hypertarget{sec:si-pddc-details}{%
\section{Supplementary Details of PDDC}\label{sec:si-pddc-details}}

The Faddeev--LeVerrier/Newton construction and the direct contraction of the second determinant derivative with the same-spin coefficient tensor are defined in Section~\ref*{manu-sec:manu-pddc} of the main text. This section gives the general matrix-polynomial construction and its binary rescaling convention, together with the derivatives that establish the index ordering of the PDDC contraction. The operation count and memory requirements are collected separately in Section~\ref{sec:si-cost-memory}.

\subsection{General Matrix-Polynomial Construction}\label{sec:si-pddc-polynomials}

Here, \(\mathbf M\) is the general \(n\times n\) matrix used to present the recurrence in main-text Eq.~\ref*{manu-eq:manu-28}. Its coefficients \(e_m\) are defined by the characteristic polynomial

\begin{equation}
\det(z\mathbf I-\mathbf M)
=\sum_{m=0}^{n}(-1)^m e_m z^{n-m},\qquad e_0=1.
\label{eq:si-pddc-polynomial-forms}
\end{equation}
Here, \(z\) is the characteristic-polynomial variable. The Newton matrices and their terminal values are given in main-text Eq.~\ref*{manu-eq:manu-28}. For \(n=0\), the determinant of the empty matrix is unity, the first-cofactor matrix is empty, and the contracted second-order scalar is zero. For \(n=1\), the first-cofactor matrix is \([1]\) and the contracted second-order scalar is zero. For nonempty matrices, the implementation normalizes the input by an integer power of two before polynomial evaluation and restores the determinant and first-cofactor outputs according to their homogeneity degrees \(n\) and \(n-1\), together with degree \(n-2\) for the contracted second derivative when \(n\ge2\).

\subsection{Component Derivatives for the Direct Same-Spin Contraction}\label{sec:si-pddc-component-derivatives}

Taking the matrix direction \(\mathbf E\) in main-text Eq.~\ref*{manu-eq:manu-30} to have a single unit entry at \((k,l)\) gives the component derivatives for \(\mathbf M=\mathbf X_{\mathrm{A,A}}^{\mathrm{eff}}\) in the selected spin channel:

\begin{equation}
\frac{\partial e_r}{\partial(X_{\mathrm{A,A}}^{\mathrm{eff}})_{kl}}=(\mathbf N_{r-1})_{lk},
\qquad
\frac{\partial(\left(\mathbf X_{\mathrm{A,A}}^{\mathrm{eff}}\right)^{\,m})_{ji}}{\partial(X_{\mathrm{A,A}}^{\mathrm{eff}})_{kl}}
=\sum_{q=0}^{m-1}(\left(\mathbf X_{\mathrm{A,A}}^{\mathrm{eff}}\right)^{\,q})_{jk}(\left(\mathbf X_{\mathrm{A,A}}^{\mathrm{eff}}\right)^{\,m-1-q})_{li}.
\label{eq:si-pddc-component-derivatives}
\end{equation}
Differentiating the terminal Newton polynomial and contracting with the fixed coefficient tensor gives the two index patterns \(\mathscr B_{\mathbf R}\) and \(\mathscr P_{\mathbf R}\) in main-text Eq.~\ref*{manu-eq:manu-31}. The orientations \((ji,lk)\) and \((jk,li)\) follow directly from Eq.~\ref{eq:si-pddc-component-derivatives} for a general, possibly nonsymmetric effective active-space overlap matrix. For \(\mathbf M=\mathbf X_{\mathrm{A,A}}^{\mathrm{eff}}\) in the selected spin channel and \(\mathbf R=\mathbf R_\sigma\), these component derivatives give the explicit NOCI contraction in main-text Eq.~\ref*{manu-eq:manu-32}, with \(e_m\) and \(\mathbf N_m\) evaluated for the selected effective active-space overlap matrix.

\hypertarget{sec:si-cost-memory}{%
\section{Computational Cost and Memory Requirements}\label{sec:si-cost-memory}}

\hypertarget{sec:si-cost-precontraction}{%
\subsection{AHPC MEBF-Pair Precontraction}\label{sec:si-cost-precontraction}}

The number of doubly occupied inactive spatial orbitals on each side is $n_{\mathrm I}$, and the retained CommonOrb orbital-pair count is $N_{\mathrm{orb\text{-}pair}}$. A representative dense construction bound, generalizing the case with equal numbers of left and right active-space orbitals, is

\begin{equation}
T_{\mathrm{AHPC,2e}}=O\!\left[N_{\mathrm{Chol}}N_{\mathrm{orb\text{-}pair}}\{n_{\mathrm I}^2+n_{\mathrm I}(n_{\mathrm A}^{\mathrm L}+n_{\mathrm A}^{\mathrm R})+n_\xi\}+N_{\mathrm{Chol}}n_\xi^2\right].
\label{eq:si-S34}
\end{equation}

The first term accounts for contractions of Cholesky factors with inactive and residual orbital coefficients; the second bounds the dense construction of the Coulomb and exchange coefficient matrices indexed by two residual-orbital pairs. The precise wall time depends on contraction order and the Cholesky-vector and orbital-pair index block sizes. The storage required for the AHPC coefficients and orbital matrices retained for subsequent determinant-pair calculations has leading order

\begin{equation}
M_{\mathrm{AHPC}}^{\mathrm{persist}}=O\!\left[n_\xi^2+n_{\mathrm{orb}}(n_{\mathrm A}^{\mathrm L}+n_{\mathrm A}^{\mathrm R})+n_\xi\right],
\label{eq:si-S35}
\end{equation}
including the Coulomb and exchange coefficient matrices indexed by two residual-orbital pairs, left and right residual orbital coefficients, and coefficient vectors coupling the inactive density to residual-orbital outer products. The temporary memory required during precontraction depends on the chosen Cholesky-vector and orbital-pair index block sizes and is bounded by the corresponding subsets of the Cholesky factors and orbital and Hamiltonian coefficients. The measured peak memory is therefore reported separately from the asymptotic storage of the retained data in Eq.~\ref{eq:si-S35}.

\hypertarget{sec:si-cost-pddc}{%
\subsection{Occupation-String-Pair Reuse and PDDC Cost}\label{sec:si-cost-pddc}}

The effective active-space overlap matrix selected by each unique occupation-string pair \(\rho\in\mathcal U\) has order \(n_{\mathrm A,\rho}^{\mathrm{occ}}\), the number of occupied active-space orbitals in its spin channel. The cofactor data retained for subsequent CI assembly over \(\mathcal U\) consist of \(\mathcal C_\rho^{(0)}\), \(\mathcal R_\rho^{(2)}\), and the selected first-cofactor entries for each pair. Their storage scales as

\begin{equation}
M_{\mathrm{cof}}
=O\!\left[
|\mathcal U|+
\sum_{\rho\in\mathcal U}
\left(n_{\mathrm A,\rho}^{\mathrm{occ}}\right)^2
\right],
\label{eq:si-S36}
\end{equation}

The estimate excludes the aggregated CI-weight matrix, fixed MEBF-pair coefficients, and temporary storage. For one evaluation, the temporary arrays storing matrix powers and other PDDC polynomial intermediates require \(O[(n_{\mathrm A,\sigma}^{\mathrm{occ}})^3]\) memory, while the dense coefficient tensor \(\mathbf R_\sigma\) requires \(O[(n_{\mathrm A,\sigma}^{\mathrm{occ}})^4]\) storage. These are separate from the unique-pair results retained for subsequent CI assembly in Eq.~\ref{eq:si-S36}.

For one PDDC evaluation with \(n=n_{\mathrm A,\sigma}^{\mathrm{occ}}\), fifth-order work is obtained by first contracting the fixed four-index coefficient tensor with each required matrix power and reusing the resulting \(n\times n\) intermediates throughout the polynomial sums. There are \(O(n)\) distinct powers, each requiring \(O(n^4)\) contraction work. The subsequent \(O(n^2)\) matrix inner products require \(O(n^4)\) work in total, so the partial contractions dominate at \(O(n^5)\). Storing their matrix intermediates requires \(O(n^3)\) temporary storage, separate from the coefficient tensor.

Without occupation-string-pair reuse, the occurrence-wise PDDC work scales as

\begin{equation}
T_{\mathrm{PDDC,occ}}
=O\!\left[
\sum_{(I,J)\in\mathcal E_{\mu\nu}}
\left\{
\left(n_{\mathrm A,\kappa(I,J)}^{\mathrm{occ}}\right)^5+
\left(n_{\mathrm A,\lambda(I,J)}^{\mathrm{occ}}\right)^5
\right\}
\right].
\label{eq:si-S37}
\end{equation}

Exact reuse instead gives the total \(\det\)-derivative arithmetic

\begin{equation}
T_{\mathrm{PDDC,reuse}}
=O\!\left[
\sum_{\rho\in\mathcal U}
\left(n_{\mathrm A,\rho}^{\mathrm{occ}}\right)^5
\right].
\label{eq:si-S38}
\end{equation}

The ratio of these two expressions provides a cost-weighted measure of the theoretical gain from occupation-string-pair reuse and reduces to \(2N_{\mathrm{SD\text{-}pair}}^{\mu\nu}/|\mathcal U|\) when every occupation-string pair has the same number of occupied active-space orbitals.

Storage of the aggregated CI weights counts only combinations present among the retained determinant pairs and is at most linear in \(N_{\mathrm{SD\text{-}pair}}^{\mu\nu}\). These estimates describe the PDDC evaluations; the complete NOCI calculation also includes CI-weighted assembly and the opposite-spin Coulomb contraction.

\subsection{Computational Dimensions of Molecular Systems}\label{sec:si-computational-dimensions}

Table~\ref{tab:si-production-dimensions} summarizes the numbers of AO functions, CommonOrb functions, Cholesky vectors, and MEBFs, together with the monomer active spaces, for the molecular systems studied.

\begin{table}[!htbp]
\centering
\caption{Computational dimensions of the molecular systems studied. Active spaces refer to neutral monomers; the corresponding cationic and anionic fragment states contain one fewer and one additional electron, respectively, in the same active-space orbitals.}
\label{tab:si-production-dimensions}
{\small
\setlength{\tabcolsep}{4pt}
\begin{tabular}{@{}lrrrrl@{}}
\toprule
System & \shortstack{AO\\functions} & \shortstack{CommonOrb\\functions} & \shortstack{Cholesky\\vectors} & MEBFs & \shortstack{Monomer\\active space} \\
\midrule
Benzene dimer & 132 & 84 & 1822 & 5 & CAS(6,6) \\
INDO dimer & 772 & 322 & 4004 & 7 & CAS(8,8) \\
Pentacene dimer & 756 & 282 & 3852 & 6 & CAS(6,6) \\
Pentacene trimer & 1134 & 370 & 5778 & 6 & CAS(6,6) \\
\bottomrule
\end{tabular}}
\end{table}

\hypertarget{sec:si-benzene-validation}{%
\section{Benzene-Dimer Numerical Validation}\label{sec:si-benzene-validation}}

This section documents the deliberately designed benzene-dimer benchmark summarized in Table~\ref*{manu-tab:manu-gronor-validation} of the main text. It compares the complete NOCI Hamiltonian and overlap matrices and the resulting energies with GronOR, covering matrix elements of different magnitudes and determinant pairs with strongly rank-deficient occupied-orbital overlaps.

\hypertarget{sec:si-validation-settings}{%
\subsection{Benchmark definition and computational settings}\label{sec:si-validation-settings}}

\begin{figure}[!htbp]
\centering
\includegraphics[width=\textwidth]{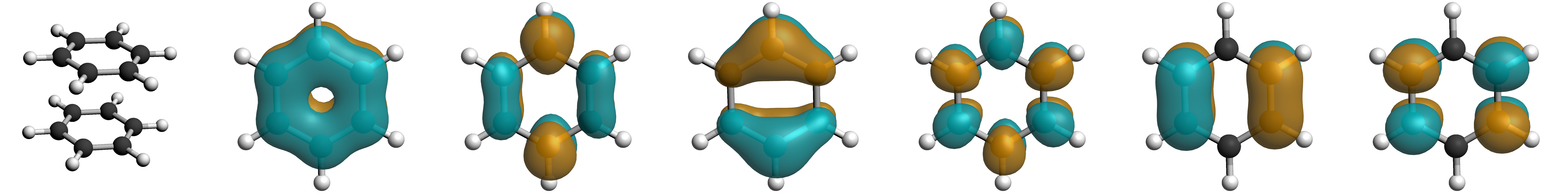}
\caption{Benzene dimer geometry (left) and monomer CAS(6,6) active-space orbitals.}
\label{fig:si-benzene-structure-orbitals}
\end{figure}

The benchmark uses a cofacial benzene dimer with a 3.0000~\AA\ interplanar separation and \(S_0\)-optimized monomer geometries. The basis set is ANO-XS-VDZ. Neutral \(S_0/S_1/T_1\) fragments use CAS(6,6), while \(D^+\) and \(D^-\) use CAS(5,6) and CAS(7,6), respectively, with the same six active-space orbitals. The five MEBFs are \(S_0S_0\), \(S_1S_0\), \(T_1T_1\), \(D^+D^-\), and \(D^-D^+\). A CommonOrb threshold of \(10^{-4}\) gives 84 orbitals, and both diagonal and off-diagonal CI coefficient-product screening thresholds are \(10^{-4}\). Figure~\ref{fig:si-benzene-structure-orbitals} shows the dimer geometry and monomer active-space orbitals.

Fragment calculations use OpenMolcas 26.02 with the orbital-order modification described in Section~\ref{sec:si-openmolcas-order}. The GronOR 25.06 reference run uses its 25.03 matrix-element implementation with eight MPI ranks and a singularity threshold of \(10^{-12}\); both AHPC-NOCI-F calculations use eight CPU threads in NOCI.jl.

GronOR and AHPC-NOCI-F (4-index ERIs) share the fragment wave functions, MEBFs, one-electron integrals, CommonOrb basis, retained determinant pairs, and 6,374,235 packed two-electron integrals. AHPC-NOCI-F (Cholesky ERIs) instead contracts 1822 CommonOrb-basis Cholesky vectors over 3570 orbital pairs, generated by Cholesky decomposition in SEWARD with the same settings used for the packed four-index data.

\hypertarget{sec:si-openmolcas-order}{%
\subsection{OpenMolcas desymmetrization and orbital-order preservation}\label{sec:si-openmolcas-order}}

The fragment calculations were performed with OpenMolcas 26.02\cite{aquilante2020JCP_openmolcas}. Default EXPBAS desymmetrization reorders orbitals by energy, while the occupation strings in the associated \texttt{VecDet} file refer to the original orbital positions. We therefore introduced the \texttt{GUGAORDER} keyword in EXPBAS to preserve the symmetry-adapted orbital order and maintain the correspondence between exported orbitals and determinant occupations. The desymmetrization input was

\begin{verbatim}
&EXPBAS
    NOEXpand
    DESYmmetrize
    GUGAORDER
END OF INPUT
\end{verbatim}

\hypertarget{sec:si-nullity-validation}{%
\subsection{Retained determinant pairs and GronOR nullity classes}\label{sec:si-nullity-validation}}

Table~\ref{tab:si-gronor-nullity} reports the determinant-pair counts for all 15 distinct MEBF pairs. Only 0.588\% of the formal determinant pairs survive the common \(10^{-4}\) coefficient-product threshold. Of the retained pairs, 98.7\% have rank-deficient occupied-orbital overlap matrices at GronOR's \(10^{-12}\) corresponding-overlap threshold, with the \(\omega\ge3\) class accounting for 63.7\%.

\begin{table}[htbp]
\centering
\caption{Per-MEBF-pair formal and screened determinant counts and GronOR corresponding-overlap nullity classification for the benzene-dimer validation.}
\label{tab:si-gronor-nullity}
\small
\begin{tabular}{@{}lrrrrrr@{}}
\toprule
MEBF pair & Formal pairs & Retained & $\omega=0$ & $\omega=1$ & $\omega=2$ & $\omega\ge3$ \\
\midrule
$S_0S_0/S_0S_0$ & 8,817,900 & 38,017 & 1,216 & 0 & 14,800 & 22,001 \\
$S_1S_0/S_0S_0$ & 21,498,880 & 132,344 & 0 & 12,490 & 25,250 & 94,604 \\
$S_1S_0/S_1S_0$ & 13,109,760 & 114,002 & 2,366 & 0 & 33,828 & 77,808 \\
$T_1T_1/S_0S_0$ & 50,220,040 & 266,504 & 5,448 & 0 & 101,906 & 159,150 \\
$T_1T_1/S_1S_0$ & 61,235,200 & 471,760 & 0 & 42,852 & 96,292 & 332,616 \\
$T_1T_1/T_1T_1$ & 71,526,780 & 472,963 & 14,004 & 0 & 190,436 & 268,523 \\
$D^+D^-/S_0S_0$ & 20,255,976 & 90,878 & 0 & 9,680 & 20,782 & 60,416 \\
$D^+D^-/S_1S_0$ & 24,698,880 & 152,944 & 3,502 & 0 & 57,134 & 92,308 \\
$D^+D^-/T_1T_1$ & 57,695,040 & 302,796 & 0 & 31,216 & 66,892 & 204,688 \\
$D^+D^-/D^+D^-$ & 11,637,900 & 55,762 & 1,834 & 0 & 23,670 & 30,258 \\
$D^-D^+/S_0S_0$ & 20,255,976 & 90,878 & 0 & 9,680 & 20,782 & 60,416 \\
$D^-D^+/S_1S_0$ & 24,698,880 & 152,944 & 3,502 & 0 & 57,134 & 92,308 \\
$D^-D^+/T_1T_1$ & 57,695,040 & 302,796 & 0 & 31,216 & 66,892 & 204,688 \\
$D^-D^+/D^+D^-$ & 23,270,976 & 111,416 & 3,560 & 0 & 47,360 & 60,496 \\
$D^-D^+/D^-D^+$ & 11,637,900 & 55,762 & 1,834 & 0 & 23,670 & 30,258 \\
\midrule
Total & 478,255,128 & 2,811,766 & 37,266 & 137,134 & 846,828 & 1,790,538 \\
\bottomrule
\end{tabular}
\end{table}

Six off-diagonal MEBF pairs have overlap values numerically zero at the printed GronOR precision and Hamiltonian elements of order \(10^{-10}\ E_{\mathrm h}\). The comparison therefore tests both sizeable matrix elements and those suppressed by cancellations or selection rules.

\hypertarget{sec:si-raw-matrices}{%
\subsection{Comparison of NOCI Matrix Elements}\label{sec:si-raw-matrices}}

Using the MEBF order \((S_0S_0,S_1S_0,T_1T_1,D^+D^-,D^-D^+)\), the GronOR unnormalized overlap matrix is

{\footnotesize
\begin{equation}
\mathbf S_{\mathrm{GronOR}}=\left(\begin{array}{@{}r@{.}l@{\hspace{4pt}}r@{.}l@{\hspace{4pt}}r@{.}l@{\hspace{4pt}}r@{.}l@{\hspace{4pt}}r@{.}l@{}}
0&8307508689 & 0&0000000000 & 0&0018797421 & 0&0000000000 & 0&0000000000\\
0&0000000000 & 0&8409942661 & 0&0000000000 & 0&0776681252 & -0&0756906737\\
0&0018797421 & 0&0000000000 & 0&8362749463 & 0&0000000000 & 0&0000000000\\
0&0000000000 & 0&0776681252 & 0&0000000000 & 0&8406349441 & -0&0167105792\\
0&0000000000 & -0&0756906737 & 0&0000000000 & -0&0167105792 & 0&8406277214\\
\end{array}\right),
\label{eq:si-S39}
\end{equation}
}

and the corresponding unnormalized Hamiltonian matrix (\(E_{\mathrm h}\)) is

{\scriptsize
\begin{equation}
\mathbf H_{\mathrm{GronOR}}=\left(\begin{array}{@{}r@{.}l@{\hspace{3pt}}r@{.}l@{\hspace{3pt}}r@{.}l@{\hspace{3pt}}r@{.}l@{\hspace{3pt}}r@{.}l@{}}
-383&2703928122 & -0&0000000006 & -0&8673182950 & 0&0000000000 & -0&0000000004\\
-0&0000000006 & -387&8543214286 & 0&0000000001 & -35&8342644014 & 34&9224268961\\
-0&8673182950 & 0&0000000001 & -385&5278632575 & -0&0000000002 & 0&0000000000\\
0&0000000000 & -35&8342644014 & -0&0000000002 & -387&5768196993 & 7&7129399803\\
-0&0000000004 & 34&9224268961 & 0&0000000000 & 7&7129399803 & -387&5734612223\\
\end{array}\right).
\label{eq:si-S40}
\end{equation}
}

Over all 15 independent matrix elements, AHPC-NOCI-F (4-index ERIs) differs from GronOR by at most \(4.8\times10^{-11}\) in \(S\) and \(3.6\times10^{-9}\ E_{\mathrm h}\) in \(H\). AHPC-NOCI-F (Cholesky ERIs) differs from AHPC-NOCI-F (4-index ERIs) by exactly zero in the overlap matrix and by at most \(1.9\times10^{-9}\ E_{\mathrm h}\) in the Hamiltonian matrix. Both representations use the same SEWARD Cholesky decomposition settings.

\hypertarget{sec:si-root-closure}{%
\subsection{Comparison of NOCI Energies}\label{sec:si-root-closure}}

\begin{table}[htbp]
\centering
\caption{Five generalized NOCI eigenvalues (\(E_{\mathrm h}\)) for the benzene-dimer validation.}
\label{tab:si-root-closure}
\small
\begin{tabular}{@{}crrr@{}}
\toprule
Root & GronOR & \shortstack{AHPC-NOCI-F\\(4-index ERIs)} & \shortstack{AHPC-NOCI-F\\(Cholesky ERIs)} \\
\midrule
1 & -461.3541883521 & -461.3541883521 & -461.3541883521 \\
2 & -461.1900628670 & -461.1900628670 & -461.1900628648 \\
3 & -461.0492504819 & -461.0492504819 & -461.0492504819 \\
4 & -461.0421557123 & -461.0421557123 & -461.0421557123 \\
5 & -461.0061117136 & -461.0061117136 & -461.0061117136 \\
\bottomrule
\end{tabular}
\end{table}

The maximum energy difference is \(3.3\times10^{-11}\ E_{\mathrm h}\) for AHPC-NOCI-F (4-index ERIs) versus GronOR and \(2.2\times10^{-9}\ E_{\mathrm h}\) for AHPC-NOCI-F (Cholesky ERIs) versus GronOR. The same-integral comparison therefore establishes agreement in both individual matrix elements and the resulting NOCI energies. 

\label{sec:si-rank-uniform-record}

For the AHPC-NOCI-F (4-index ERIs) calculation, the screened determinant-pair count is 2,811,766. The \(\alpha\) and \(\beta\) channels contain \(|\mathcal U_\alpha|=331,909\) and \(|\mathcal U_\beta|=331,871\) unique occupation-string pairs, with 331,807 pairs shared between the channels and \(|\mathcal U|=331,973\) unique pairs in their union. Relative to two occupation-string-pair occurrences per retained determinant pair, the evaluation-count reuse factor is \(R_{\mathrm{reuse}}^{\mathrm{eval}}=16.94\).

\hypertarget{sec:si-pddc-validation-data}{%
\section{PDDC Validation and Timing Data}\label{sec:si-pddc-validation-data}}

This section provides the detailed numerical data underlying the PDDC validation and scaling results in main-text Section~\ref*{manu-sec:manu-pddc-accuracy-cost}. Deterministic four-index coefficient tensors are used to validate the ordered-index contraction. The ordered-index evaluation contracts the polynomial expressions with the test coefficient tensor over all ordered index combinations \((i,j,k,l)\). The PDDC implementation used in the molecular calculations evaluates the same scalar using a compressed antisymmetric orbital-pair representation.

\hypertarget{sec:si-pddc-nocc6}{%
\subsection{Controlled high-precision validation with \texorpdfstring{\(n_{\mathrm A,\sigma}^{\mathrm{occ}}=6\)}{six occupied active-space orbitals per spin channel}}\label{sec:si-pddc-nocc6}}

Eight test matrices were constructed as \(LDU\), with fixed unit-triangular factors \(L,U\) and a diagonal matrix \(D\). The set contains one well-conditioned matrix, five near-singular matrices obtained by reducing one or two diagonal entries of \(D\), and two matrices of exact nullity 1 and 2 obtained by setting those entries to zero. Their entries are exactly representable in binary floating-point arithmetic. Reference values for the determinant, first cofactors, and contracted second-order scalar were computed independently of PDDC by explicitly expanding the determinant into signed permutation products and differentiating those products. These reference calculations used high-precision floating-point arithmetic with 256-bit precision, corresponding to approximately 77 significant decimal digits.

\begin{table}[!htbp]
\centering
\caption{Absolute errors relative to the high-precision permutation-expansion reference for the controlled \(n_{\mathrm A,\sigma}^{\mathrm{occ}}=6\) PDDC validation. For the near-singular cases, the listed values are the reduced diagonal entries of \(D\) in the \(LDU\) construction. The last column reports the error in the contracted second-order scalar \(\mathcal R^{(2)}\) evaluated by the PDDC implementation used in the molecular calculations.}
\label{tab:si-pddc-nocc6}
\small
\begin{tabular}{@{}lrrr@{}}
\toprule
Case & \(|\Delta\mathcal C^{(0)}|\) & \(\max_{ij}|\Delta\mathcal C_{ij}^{(1)}|\) & \(|\Delta\mathcal R_{\mathrm{PDDC}}^{(2)}|\) \\
\midrule
Well conditioned & 0 & \(7.105\times10^{-15}\) & \(9.170\times10^{-16}\) \\
One small entry, \(2^{-8}\) & 0 & \(8.882\times10^{-16}\) & \(4.816\times10^{-15}\) \\
One small entry, \(2^{-24}\) & \(1.361\times10^{-16}\) & \(3.997\times10^{-15}\) & \(1.411\times10^{-15}\) \\
One small entry, \(2^{-48}\) & \(8.865\times10^{-17}\) & \(1.769\times10^{-15}\) & \(1.204\times10^{-15}\) \\
Exact nullity 1 & 0 & \(8.882\times10^{-16}\) & \(1.371\times10^{-15}\) \\
Two small entries, \((2^{-8},2^{-12})\) & 0 & \(9.437\times10^{-16}\) & \(2.088\times10^{-15}\) \\
Two small entries, \((2^{-24},2^{-36})\) & \(3.763\times10^{-17}\) & \(9.983\times10^{-16}\) & \(9.070\times10^{-16}\) \\
Exact nullity 2 & 0 & \(6.661\times10^{-16}\) & \(5.622\times10^{-17}\) \\
\bottomrule
\end{tabular}
\end{table}

Across the set, the maximum Frobenius error in the complete first-cofactor matrix is \(9.421\times10^{-15}\), the largest ordered-index contraction error \(|\Delta\mathcal R^{(2)}|\) is \(5.074\times10^{-15}\), and the largest difference between the ordered-index and compressed orbital-pair evaluations is \(6.106\times10^{-15}\). The exact-nullity-two test has a nonzero contracted second-order contribution, while \(\mathcal C^{(0)}\) and all first cofactors vanish, providing a nontrivial check of PDDC at zero overlap.

\hypertarget{sec:si-pddc-larger-dim}{%
\subsection{Analytic Validation at Larger Matrix Dimensions}\label{sec:si-pddc-larger-dim}}

A second test uses diagonal matrices at \(n_{\mathrm A,\sigma}^{\mathrm{occ}}\in\{8,12,16,20,24\}\). Each dimension contains well-conditioned, \(2^{-32}\) near-singular, exact-nullity-one, and exact-nullity-two cases. For diagonal matrices, the determinant, first cofactors, and contracted second-order scalar have closed-form expressions. Reference values were computed from these expressions independently of PDDC: the determinant is the product of the diagonal entries, and the first and second cofactors are obtained from the corresponding complementary minors. The contracted second-order scalar is then obtained by summing the second cofactors with the test coefficient tensor. The reference calculations used 256-bit floating-point precision, corresponding to approximately 77 significant decimal digits. Table~\ref{tab:si-pddc-larger-dim} reports the worst error over the four regimes for each tested number of occupied active-space orbitals in one spin channel.

\begin{table}[!htbp]
\centering
\caption{Maximum absolute errors relative to the high-precision analytic reference over the four matrix conditions at each tested number of occupied active-space orbitals in one spin channel. Both second-order columns refer to the same contracted determinant derivative, defined in main-text Eq.~\ref*{manu-eq:manu-26}. The subscript \(\mathrm{ordered}\) denotes evaluation with the coefficient tensor indexed by all ordered combinations \((i,j,k,l)\); \(\mathrm{PDDC}\) denotes evaluation using the compressed antisymmetric orbital-pair representation employed in the molecular calculations.}
\label{tab:si-pddc-larger-dim}
\small
\begin{tabular}{@{}rrrrr@{}}
\toprule
\(n_{\mathrm A,\sigma}^{\mathrm{occ}}\) & \(|\Delta\mathcal C^{(0)}|\) & \(\max|\Delta\mathcal C^{(1)}|\) & \(|\Delta\mathcal R_{\mathrm{ordered}}^{(2)}|\) & \(|\Delta\mathcal R_{\mathrm{PDDC}}^{(2)}|\) \\
\midrule
8  & \(1.275\times10^{-16}\) & \(3.062\times10^{-15}\) & \(3.801\times10^{-15}\) & \(1.057\times10^{-15}\) \\
12 & \(8.279\times10^{-16}\) & \(8.022\times10^{-14}\) & \(6.427\times10^{-14}\) & \(3.685\times10^{-14}\) \\
16 & \(1.770\times10^{-15}\) & \(1.269\times10^{-12}\) & \(1.385\times10^{-12}\) & \(4.195\times10^{-13}\) \\
20 & \(1.250\times10^{-14}\) & \(1.601\times10^{-11}\) & \(3.577\times10^{-12}\) & \(9.163\times10^{-12}\) \\
24 & \(3.513\times10^{-13}\) & \(2.014\times10^{-10}\) & \(1.889\times10^{-10}\) & \(2.535\times10^{-10}\) \\
\bottomrule
\end{tabular}
\end{table}

At every tested dimension, the nullity-two case has a nonzero contracted second derivative. Combined with the eight controlled \(n_{\mathrm A,\sigma}^{\mathrm{occ}}=6\) tests, the analytic tests give 28 cases in total.

\hypertarget{sec:si-pddc-timing}{%
\subsection{Single-Core PDDC Timing}\label{sec:si-pddc-timing}}

Timing was performed on the server described in the main text using one AMD EPYC 7542 CPU core, Julia 1.12.6, one Julia thread, and one OpenBLAS thread. For each tested number of occupied active-space orbitals in one spin channel, eight well-conditioned input matrices and the corresponding same-spin Coulomb-minus-exchange coefficient tensor were prepared before timing. Program compilation and allocation of temporary arrays were also completed before timing. Five repeated timing measurements were then performed, reusing the allocated arrays. Table~\ref{tab:si-pddc-timing} reports the median and range of the time per PDDC evaluation.

\begin{table}[!htbp]
\centering
\caption{Single-core PDDC timings for one complete PDDC evaluation of the determinant, first cofactors, and contracted same-spin second-order scalar. Times are in microseconds per evaluation.}
\label{tab:si-pddc-timing}
\small
\begin{tabular}{@{}rrrrr@{}}
\toprule
\(n_{\mathrm A,\sigma}^{\mathrm{occ}}\) & Evaluations/round & Median & Minimum & Maximum \\
\midrule
2  & 2,000,000 & 0.3 & 0.3 & 0.3 \\
4  & 474,215   & 2.1 & 2.1 & 2.1 \\
8  & 57,405    & 17.5 & 17.4 & 17.6 \\
12 & 10,232    & 97.8 & 97.6 & 98.0 \\
16 & 2,911     & 340.6 & 339.6 & 340.8 \\
20 & 1,022     & 980.2 & 979.4 & 982.6 \\
24 & 423       & 2374.9 & 2367.3 & 2377.0 \\
\bottomrule
\end{tabular}
\end{table}

A log--log fit of the per-dimension medians over the tested range \(n_{\mathrm A,\sigma}^{\mathrm{occ}}\in\{8,12,16,20,24\}\) gives a slope of 4.46. The measured scaling is consistent with the fifth-order operation count derived in Section~\ref{sec:si-cost-pddc}.

\hypertarget{sec:si-pddc-memory}{%
\subsection{Storage of Polynomial Intermediates and the Same-Spin Coefficient Tensor}\label{sec:si-pddc-memory}}

With double-precision floating-point numbers (8 bytes each), the measured storage of the reusable arrays holding the PDDC polynomial intermediates equals \(8[2(n_{\mathrm A,\sigma}^{\mathrm{occ}})^3+4(n_{\mathrm A,\sigma}^{\mathrm{occ}})^2+n_{\mathrm A,\sigma}^{\mathrm{occ}}+1]\) bytes at every tested dimension. The same-spin Coulomb-minus-exchange coefficient tensor \(\mathbf R_\sigma\) is a four-index quantity with dense fourth-order storage. The implementation retains its antisymmetric same-spin content in a compressed pair-index representation with \(N_{\mathrm H}=n_{\mathrm A,\sigma}^{\mathrm{occ}}(n_{\mathrm A,\sigma}^{\mathrm{occ}}-1)/2\), for which the stored coefficient tensor requires \(8N_{\mathrm H}^2\) bytes. The measured coefficient-tensor storage agrees with this expression at every tested dimension.

The arrays holding the polynomial intermediates and the separately stored coefficient tensor therefore have cubic and fourth-order storage, respectively. The latter is selected from the fixed MEBF-pair coefficients according to the active-space orbital occupations.

\section{INDO Dimer Performance Data}\label{sec:si-performance-data}

\subsection{Scientific input and resource allocations}

\begin{figure}[!htbp]
\centering
\includegraphics[width=\textwidth]{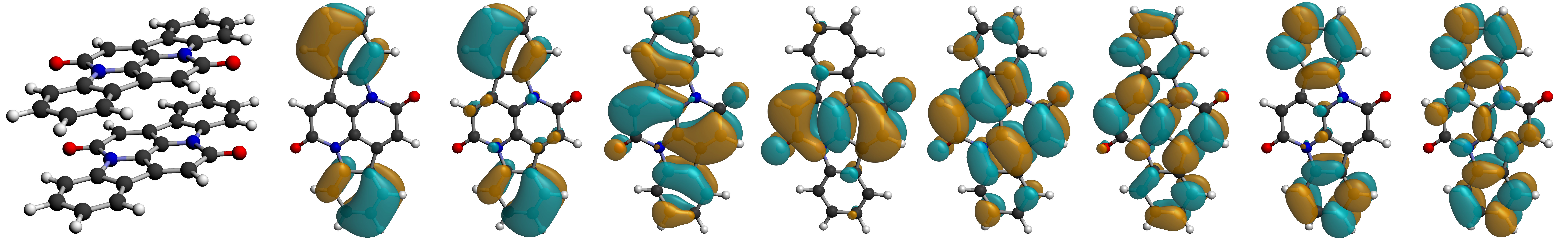}
\caption{INDO dimer geometry (left) and monomer CAS(8,8) active-space orbitals.}
\label{fig:si-indo-structure-orbitals}
\end{figure}

The indolonaphthyridine dimer contains two parallel monomers at a separation of 4.0~\AA. The dimer wave function expansion is CAS(8+8, 8+8), the notation used for this benchmark by Straatsma et al.\cite{straatsma2022JCTC_gronor}: each neutral monomer contributes an active space of eight electrons in eight orbitals, while the cationic and anionic doublet fragments are CAS(7,8) and CAS(9,8), respectively. The seven MEBFs are \(S_0S_0\), \(S_1S_0\), \(S_0S_1\), \(S_1S_1\), \(T_1T_1\), \(D^-D^+\), and \(D^+D^-\). ANO-RCC-VDZP gives 772 AO basis functions; the reduced CommonOrb space contains 322 orbitals and 4004 MO Cholesky vectors. The CommonOrb threshold is \(10^{-5}\), and the diagonal/off-diagonal CI coefficient-product screening thresholds are \(10^{-5}/10^{-5}\). The 28 distinct MEBF pairs contain 182,241,130 retained determinant pairs. Figure~\ref{fig:si-indo-structure-orbitals} shows the dimer geometry and monomer active-space orbitals.

All ten NOCI.jl calculations use the same fragment wave functions, integrals and screening thresholds. The calculations use a Gigabyte G292-Z20 server with one AMD EPYC 7542 CPU (32 physical cores), eight Tesla V100-PCIE GPUs, and 256~GB of memory. CPU allocations use distinct physical cores without simultaneous multithreading, with one BLAS thread per process.

The CPU-only series uses 1, 2, 4, 8, 16, and 32 physical cores. The GPU calculations use 1, 2, 4 or 8 V100s with one physical CPU core per GPU.

\subsection{Timing Boundaries and Complete NOCI Timings}

NOCI solution time includes reading the inputs and MO Cholesky vectors, MEBF construction, AHPC, identification of distinct occupation-string pairs, PDDC, CI-weighted matrix assembly and diagonalization. CommonOrb preparation and SEWARD/MOTRA integral transformation precede timing. Full-process time also includes Julia startup, output and termination. The peak resident memory used by the CPU process is measured over the full run; GPU memory is excluded. Elapsed times are taken directly from the run log, with component timings reported separately. The main-text performance figure reports the full-process column of Table~\ref{tab:si-indo-timing}; the scaling fits of Section~\ref{sec:si-indo-scaling-analysis} use the NOCI-solution column.

{\small
\begin{table}[!htbp]
\centering
\caption{Complete INDO dimer timings. Allocations are physical CPU cores/GPU count; all times are in seconds.}\label{tab:si-indo-timing}
\small
\begin{tabular}{@{}lrrrr@{}}
\toprule
CPU / GPU & NOCI solution & Full process & ERI reading & Peak CPU memory / GiB \\
\midrule
8 / 8 & 94.9 & 146.0 & 1.5 & 6.311 \\
4 / 4 & 100.5 & 143.0 & 1.5 & 5.924 \\
2 / 2 & 122.2 & 165.9 & 1.9 & 6.055 \\
1 / 1 & 162.4 & 205.7 & 1.5 & 5.562 \\
32 / 0 & 90.3 & 132.0 & 1.5 & 4.137 \\
16 / 0 & 105.7 & 147.0 & 1.5 & 4.168 \\
8 / 0 & 138.1 & 179.5 & 1.5 & 4.120 \\
4 / 0 & 202.2 & 243.9 & 1.5 & 4.148 \\
2 / 0 & 330.2 & 373.6 & 1.9 & 4.280 \\
1 / 0 & 586.1 & 629.4 & 1.6 & 4.225 \\
\bottomrule
\end{tabular}
\end{table}
}

\subsection{Stage-resolved timings}

Table~\ref{tab:si-indo-stages} reports accumulated wall times over the 28 MEBF pairs for AHPC precontraction, construction of unique occupation-string pairs, PDDC/intermediate evaluation, and CI-weighted assembly. The PDDC time here includes construction of the same-spin coefficient tensor before contraction with the second cofactors. PDDC with a precomputed coefficient tensor is timed separately in Section~\ref{sec:si-pddc-timing}.

{\small
\begin{table}[!htbp]
\centering
\caption{INDO dimer component wall times accumulated across MEBF pairs, in seconds. AHPC denotes MEBF-pair precontraction, Unique-pair construction denotes identification of the unique occupation-string pairs; CI-weighted assembly denotes accumulation of their contributions with the retained determinant-pair weights.}\label{tab:si-indo-stages}
\small
\begin{tabular}{@{}lrrrr@{}}
\toprule
CPU / GPU & AHPC & \shortstack{Unique-pair\\construction} & PDDC/intermediates & \shortstack{CI-weighted\\assembly} \\
\midrule
8 / 8 & 38.8 & 15.6 & 9.5 & 10.6 \\
4 / 4 & 43.4 & 16.4 & 7.7 & 13.1 \\
2 / 2 & 53.6 & 17.2 & 10.5 & 20.6 \\
1 / 1 & 81.2 & 20.3 & 12.7 & 28.6 \\
32 / 0 & 27.5 & 15.0 & 4.5 & 26.5 \\
16 / 0 & 39.1 & 14.8 & 7.0 & 28.1 \\
8 / 0 & 64.4 & 15.9 & 12.5 & 28.5 \\
4 / 0 & 113.9 & 16.4 & 25.3 & 29.6 \\
2 / 0 & 216.3 & 17.5 & 45.6 & 33.8 \\
1 / 0 & 422.4 & 19.5 & 86.4 & 41.0 \\
\bottomrule
\end{tabular}
\end{table}
}

\subsection{CPU Scaling of the NOCI Calculation}\label{sec:si-indo-scaling-analysis}

\begin{figure}[!htbp]
\centering
\includegraphics[width=0.98\textwidth]{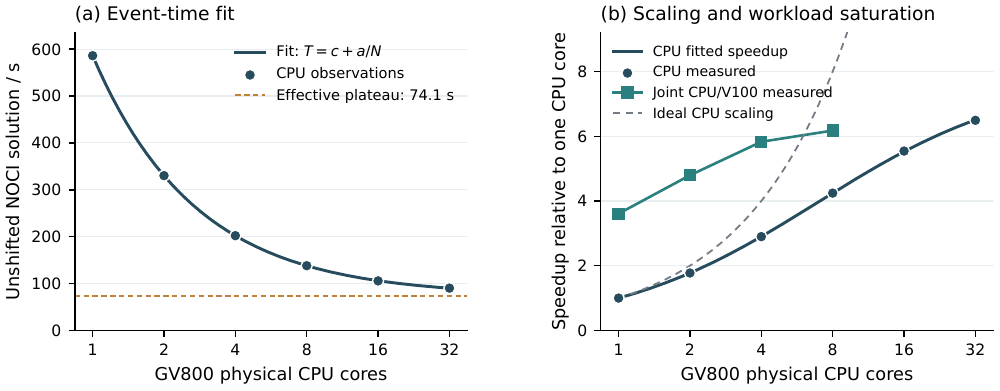}
\caption{Fixed-input INDO dimer scaling on the server described above. (a) Reported NOCI solution time and an ordinary-least-squares \(T_N=c+a/N\) fit for six CPU allocations; the dashed horizontal line indicates the descriptive fit intercept. (b) Speedups relative to one CPU core for CPU-only and joint CPU/V100 allocations, with the fitted CPU curve and the ideal \(N\)-fold guide.}
\label{fig:si-indo-scaling-fit}
\end{figure}

The six CPU-only NOCI solution times are fitted by ordinary least squares to \(T_N=c+a/N\), where \(N=1,2,4,8,16,32\) is the number of allocated physical cores. Each once-measured configuration receives equal weight. The resulting \(c=74.1~\mathrm{s}\) and \(a=512.1~\mathrm{s}\) give \(R^2>0.99999\), with a maximum absolute residual of 0.3~s (Figure~\ref{fig:si-indo-scaling-fit}).

\begin{figure}[!htbp]
\centering
\includegraphics[width=0.98\textwidth]{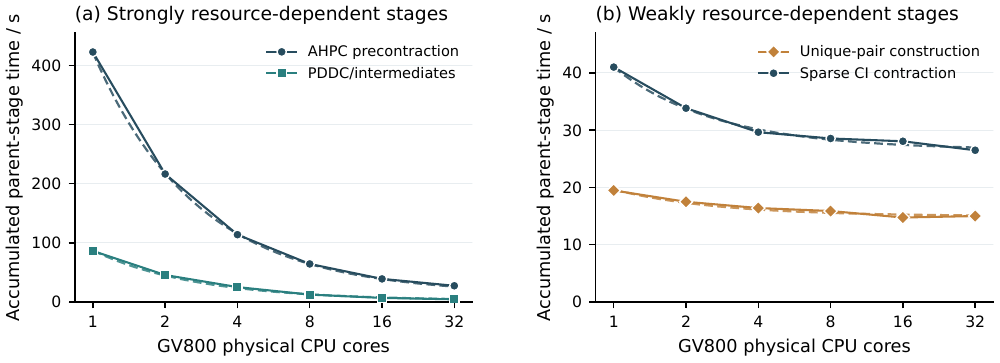}
\caption{Accumulated INDO dimer component times across 28 MEBF pairs. (a) Precontraction and PDDC/intermediate evaluation decrease strongly with CPU-core allocation. (b) Unique-pair construction and CI-weighted assembly change more modestly. Dashed curves show descriptive \(c+a/N\) fits.}
\label{fig:si-indo-stage-scaling}
\end{figure}

The accumulated AHPC and PDDC/intermediate stage times decrease from 422.4 to 27.5~s and from 86.4 to 4.5~s, respectively, between one and 32 CPU cores. Unique-pair construction and CI-weighted assembly decrease more modestly (Figure~\ref{fig:si-indo-stage-scaling}). Table~\ref{tab:si-indo-scaling-fits} gives the separate stage fits. At eight fixed CPU cores, adding eight V100s reduces the solution time from 138.1 to 94.9~s, with decreases in the AHPC and CI-weighted-assembly stage times.

{\small
\begin{table}[!htbp]
\centering
\caption{Descriptive \(c+a/N\) fits for the final CPU-only INDO dimer calculations. Stage times are summed over the 28 MEBF pairs. Each intercept is estimated from the fit.}\label{tab:si-indo-scaling-fits}
\small
\begin{tabular}{@{}lrrr@{}}
\toprule
Measured quantity & \(c\) / s & \(a\) / s & \(R^2\) \\
\midrule
NOCI solution & 74.1 & 512.1 & 0.999999 \\
AHPC precontraction & 13.3 & 408.3 & 0.999944 \\
PDDC/intermediates & 2.5 & 84.6 & 0.998970 \\
Unique-pair construction & 15.0 & 4.7 & 0.966827 \\
CI-weighted assembly & 26.5 & 14.5 & 0.993574 \\
\bottomrule
\end{tabular}
\end{table}
}

\subsection{Laptop and Published GronOR Reference Points}

The laptop calculation uses an AMD Ryzen AI 9 HX 370 processor with twelve Julia threads and no GPU; the calculation requires 97.5~s through the NOCI solution and 99.5~s from the start of the run log to run completion. The main-text performance figure shows the 99.5~s recorded wall time. This point is shown in main-text Figure~\ref*{manu-fig:manu-indo-performance} for comparison. The scaling fits use server timings alone.

The GronOR literature point is taken from Table~6 of Straatsma et al.\cite{straatsma2022JCTC_gronor}: 4096 Summit nodes give 39.7~s setup, 605.6~s Hamiltonian evaluation, and 645.3~s total for the published INDO dimer CAS(8+8, 8+8) seven-state calculation, with six V100 GPUs per Summit node (24,576 GPUs in total). The published and present calculations address the same molecular problem, defined by the same INDO dimer geometry, CAS(8+8, 8+8) wave function expansion, and 7 MEBFs.

\section{Occupation-String-Pair Reuse Data}\label{sec:si-reuse-data}

The counts use the occupation-string-pair and cross-spin sharing conventions of Section~\ref{sec:si-exact-reuse}. For each MEBF pair \((\mu,\nu)\), the tabulated ratio is \(R_{\mathrm{reuse}}^{\mu\nu}=2N_{\mathrm{SD\text{-}pair}}^{\mu\nu}/|\mathcal U^{\mu\nu}|\). The system-wide ratio in main-text Eq.~\ref*{manu-eq:manu-33} is calculated from summed occurrence and unique-pair counts. Pairs belonging to different MEBF pairs are counted separately.

The following tables give all 70 distinct MEBF pairs: 28 for INDO dimer and 21 for each pentacene aggregate. Counts refer to the determinant pairs retained after the specified screening, and the ratios are calculated before rounding. The count statistics were evaluated separately from the timing measurements and checked against the retained determinant-pair counts.

\subsection{INDO Dimer}

{\setstretch{1.0}\small
\begin{longtable}{@{}llrrrrr@{}}
\caption{INDO dimer: complete retained determinant-pair and unique occupation-string-pair counts.}\ArxivSaveLongtableLabel\\
\toprule
Left MEBF & Right MEBF & $N_{\mathrm{SD\text{-}pair}}$ & $|\mathcal U_\alpha|$ & $|\mathcal U_\beta|$ & $|\mathcal U|$ & $R_{\mathrm{reuse}}$ \\
\midrule
\endfirsthead
\toprule
Left MEBF & Right MEBF & $N_{\mathrm{SD\text{-}pair}}$ & $|\mathcal U_\alpha|$ & $|\mathcal U_\beta|$ & $|\mathcal U|$ & $R_{\mathrm{reuse}}$ \\
\midrule
\endhead
\midrule
\multicolumn{7}{r}{Continued on next page} \\
\endfoot
\bottomrule
\endlastfoot
$S_0S_0$ & $S_0S_0$ & 1,380,867 & 55,859 & 55,864 & 55,866 & 49.435 \\
$S_1S_0$ & $S_0S_0$ & 4,916,612 & 120,523 & 120,523 & 120,523 & 81.588 \\
$S_1S_0$ & $S_1S_0$ & 4,305,093 & 91,373 & 91,379 & 91,384 & 94.220 \\
$S_0S_1$ & $S_0S_0$ & 4,916,612 & 120,523 & 120,523 & 120,523 & 81.588 \\
$S_0S_1$ & $S_1S_0$ & 8,609,061 & 156,531 & 156,531 & 156,531 & 109.998 \\
$S_0S_1$ & $S_0S_1$ & 4,305,093 & 91,375 & 91,377 & 91,384 & 94.220 \\
$S_1S_1$ & $S_0S_0$ & 8,609,061 & 156,531 & 156,531 & 156,531 & 109.998 \\
$S_1S_1$ & $S_1S_0$ & 15,296,292 & 203,234 & 203,234 & 203,234 & 150.529 \\
$S_1S_1$ & $S_0S_1$ & 15,296,292 & 203,234 & 203,234 & 203,234 & 150.529 \\
$S_1S_1$ & $S_1S_1$ & 13,538,927 & 166,259 & 166,263 & 166,273 & 162.852 \\
$T_1T_1$ & $S_0S_0$ & 4,353,112 & 178,916 & 178,916 & 178,916 & 48.661 \\
$T_1T_1$ & $S_1S_0$ & 7,700,578 & 232,443 & 232,443 & 232,443 & 66.258 \\
$T_1T_1$ & $S_0S_1$ & 7,700,578 & 232,443 & 232,443 & 232,443 & 66.258 \\
$T_1T_1$ & $S_1S_1$ & 13,625,490 & 302,538 & 302,538 & 302,538 & 90.075 \\
$T_1T_1$ & $T_1T_1$ & 3,431,178 & 195,246 & 195,226 & 195,279 & 35.141 \\
$D^-D^+$ & $S_0S_0$ & 3,160,130 & 114,405 & 114,405 & 114,405 & 55.245 \\
$D^-D^+$ & $S_1S_0$ & 5,459,602 & 148,442 & 148,442 & 148,442 & 73.559 \\
$D^-D^+$ & $S_0S_1$ & 5,459,602 & 148,442 & 148,442 & 148,442 & 73.559 \\
$D^-D^+$ & $S_1S_1$ & 9,619,804 & 193,374 & 193,374 & 193,374 & 99.494 \\
$D^-D^+$ & $T_1T_1$ & 4,897,624 & 220,368 & 220,368 & 220,368 & 44.450 \\
$D^-D^+$ & $D^-D^+$ & 1,765,852 & 81,376 & 81,383 & 81,385 & 43.395 \\
$D^+D^-$ & $S_0S_0$ & 3,160,130 & 114,405 & 114,405 & 114,405 & 55.245 \\
$D^+D^-$ & $S_1S_0$ & 5,459,602 & 148,442 & 148,442 & 148,442 & 73.559 \\
$D^+D^-$ & $S_0S_1$ & 5,459,602 & 148,442 & 148,442 & 148,442 & 73.559 \\
$D^+D^-$ & $S_1S_1$ & 9,619,804 & 193,374 & 193,374 & 193,374 & 99.494 \\
$D^+D^-$ & $T_1T_1$ & 4,897,624 & 220,368 & 220,368 & 220,368 & 44.450 \\
$D^+D^-$ & $D^-D^+$ & 3,531,056 & 141,602 & 141,602 & 141,602 & 49.873 \\
$D^+D^-$ & $D^+D^-$ & 1,765,852 & 81,376 & 81,383 & 81,385 & 43.395 \\
\end{longtable}
\ArxivRestoreLongtableLabel{tab:si-indo-support}
}

\subsection{Pentacene dimer}

{\setstretch{1.0}\small
\begin{longtable}{@{}llrrrrr@{}}
\caption{Pentacene dimer: complete retained determinant-pair and unique occupation-string-pair counts.}\ArxivSaveLongtableLabel\\
\toprule
Left MEBF & Right MEBF & $N_{\mathrm{SD\text{-}pair}}$ & $|\mathcal U_\alpha|$ & $|\mathcal U_\beta|$ & $|\mathcal U|$ & $R_{\mathrm{reuse}}$ \\
\midrule
\endfirsthead
\toprule
Left MEBF & Right MEBF & $N_{\mathrm{SD\text{-}pair}}$ & $|\mathcal U_\alpha|$ & $|\mathcal U_\beta|$ & $|\mathcal U|$ & $R_{\mathrm{reuse}}$ \\
\midrule
\endhead
\midrule
\multicolumn{7}{r}{Continued on next page} \\
\endfoot
\bottomrule
\endlastfoot
$S_0S_0$ & $S_0S_0$ & 245,286 & 28,260 & 28,269 & 28,271 & 17.352 \\
$S_1S_0$ & $S_0S_0$ & 591,984 & 44,246 & 44,246 & 44,246 & 26.759 \\
$S_1S_0$ & $S_1S_0$ & 354,317 & 27,720 & 27,735 & 27,746 & 25.540 \\
$S_0S_1$ & $S_0S_0$ & 617,962 & 45,386 & 45,386 & 45,386 & 27.231 \\
$S_0S_1$ & $S_1S_0$ & 740,210 & 45,813 & 45,813 & 45,813 & 32.314 \\
$S_0S_1$ & $S_0S_1$ & 388,752 & 30,430 & 30,450 & 30,469 & 25.518 \\
$D^+D^-$ & $S_0S_0$ & 561,372 & 51,544 & 51,544 & 51,544 & 21.782 \\
$D^+D^-$ & $S_1S_0$ & 657,350 & 52,007 & 52,007 & 52,007 & 25.279 \\
$D^+D^-$ & $S_0S_1$ & 689,164 & 53,533 & 53,533 & 53,533 & 25.747 \\
$D^+D^-$ & $D^+D^-$ & 297,924 & 35,604 & 35,595 & 35,614 & 16.731 \\
$D^-D^+$ & $S_0S_0$ & 561,204 & 51,500 & 51,500 & 51,500 & 21.794 \\
$D^-D^+$ & $S_1S_0$ & 656,950 & 51,951 & 51,951 & 51,951 & 25.291 \\
$D^-D^+$ & $S_0S_1$ & 688,400 & 53,445 & 53,445 & 53,445 & 25.761 \\
$D^-D^+$ & $D^+D^-$ & 594,960 & 60,012 & 60,012 & 60,012 & 19.828 \\
$D^-D^+$ & $D^-D^+$ & 297,295 & 35,480 & 35,481 & 35,493 & 16.752 \\
$T_1T_1$ & $S_0S_0$ & 1,092,082 & 87,601 & 87,601 & 87,601 & 24.933 \\
$T_1T_1$ & $S_1S_0$ & 1,299,340 & 88,189 & 88,189 & 88,189 & 29.467 \\
$T_1T_1$ & $S_0S_1$ & 1,366,964 & 91,034 & 91,034 & 91,034 & 30.032 \\
$T_1T_1$ & $D^+D^-$ & 1,201,208 & 100,628 & 100,628 & 100,628 & 23.874 \\
$T_1T_1$ & $D^-D^+$ & 1,199,256 & 100,520 & 100,520 & 100,520 & 23.861 \\
$T_1T_1$ & $T_1T_1$ & 1,197,163 & 111,881 & 111,870 & 111,923 & 21.393 \\
\end{longtable}
\ArxivRestoreLongtableLabel{tab:si-dimer-support}
}

\subsection{Pentacene trimer}

{\setstretch{1.0}\small
\begin{longtable}{@{}llrrrrr@{}}
\caption{Pentacene trimer: complete retained determinant-pair and unique occupation-string-pair counts.}\ArxivSaveLongtableLabel\\
\toprule
Left MEBF & Right MEBF & $N_{\mathrm{SD\text{-}pair}}$ & $|\mathcal U_\alpha|$ & $|\mathcal U_\beta|$ & $|\mathcal U|$ & $R_{\mathrm{reuse}}$ \\
\midrule
\endfirsthead
\toprule
Left MEBF & Right MEBF & $N_{\mathrm{SD\text{-}pair}}$ & $|\mathcal U_\alpha|$ & $|\mathcal U_\beta|$ & $|\mathcal U|$ & $R_{\mathrm{reuse}}$ \\
\midrule
\endhead
\midrule
\multicolumn{7}{r}{Continued on next page} \\
\endfoot
\bottomrule
\endlastfoot
$S_0S_0S_0$ & $S_0S_0S_0$ & 1,783,772 & 239,005 & 239,026 & 239,035 & 14.925 \\
$S_1S_0S_0$ & $S_0S_0S_0$ & 4,190,786 & 434,643 & 434,643 & 434,643 & 19.284 \\
$S_1S_0S_0$ & $S_1S_0S_0$ & 2,437,515 & 259,447 & 259,543 & 259,740 & 18.769 \\
$D^+D^-S_0$ & $S_0S_0S_0$ & 3,869,828 & 450,255 & 450,255 & 450,255 & 17.189 \\
$D^+D^-S_0$ & $S_1S_0S_0$ & 4,449,058 & 469,777 & 469,777 & 469,777 & 18.941 \\
$D^+D^-S_0$ & $D^+D^-S_0$ & 1,980,059 & 277,859 & 277,885 & 277,926 & 14.249 \\
$D^-D^+S_0$ & $S_0S_0S_0$ & 3,867,004 & 449,501 & 449,501 & 449,501 & 17.206 \\
$D^-D^+S_0$ & $S_1S_0S_0$ & 4,435,668 & 467,515 & 467,515 & 467,515 & 18.976 \\
$D^-D^+S_0$ & $D^+D^-S_0$ & 3,947,704 & 488,484 & 488,484 & 488,484 & 16.163 \\
$D^-D^+S_0$ & $D^-D^+S_0$ & 1,968,787 & 275,805 & 275,815 & 275,867 & 14.273 \\
$T_1T_1S_0$ & $S_0S_0S_0$ & 7,006,864 & 791,389 & 791,389 & 791,389 & 17.708 \\
$T_1T_1S_0$ & $S_1S_0S_0$ & 7,893,076 & 812,960 & 812,960 & 812,960 & 19.418 \\
$T_1T_1S_0$ & $D^+D^-S_0$ & 7,104,276 & 831,613 & 831,613 & 831,613 & 17.086 \\
$T_1T_1S_0$ & $D^-D^+S_0$ & 7,080,872 & 828,954 & 828,954 & 828,954 & 17.084 \\
$T_1T_1S_0$ & $T_1T_1S_0$ & 6,417,406 & 865,884 & 865,919 & 866,106 & 14.819 \\
$T_1S_0T_1$ & $S_0S_0S_0$ & 7,006,864 & 791,389 & 791,389 & 791,389 & 17.708 \\
$T_1S_0T_1$ & $S_1S_0S_0$ & 7,893,076 & 812,960 & 812,960 & 812,960 & 19.418 \\
$T_1S_0T_1$ & $D^+D^-S_0$ & 7,104,276 & 831,613 & 831,613 & 831,613 & 17.086 \\
$T_1S_0T_1$ & $D^-D^+S_0$ & 7,080,872 & 828,954 & 828,954 & 828,954 & 17.084 \\
$T_1S_0T_1$ & $T_1T_1S_0$ & 12,833,400 & 1,488,898 & 1,488,898 & 1,488,898 & 17.239 \\
$T_1S_0T_1$ & $T_1S_0T_1$ & 6,417,406 & 865,877 & 865,926 & 866,106 & 14.819 \\
\end{longtable}
\ArxivRestoreLongtableLabel{tab:si-trimer-support}
}

\section{Pentacene Energies, Matrices, and Couplings}\label{sec:si-pentacene-data}

\subsection{Wave functions, integral settings, and electronic states}

The pentacene calculations use ANO-L-VDZP and state-specific neutral-monomer CAS(6,6) wave functions\cite{roos1980CP_casscf}; the cationic and anionic doublets use CAS(5,6) and CAS(7,6), respectively. The dimer and trimer have 756 and 1134 AO basis functions, reduced to CommonOrb spaces of 282 and 370 orbitals at a \(10^{-5}\) CommonOrb threshold. The diagonal/off-diagonal CI coefficient-product screening thresholds are \(10^{-5}/10^{-5}\). Both aggregates use SEWARD RICD Cholesky-decomposed two-electron integrals in the low-accuracy setting (CHO\_Low, Cholesky decomposition threshold \(10^{-4}\)), transformed to the CommonOrb representation by a parallel MOTRA calculation on the server described above, giving 3852 and 5778 CommonOrb MO Cholesky vectors for the dimer and trimer, respectively. 

\begin{figure}[!htbp]
\centering
\includegraphics[width=\textwidth]{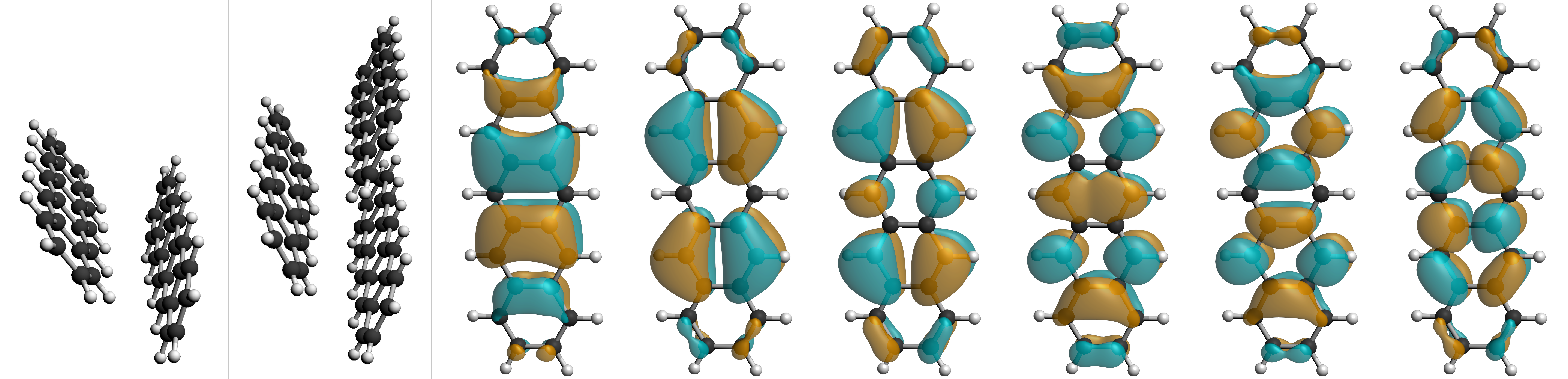}
\caption{Pentacene dimer and trimer geometries (left) and monomer CAS(6,6) active-space orbitals.}
\label{fig:si-pentacene-structures-orbitals}
\end{figure}

{\emergencystretch=1em
The isolated pentacene monomers are optimized independently at the state-specific CASPT2(6,6)/\allowbreak ANO-L-VDZP level under \(D_{2h}\) symmetry. The \(S_0\) geometry is optimized for the \(1\,{}^1A_g\) root, and the \(S_1\) geometry for the lowest singlet state of \(B_{3u}\) symmetry. The dimer and trimer are assembled by placing the optimized monomers rigidly at the molecular centroid positions and orientations of a three-molecule cluster extracted from the bulk pentacene crystal structure determined at 293~K by Mattheus et al. (triclinic \(P\bar{1}\), \(Z=2\))\cite{mattheus2001ACTAC_pentacene}. Fragment A uses the \(S_1\)-optimized geometry, while fragment B and, in the trimer, fragment C use the \(S_0\)-optimized geometry. The intramolecular geometries remain fixed at the optimized monomer values, and the intermolecular positions and orientations remain fixed at the crystal values; no further geometry relaxation is performed after assembly. Figure~\ref{fig:si-pentacene-structures-orbitals} shows both aggregate geometries and the monomer active-space orbitals.\par}

The dimer MEBFs are ordered as \(S_0S_0\), \(S_1S_0\), \(S_0S_1\), \(D^+D^-\), \(D^-D^+\), and \(T_1T_1\). The trimer order is \(S_0S_0S_0\), \(S_1S_0S_0\), \(D^+D^-S_0\), \(D^-D^+S_0\), \(T_1T_1S_0\), and \(T_1S_0T_1\). Both triplet-pair MEBFs are coupled to an overall singlet. For the trimer's left-to-right fragment coupling, the intermediate multiplicity is one for \(T_1T_1S_0\) and three for \(T_1S_0T_1\), followed by the final singlet coupling. The NOCI input files fix the fragment orbitals, phases, state ordering, and spin couplings.

\subsection{Energies and normalized Hamiltonian/overlap matrices}

The matrices in the normalized MEBF basis are obtained from the raw Hamiltonian and overlap matrices as

\begin{equation}
\bar H_{\mu\nu}=\frac{H_{\mu\nu}}{\sqrt{S_{\mu\mu}S_{\nu\nu}}},
\qquad
\bar S_{\mu\nu}=\frac{S_{\mu\nu}}{\sqrt{S_{\mu\mu}S_{\nu\nu}}}.
\label{eq:si-S4}
\end{equation}

The tabulated energies and Hamiltonian matrix elements refer to the unshifted CASSCF-NOCI calculation. The CASPT2 corrections and the resulting pairwise couplings are specified in the following subsections. Diabatic energies are the diagonal elements in the normalized MEBF basis \(\bar H_{aa}\); their relative energies use the ground-state MEBF as the reference. Adiabatic energies are obtained from the generalized eigenvalue problem before normalization, and their relative energies use the lowest NOCI root. For compactness in the numerical tables, the matrices in the normalized MEBF basis \(\bar{\mathbf H}\) and \(\bar{\mathbf S}\) are headed \(H\) and \(S\); they satisfy \(\bar S_{aa}=1\). The accompanying CSV files retain the full numerical precision.

{\small
\begin{table}[!htbp]
\centering
\caption{Pentacene dimer: diabatic and adiabatic energies. Energies are in Hartree and relative energies in eV; each type uses its own reference as defined in the text.}\label{tab:si-dimer-energies}
\small
\begin{tabular}{@{}llrr@{}}
\toprule
Type & MEBF / root & $E$ / $E_{\mathrm h}$ & Relative energy / eV \\
\midrule
Diabatic & $S_0S_0$ & -1682.9798826210 & 0.0000 \\
Diabatic & $S_1S_0$ & -1682.8606665126 & 3.2440 \\
Diabatic & $S_0S_1$ & -1682.8540468573 & 3.4242 \\
Diabatic & $D^+D^-$ & -1682.8296498660 & 4.0880 \\
Diabatic & $D^-D^+$ & -1682.8534411858 & 3.4406 \\
Diabatic & $T_1T_1$ & -1682.8981621972 & 2.2237 \\
Adiabatic & NOCI 1 & -1682.9802386957 & 0.0000 \\
Adiabatic & NOCI 2 & -1682.8984909497 & 2.2245 \\
Adiabatic & NOCI 3 & -1682.8634756735 & 3.1773 \\
Adiabatic & NOCI 4 & -1682.8567358055 & 3.3607 \\
Adiabatic & NOCI 5 & -1682.8480948979 & 3.5958 \\
Adiabatic & NOCI 6 & -1682.8274441003 & 4.1578 \\
\bottomrule
\end{tabular}
\end{table}
}

{\small
\begin{table}[!htbp]
\centering
\caption{Pentacene trimer: diabatic and adiabatic energies. Energies are in Hartree and relative energies in eV; each type uses its own reference as defined in the text.}\label{tab:si-trimer-energies}
\small
\begin{tabular}{@{}llrr@{}}
\toprule
Type & MEBF / root & $E$ / $E_{\mathrm h}$ & Relative energy / eV \\
\midrule
Diabatic & $S_0S_0S_0$ & -2524.4660953217 & 0.0000 \\
Diabatic & $S_1S_0S_0$ & -2524.3483864530 & 3.2030 \\
Diabatic & $D^+D^-S_0$ & -2524.3194331109 & 3.9909 \\
Diabatic & $D^-D^+S_0$ & -2524.3403735435 & 3.4211 \\
Diabatic & $T_1T_1S_0$ & -2524.3886272553 & 2.1080 \\
Diabatic & $T_1S_0T_1$ & -2524.3884720354 & 2.1122 \\
Adiabatic & NOCI 1 & -2524.4664003470 & 0.0000 \\
Adiabatic & NOCI 2 & -2524.3889328813 & 2.1080 \\
Adiabatic & NOCI 3 & -2524.3884596868 & 2.1209 \\
Adiabatic & NOCI 4 & -2524.3505385297 & 3.1528 \\
Adiabatic & NOCI 5 & -2524.3380326497 & 3.4931 \\
Adiabatic & NOCI 6 & -2524.3180940026 & 4.0356 \\
\bottomrule
\end{tabular}
\end{table}
}

\subsection{CASPT2-Shifted Diabatic Energies}\label{sec:si-pentacene-caspt2-shifts}

Symmetric L\"owdin orthogonalization of all MEBF basis gives

\begin{equation}
\widetilde{\mathbf H}=\bar{\mathbf S}^{-1/2}\bar{\mathbf H}\bar{\mathbf S}^{-1/2}.
\label{eq:si-lowdin-convention}
\end{equation}

Fragment-level CASPT2 correlation-energy corrections\cite{andersson1992JCP_caspt2} are mapped to the corresponding diabatic MEBFs and applied diagonally in this orthogonal representation, following the established NOCI-F shift strategy\cite{sanchezmansilla2022PCCP_dynamic}. Here, \(\mathbf T=\bar{\mathbf S}^{-1/2}\) is the symmetric L\"owdin orthogonalization matrix, and \(\mathbf D_{\Delta}=\operatorname{diag}(\Delta E_1^{\mathrm{CASPT2}},\ldots,\Delta E_n^{\mathrm{CASPT2}})\) contains the corrections assigned to the MEBFs. The shifted Hamiltonian is
\begin{equation}
\widetilde{\mathbf H}^{\mathrm{shift}}
=\mathbf T\bar{\mathbf H}\mathbf T+\mathbf D_{\Delta},
\qquad
\bar{\mathbf H}^{\mathrm{shift}}
=\mathbf T^{-1}\widetilde{\mathbf H}^{\mathrm{shift}}\mathbf T^{-1}
=\bar{\mathbf H}+\bar{\mathbf S}^{1/2}\mathbf D_{\Delta}\bar{\mathbf S}^{1/2}.
\label{eq:si-S44}
\end{equation}
The overlap matrix \(\bar{\mathbf S}\) is unchanged. Thus the corrections are diagonal in the orthogonal representation, while transformation back to the normalized nonorthogonal MEBF basis generally introduces overlap-dependent changes in both diagonal and off-diagonal elements of \(\bar{\mathbf H}^{\mathrm{shift}}\). The off-diagonal elements of \(\widetilde{\mathbf H}^{\mathrm{shift}}\) are unchanged by the diagonal corrections. Figure~\ref*{manu-fig:manu-pentacene-couplings} uses the resulting shifted diabatic energies and the signed pairwise couplings evaluated from \(\bar{\mathbf H}^{\mathrm{shift}}\) using main-text Eq.~\ref*{manu-eq:manu-3}. Table~\ref{tab:si-pentacene-caspt2-shifts} gives every correction and the diagonal elements of the back-transformed Hamiltonian used for the main-text energy diagram.

{\setstretch{1.0}\small
\begin{longtable}{@{}llrrrr@{}}
\caption{CASPT2 corrections applied in the full symmetric L\"owdin representation and the resulting diagonal elements of the back-transformed normalized Hamiltonian for the pentacene aggregates. Energies are in Hartree; the final column is relative to the shifted ground-state MEBF of each aggregate.}\ArxivSaveLongtableLabel\\
\toprule
System & MEBF & $\bar H_{aa}$ & $\Delta E_a^{\mathrm{CASPT2}}$ & $\bar H_{aa}^{\mathrm{shift}}$ & Relative / eV \\
\midrule
\endfirsthead
\toprule
System & MEBF & $\bar H_{aa}$ & $\Delta E_a^{\mathrm{CASPT2}}$ & $\bar H_{aa}^{\mathrm{shift}}$ & Relative / eV \\
\midrule
\endhead
\midrule
\multicolumn{6}{r}{Continued on next page} \\
\endfoot
\bottomrule
\endlastfoot
Dimer & $S_0S_0$ & -1682.9798826210 & -5.6822311737 & -1688.6621241472 & 0.0000 \\
Dimer & $S_1S_0$ & -1682.8606665126 & -5.7439450479 & -1688.6046090299 & 1.5651 \\
Dimer & $S_0S_1$ & -1682.8540468573 & -5.7459595138 & -1688.6000034573 & 1.6904 \\
Dimer & $D^+D^-$ & -1682.8296498660 & -5.7331131343 & -1688.5627601285 & 2.7038 \\
Dimer & $D^-D^+$ & -1682.8534411858 & -5.7334878339 & -1688.5869261655 & 2.0462 \\
Dimer & $T_1T_1$ & -1682.8981621972 & -5.7261283950 & -1688.6242914102 & 1.0295 \\
Trimer & $S_0S_0S_0$ & -2524.4660953217 & -8.5205648795 & -2532.9866696857 & 0.0000 \\
Trimer & $S_1S_0S_0$ & -2524.3483864530 & -8.5822787537 & -2532.9306628583 & 1.5240 \\
Trimer & $D^+D^-S_0$ & -2524.3194331109 & -8.5714468401 & -2532.8908759376 & 2.6067 \\
Trimer & $D^-D^+S_0$ & -2524.3403735435 & -8.5718215397 & -2532.9121912102 & 2.0267 \\
Trimer & $T_1T_1S_0$ & -2524.3886272553 & -8.5644621008 & -2532.9530901063 & 0.9137 \\
Trimer & $T_1S_0T_1$ & -2524.3884720354 & -8.5644621008 & -2532.9529341361 & 0.9180 \\
\end{longtable}
\ArxivRestoreLongtableLabel{tab:si-pentacene-caspt2-shifts}
}

{\small
\begin{table}[!htbp]
\centering
\caption{Pentacene dimer: complete normalized Hamiltonian matrix. Units are Hartree.}\label{tab:si-dimer-H_normalized_Eh}
\small
\resizebox{\linewidth}{!}{%
\begin{tabular}{@{}lrrrrrr@{}}
\toprule
MEBF & $S_0S_0$ & $S_1S_0$ & $S_0S_1$ & $D^+D^-$ & $D^-D^+$ & $T_1T_1$ \\
\midrule
$S_0S_0$ & -1682.9798826210 & 0.8554377734 & -1.8423511756 & -34.4013456457 & -33.2910516741 & -0.8217619274 \\
$S_1S_0$ & 0.8554377734 & -1682.8606665126 & 0.8120777706 & 35.8589277550 & -37.4860989352 & -0.1433543513 \\
$S_0S_1$ & -1.8423511756 & 0.8120777706 & -1682.8540468573 & -37.1502231074 & 34.7601214366 & -0.0343012909 \\
$D^+D^-$ & -34.4013456457 & 35.8589277550 & -37.1502231074 & -1682.8296498660 & 0.1017507268 & -23.9945590435 \\
$D^-D^+$ & -33.2910516741 & -37.4860989352 & 34.7601214366 & 0.1017507268 & -1682.8534411858 & -26.7379797968 \\
$T_1T_1$ & -0.8217619274 & -0.1433543513 & -0.0343012909 & -23.9945590435 & -26.7379797968 & -1682.8981621972 \\
\bottomrule
\end{tabular}
}
\end{table}
}

{\small
\begin{table}[!htbp]
\centering
\caption{Pentacene dimer: complete normalized overlap matrix. The overlap is dimensionless.}\label{tab:si-dimer-S_normalized}
\small
\resizebox{\linewidth}{!}{%
\begin{tabular}{@{}lrrrrrr@{}}
\toprule
MEBF & $S_0S_0$ & $S_1S_0$ & $S_0S_1$ & $D^+D^-$ & $D^-D^+$ & $T_1T_1$ \\
\midrule
$S_0S_0$ & 1.0000000000 & -0.0005107505 & 0.0010930389 & 0.0204389472 & 0.0197789985 & 0.0004881899 \\
$S_1S_0$ & -0.0005107505 & 1.0000000000 & -0.0004827240 & -0.0213055955 & 0.0222726139 & 0.0000851720 \\
$S_0S_1$ & 0.0010930389 & -0.0004827240 & 1.0000000000 & 0.0220732785 & -0.0206527372 & 0.0000203819 \\
$D^+D^-$ & 0.0204389472 & -0.0213055955 & 0.0220732785 & 1.0000000000 & -0.0000604536 & 0.0142562645 \\
$D^-D^+$ & 0.0197789985 & 0.0222726139 & -0.0206527372 & -0.0000604536 & 1.0000000000 & 0.0158861501 \\
$T_1T_1$ & 0.0004881899 & 0.0000851720 & 0.0000203819 & 0.0142562645 & 0.0158861501 & 1.0000000000 \\
\bottomrule
\end{tabular}
}
\end{table}
}

{\small
\begin{table}[!htbp]
\centering
\caption{Pentacene trimer: complete normalized Hamiltonian matrix. Units are Hartree.}\label{tab:si-trimer-H_normalized_Eh}
\small
\resizebox{\linewidth}{!}{%
\begin{tabular}{@{}lrrrrrr@{}}
\toprule
MEBF & $S_0S_0S_0$ & $S_1S_0S_0$ & $D^+D^-S_0$ & $D^-D^+S_0$ & $T_1T_1S_0$ & $T_1S_0T_1$ \\
\midrule
$S_0S_0S_0$ & -2524.4660953217 & -1.5084290272 & 49.1169124749 & 48.1540547701 & -1.1320283856 & 0.2704798463 \\
$S_1S_0S_0$ & -1.5084290272 & -2524.3483864530 & -51.5271757719 & 54.4116447225 & -0.2010509715 & -0.0043831572 \\
$D^+D^-S_0$ & 49.1169124749 & -51.5271757719 & -2524.3194331109 & 0.1533834258 & 34.4376476140 & 0.3712847636 \\
$D^-D^+S_0$ & 48.1540547701 & 54.4116447225 & 0.1533834258 & -2524.3403735435 & 38.4311788219 & 0.2905958688 \\
$T_1T_1S_0$ & -1.1320283856 & -0.2010509715 & 34.4376476140 & 38.4311788219 & -2524.3886272553 & 0.5913195582 \\
$T_1S_0T_1$ & 0.2704798463 & -0.0043831572 & 0.3712847636 & 0.2905958688 & 0.5913195582 & -2524.3884720354 \\
\bottomrule
\end{tabular}
}
\end{table}
}

{\small
\begin{table}[!htbp]
\centering
\caption{Pentacene trimer: complete normalized overlap matrix. The overlap is dimensionless.}\label{tab:si-trimer-S_normalized}
\small
\resizebox{\linewidth}{!}{%
\begin{tabular}{@{}lrrrrrr@{}}
\toprule
MEBF & $S_0S_0S_0$ & $S_1S_0S_0$ & $D^+D^-S_0$ & $D^-D^+S_0$ & $T_1T_1S_0$ & $T_1S_0T_1$ \\
\midrule
$S_0S_0S_0$ & 1.0000000000 & 0.0005958419 & -0.0194552034 & -0.0190735847 & 0.0004483666 & -0.0001071280 \\
$S_1S_0S_0$ & 0.0005958419 & 1.0000000000 & 0.0204103013 & -0.0215529946 & 0.0000796366 & 0.0000017356 \\
$D^+D^-S_0$ & -0.0194552034 & 0.0204103013 & 1.0000000000 & -0.0000607552 & -0.0136408985 & -0.0001470532 \\
$D^-D^+S_0$ & -0.0190735847 & -0.0215529946 & -0.0000607552 & 1.0000000000 & -0.0152227416 & -0.0001150966 \\
$T_1T_1S_0$ & 0.0004483666 & 0.0000796366 & -0.0136408985 & -0.0152227416 & 1.0000000000 & -0.0002342102 \\
$T_1S_0T_1$ & -0.0001071280 & 0.0000017356 & -0.0001470532 & -0.0001150966 & -0.0002342102 & 1.0000000000 \\
\bottomrule
\end{tabular}
}
\end{table}
}

\subsection{Pairwise Couplings and Phase Convention}

The pairwise couplings tabulated below are evaluated with main-text Eq.~\ref*{manu-eq:manu-3}, using the CASPT2-shifted normalized Hamiltonian \(\bar{\mathbf H}^{\mathrm{shift}}\) and the unchanged overlap matrix \(\bar{\mathbf S}\). Signs follow the original per-aggregate fragment-state phase conventions. For main-text Figure~\ref*{manu-fig:manu-pentacene-couplings}, the phases of the two trimer charge-transfer states \(D^+D^-S_0\) and \(D^-D^+S_0\) are aligned with the dimer convention. Reversing both CT phases changes the sign of each coupling involving exactly one CT state.

Both overlap matrices are positive definite, with smallest eigenvalues of 0.957 and 0.966 for the dimer and trimer, respectively. The pairwise formula agrees with an independent numerical two-state L\"owdin transformation to within \(7.48\times10^{-13}\ E_{\mathrm h}\). The unshifted full-state orthogonalized Hamiltonian reproduces the NOCI roots to within \(4.10\times10^{-12}\ E_{\mathrm h}\).

{\small
\begin{table}[!htbp]
\centering
\caption{Pentacene dimer: complete CASPT2-shifted pairwise coupling matrix, in meV, evaluated with main-text Eq.~\ref*{manu-eq:manu-3} from the CASPT2-shifted normalized Hamiltonian; these are the edge values of main-text Figure~\ref*{manu-fig:manu-pentacene-couplings}. Signs follow the original fragment-state phase convention.}\label{tab:si-dimer-pairwise_coupling_meV}
\small
\begin{tabular}{@{}lrrrrrr@{}}
\toprule
MEBF & $S_0S_0$ & $S_1S_0$ & $S_0S_1$ & $D^+D^-$ & $D^-D^+$ & $T_1T_1$ \\
\midrule
$S_0S_0$ & 0 & -111.9665 & -77.7602 & -123.7069 & -126.4502 & -4.6938 \\
$S_1S_0$ & -111.9665 & 0 & -7.6348 & 133.6557 & -121.7950 & -0.5489 \\
$S_0S_1$ & -77.7602 & -7.6348 & 0 & -119.4094 & 124.8372 & -0.0277 \\
$D^+D^-$ & -123.7069 & 133.6557 & -119.4094 & 0 & 0.6832 & -87.2588 \\
$D^-D^+$ & -126.4502 & -121.7950 & 124.8372 & 0.6832 & 0 & -96.9572 \\
$T_1T_1$ & -4.6938 & -0.5489 & -0.0277 & -87.2588 & -96.9572 & 0 \\
\bottomrule
\end{tabular}
\end{table}
}

{\small
\begin{table}[!htbp]
\centering
\caption{Pentacene trimer: complete CASPT2-shifted pairwise coupling matrix, in meV, evaluated with main-text Eq.~\ref*{manu-eq:manu-3} from the CASPT2-shifted normalized Hamiltonian, in the original fragment-state phase convention. Main-text Figure~\ref*{manu-fig:manu-pentacene-couplings} displays these magnitudes with the phases of \(D^+D^-S_0\) and \(D^-D^+S_0\) aligned with the dimer convention.}\label{tab:si-trimer-pairwise_coupling_meV}
\small
\begin{tabular}{@{}lrrrrrr@{}}
\toprule
MEBF & $S_0S_0S_0$ & $S_1S_0S_0$ & $D^+D^-S_0$ & $D^-D^+S_0$ & $T_1T_1S_0$ & $T_1S_0T_1$ \\
\midrule
$S_0S_0S_0$ & 0 & -116.5082 & 118.0742 & 126.1952 & -4.4508 & 1.1695 \\
$S_1S_0S_0$ & -116.5082 & 0 & -129.5873 & 121.5261 & -0.5116 & -0.0476 \\
$D^+D^-S_0$ & 118.0742 & -129.5873 & 0 & 0.6427 & 86.8339 & 1.9164 \\
$D^-D^+S_0$ & 126.1952 & 121.5261 & 0.6427 & 0 & 93.3628 & 1.3659 \\
$T_1T_1S_0$ & -4.4508 & -0.5116 & 86.8339 & 93.3628 & 0 & 2.2292 \\
$T_1S_0T_1$ & 1.1695 & -0.0476 & 1.9164 & 1.3659 & 2.2292 & 0 \\
\bottomrule
\end{tabular}
\end{table}
}

\section{Molecular Geometries}\label{sec:si-geometries}

Cartesian coordinates, in angstroms, of the molecular aggregates listed in Table~\ref{tab:si-production-dimensions}. Fragment atom orderings follow the desymmetrized input used in the OpenMolcas calculations.

\subsection{Benzene Dimer}

Both benzene monomers use the \(S_0\)-optimized geometry; the aggregate is the cofacial stacked arrangement at an interplanar separation of 3.0000~\AA{} described in Section~\ref{sec:si-benzene-validation}.

{\setstretch{1.0}\small
\begin{longtable}{@{}lrrrlrrr@{}}
\caption{Benzene dimer geometry (Cartesian coordinates in angstroms).}\ArxivSaveLongtableLabel\\
\toprule
Atom & $x$ & $y$ & $z$ & Atom & $x$ & $y$ & $z$ \\
\midrule
\endfirsthead
\toprule
Atom & $x$ & $y$ & $z$ & Atom & $x$ & $y$ & $z$ \\
\midrule
\endhead
\midrule
\multicolumn{8}{r}{Continued on next page} \\
\endfoot
\bottomrule
\endlastfoot
C & -0.70043879 & 1.21319556 & 0.00000000 & C & -0.70043879 & 1.21319556 & 3.00000000 \\
C & 0.70043879 & -1.21319556 & 0.00000000 & C & 0.70043879 & -1.21319556 & 3.00000000 \\
C & -1.40087695 & 0.00000004 & 0.00000000 & C & -1.40087695 & 0.00000004 & 3.00000000 \\
C & -0.70043844 & -1.21319505 & 0.00000000 & C & -0.70043844 & -1.21319505 & 3.00000000 \\
C & 0.70043844 & 1.21319505 & 0.00000000 & C & 0.70043844 & 1.21319505 & 3.00000000 \\
C & 1.40087695 & -0.00000004 & 0.00000000 & C & 1.40087695 & -0.00000004 & 3.00000000 \\
H & -2.47527572 & -0.00000009 & 0.00000000 & H & -2.47527572 & -0.00000009 & 3.00000000 \\
H & -1.23763794 & -2.14365161 & 0.00000000 & H & -1.23763794 & -2.14365161 & 3.00000000 \\
H & 1.23763794 & 2.14365161 & 0.00000000 & H & 1.23763794 & 2.14365161 & 3.00000000 \\
H & 2.47527572 & 0.00000009 & 0.00000000 & H & 2.47527572 & 0.00000009 & 3.00000000 \\
H & 1.23763840 & -2.14365260 & 0.00000000 & H & 1.23763840 & -2.14365260 & 3.00000000 \\
H & -1.23763840 & 2.14365260 & 0.00000000 & H & -1.23763840 & 2.14365260 & 3.00000000 \\
\end{longtable}
\ArxivRestoreLongtableLabel{tab:si-geometry-benzene}
}

\subsection{INDO Dimer}

Both indolonaphthyridine monomers use the \(S_0\)-optimized geometry; the two monomers are parallel at a separation of 4.0~\AA{} as described in Section~\ref{sec:si-performance-data}.

{\setstretch{1.0}\small
\begin{longtable}{@{}lrrrlrrr@{}}
\caption{INDO dimer geometry (Cartesian coordinates in angstroms).}\ArxivSaveLongtableLabel\\
\toprule
Atom & $x$ & $y$ & $z$ & Atom & $x$ & $y$ & $z$ \\
\midrule
\endfirsthead
\toprule
Atom & $x$ & $y$ & $z$ & Atom & $x$ & $y$ & $z$ \\
\midrule
\endhead
\midrule
\multicolumn{8}{r}{Continued on next page} \\
\endfoot
\bottomrule
\endlastfoot
C & 0.66139367 & 0.07547430 & 0.00000000 & C & 0.66139367 & 0.07547430 & 4.00000000 \\
C & 1.29186813 & 1.33941933 & 0.00000000 & C & 1.29186813 & 1.33941933 & 4.00000000 \\
C & 2.71947854 & 0.99094332 & 0.00000000 & C & 2.71947854 & 0.99094332 & 4.00000000 \\
C & 3.88081528 & 1.75260947 & 0.00000000 & C & 3.88081528 & 1.75260947 & 4.00000000 \\
C & 5.11237530 & 1.10502024 & 0.00000000 & C & 5.11237530 & 1.10502024 & 4.00000000 \\
C & 5.18594346 & -0.28754148 & 0.00000000 & C & 5.18594346 & -0.28754148 & 4.00000000 \\
C & 4.03965205 & -1.08136189 & 0.00000000 & C & 4.03965205 & -1.08136189 & 4.00000000 \\
C & 2.81920121 & -0.43131594 & 0.00000000 & C & 2.81920121 & -0.43131594 & 4.00000000 \\
C & 1.01567141 & -2.31840782 & 0.00000000 & C & 1.01567141 & -2.31840782 & 4.00000000 \\
C & 0.46137956 & 2.43125558 & 0.00000000 & C & 0.46137956 & 2.43125558 & 4.00000000 \\
C & -0.66139367 & -0.07547430 & 0.00000000 & C & -0.66139367 & -0.07547430 & 4.00000000 \\
C & -1.29186813 & -1.33941933 & 0.00000000 & C & -1.29186813 & -1.33941933 & 4.00000000 \\
C & -2.71947854 & -0.99094332 & 0.00000000 & C & -2.71947854 & -0.99094332 & 4.00000000 \\
C & -3.88081528 & -1.75260947 & 0.00000000 & C & -3.88081528 & -1.75260947 & 4.00000000 \\
C & -5.11237530 & -1.10502024 & 0.00000000 & C & -5.11237530 & -1.10502024 & 4.00000000 \\
C & -5.18594346 & 0.28754148 & 0.00000000 & C & -5.18594346 & 0.28754148 & 4.00000000 \\
C & -4.03965205 & 1.08136189 & 0.00000000 & C & -4.03965205 & 1.08136189 & 4.00000000 \\
C & -2.81920121 & 0.43131594 & 0.00000000 & C & -2.81920121 & 0.43131594 & 4.00000000 \\
C & -1.01567141 & 2.31840782 & 0.00000000 & C & -1.01567141 & 2.31840782 & 4.00000000 \\
C & -0.46137956 & -2.43125558 & 0.00000000 & C & -0.46137956 & -2.43125558 & 4.00000000 \\
N & 1.51279920 & -0.98704102 & 0.00000000 & N & 1.51279920 & -0.98704102 & 4.00000000 \\
N & -1.51279920 & 0.98704102 & 0.00000000 & N & -1.51279920 & 0.98704102 & 4.00000000 \\
O & 1.77363374 & -3.27394690 & 0.00000000 & O & 1.77363374 & -3.27394690 & 4.00000000 \\
O & -1.77363374 & 3.27394690 & 0.00000000 & O & -1.77363374 & 3.27394690 & 4.00000000 \\
H & 3.82805506 & 2.83388655 & 0.00000000 & H & 3.82805506 & 2.83388655 & 4.00000000 \\
H & 6.02386212 & 1.68820339 & 0.00000000 & H & 6.02386212 & 1.68820339 & 4.00000000 \\
H & 6.15598062 & -0.76805656 & 0.00000000 & H & 6.15598062 & -0.76805656 & 4.00000000 \\
H & 4.08650950 & -2.15999896 & 0.00000000 & H & 4.08650950 & -2.15999896 & 4.00000000 \\
H & 0.82169804 & 3.45040280 & 0.00000000 & H & 0.82169804 & 3.45040280 & 4.00000000 \\
H & -3.82805506 & -2.83388655 & 0.00000000 & H & -3.82805506 & -2.83388655 & 4.00000000 \\
H & -6.02386212 & -1.68820339 & 0.00000000 & H & -6.02386212 & -1.68820339 & 4.00000000 \\
H & -6.15598062 & 0.76805656 & 0.00000000 & H & -6.15598062 & 0.76805656 & 4.00000000 \\
H & -4.08650950 & 2.15999896 & 0.00000000 & H & -4.08650950 & 2.15999896 & 4.00000000 \\
H & -0.82169804 & -3.45040280 & 0.00000000 & H & -0.82169804 & -3.45040280 & 4.00000000 \\
\end{longtable}
\ArxivRestoreLongtableLabel{tab:si-geometry-indo}
}

\subsection{Pentacene Dimer}

The first molecule (atoms 1--36) is at its \(S_1\)-optimized geometry, and the second molecule (atoms 37--72) is at its \(S_0\)-optimized geometry. The coordinates below are those used directly in the dimer calculation.

{\setstretch{1.0}\small
\begin{longtable}{@{}lrrrlrrr@{}}
\caption{Pentacene dimer geometry (Cartesian coordinates in angstroms).}\ArxivSaveLongtableLabel\\
\toprule
Atom & $x$ & $y$ & $z$ & Atom & $x$ & $y$ & $z$ \\
\midrule
\endfirsthead
\toprule
Atom & $x$ & $y$ & $z$ & Atom & $x$ & $y$ & $z$ \\
\midrule
\endhead
\midrule
\multicolumn{8}{r}{Continued on next page} \\
\endfoot
\bottomrule
\endlastfoot
C & 7.61363486 & 3.43654194 & -5.06765621 & C & 5.66672693 & 6.76668143 & -3.91054636 \\
C & 8.75489805 & 3.86810818 & -4.34891772 & C & 4.38974221 & 7.40883693 & -4.00783950 \\
C & 3.72086862 & -2.79583595 & 4.85577883 & C & 1.84813557 & 0.68667418 & 6.07960061 \\
C & 4.86213181 & -2.36426972 & 5.57451732 & C & 0.57115085 & 1.32882968 & 5.98230747 \\
C & 8.93933994 & 3.46918024 & -3.01439250 & C & 3.39314836 & 7.13141976 & -3.08323013 \\
C & 6.66267605 & 2.60826465 & -4.44817743 & C & 5.92008170 & 5.86070437 & -2.89070373 \\
C & 5.81309062 & -1.53599243 & 4.95503854 & C & 0.31779608 & 2.23480674 & 4.96246484 \\
C & 3.53642673 & -2.39690802 & 3.52125361 & C & 2.84472942 & 0.96409135 & 5.15499124 \\
C & 7.99419172 & 2.63380729 & -2.36709642 & C & 3.61995613 & 6.20175132 & -2.01780888 \\
C & 6.82610878 & 2.19209922 & -3.10272530 & C & 4.91467484 & 5.55067795 & -1.91916460 \\
C & 5.64965789 & -1.11982699 & 3.60958641 & C & 1.32320294 & 2.54483316 & 3.99092571 \\
C & 4.48157495 & -1.56153506 & 2.87395753 & C & 2.61792165 & 1.89375980 & 4.08956999 \\
C & 8.15660459 & 2.21548953 & -1.01769393 & C & 2.62156567 & 5.90663437 & -1.06942948 \\
C & 5.87909102 & 1.35425264 & -2.45201397 & C & 5.15206725 & 4.63412462 & -0.87663122 \\
C & 6.59667565 & -0.28198041 & 2.95887508 & C & 1.08581053 & 3.46138649 & 2.94839233 \\
C & 4.31916207 & -1.14321731 & 1.52455504 & C & 3.61631210 & 2.18887674 & 3.14119059 \\
C & 7.21632995 & 1.38423063 & -0.37323260 & C & 2.85114570 & 4.98378459 & -0.01435116 \\
C & 6.04136458 & 0.93991998 & -1.11319586 & C & 4.15172816 & 4.32976253 & 0.08473988 \\
C & 6.43440209 & 0.13235224 & 1.62005697 & C & 2.08614962 & 3.76574859 & 1.98702123 \\
C & 5.25943672 & -0.31195841 & 0.88009371 & C & 3.38673208 & 3.11172652 & 2.08611227 \\
C & 7.37575722 & 0.96642069 & 0.97003455 & C & 1.85463706 & 4.68353323 & 0.93955373 \\
C & 5.10000944 & 0.10585153 & -0.46317344 & C & 4.38324072 & 3.41197789 & 1.13220739 \\
H & 7.46986570 & 3.74740563 & -6.10765169 & H & 6.44602876 & 6.99288858 & -4.64548006 \\
H & 9.49600051 & 4.51358418 & -4.83164359 & H & 4.20048311 & 8.12210294 & -4.81656761 \\
H & 2.97976616 & -3.44131196 & 5.33850471 & H & 2.03739466 & -0.02659183 & 6.88832872 \\
H & 5.00590097 & -2.67513341 & 6.61451280 & H & -0.20815098 & 1.10262253 & 6.71724118 \\
H & 9.82254117 & 3.80287598 & -2.45743418 & H & 2.41624715 & 7.62204970 & -3.15685938 \\
H & 5.77900883 & 2.27382286 & -5.00394786 & H & 6.89638819 & 5.36912752 & -2.81551859 \\
H & 6.69675783 & -1.20155064 & 5.51080897 & H & -0.65851042 & 2.72638359 & 4.88727970 \\
H & 2.65322550 & -2.73060376 & 2.96429529 & H & 3.82163063 & 0.47346141 & 5.22862049 \\
H & 9.04148693 & 2.55026865 & -0.46084066 & H & 1.64559416 & 6.39883739 & -1.14561026 \\
H & 4.99447487 & 1.01989968 & -3.00954578 & H & 6.12939204 & 4.14407630 & -0.80399086 \\
H & 7.48129180 & 0.05237255 & 3.51640689 & H & 0.10848574 & 3.95143481 & 2.87575197 \\
H & 3.43427974 & -1.47799642 & 0.96770177 & H & 4.59228361 & 1.69667372 & 3.21737138 \\
H & 8.26095241 & 1.30115536 & 1.52750793 & H & 0.87742889 & 5.17494052 & 0.86510049 \\
H & 4.21481426 & -0.22888314 & -1.02064682 & H & 5.36044889 & 2.92057059 & 1.20666062 \\
\end{longtable}
\ArxivRestoreLongtableLabel{tab:si-geometry-pentacene-dimer}
}

\subsection{Pentacene Trimer}

The first molecule (atoms 1--36) is at its \(S_1\)-optimized geometry; the second and third molecules (atoms 37--72 and 73--108) are at the \(S_0\)-optimized geometry. The coordinates below are those used directly in the trimer calculation.

{\setstretch{1.0}\small
\begin{longtable}{@{}lrrrlrrr@{}}
\caption{Pentacene trimer geometry (Cartesian coordinates in angstroms).}\ArxivSaveLongtableLabel\\
\toprule
Atom & $x$ & $y$ & $z$ & Atom & $x$ & $y$ & $z$ \\
\midrule
\endfirsthead
\toprule
Atom & $x$ & $y$ & $z$ & Atom & $x$ & $y$ & $z$ \\
\midrule
\endhead
\midrule
\multicolumn{8}{r}{Continued on next page} \\
\endfoot
\bottomrule
\endlastfoot
C & 3.71778938 & -2.79442501 & 4.85511362 & C & 2.08576725 & 3.76449539 & 1.98623302 \\
C & 4.85832508 & -2.36224182 & 5.57463576 & C & 3.38664270 & 3.11109321 & 2.08556726 \\
C & 7.61743855 & 3.43452364 & -5.06777212 & C & 1.85434972 & 4.68292963 & 0.93931403 \\
C & 8.75797425 & 3.86670683 & -4.34824998 & C & 4.38352300 & 3.41257946 & 1.13244051 \\
C & 5.80959967 & -1.53399527 & 4.95560087 & H & 6.44762391 & 6.99885282 & -4.64145064 \\
C & 3.53438702 & -2.39614158 & 3.52025267 & H & 4.20157240 & 8.12699691 & -4.81295808 \\
C & 8.94137662 & 3.46842340 & -3.01338903 & H & 2.03630032 & -0.03148782 & 6.88471263 \\
C & 6.66616397 & 2.60627709 & -4.44873724 & H & -0.20975119 & 1.09665628 & 6.71320519 \\
C & 5.64721136 & -1.11847379 & 3.60982329 & H & 2.41667788 & 7.62476821 & -3.15461539 \\
C & 4.47987300 & -1.56081331 & 2.87339234 & H & 6.89782817 & 5.37398134 & -2.81243686 \\
C & 7.99589063 & 2.63309513 & -2.36652870 & H & -0.65995545 & 2.72152775 & 4.88419140 \\
C & 6.82855228 & 2.19075561 & -3.10295966 & H & 3.82119485 & 0.47074088 & 5.22636994 \\
C & 6.59456916 & -0.28067293 & 2.95954821 & H & 1.64555546 & 6.39966111 & -1.14469992 \\
C & 4.31850737 & -1.14314101 & 1.52366431 & H & 6.13036341 & 4.14703708 & -0.80224209 \\
C & 8.15725627 & 2.21542283 & -1.01680068 & H & 0.10750932 & 3.94847201 & 2.87399664 \\
C & 5.88119448 & 1.35295475 & -2.45268458 & H & 4.59231727 & 1.69584798 & 3.21645447 \\
C & 6.43333481 & 0.13301903 & 1.62040646 & H & 0.87692141 & 5.17387116 & 0.86467806 \\
C & 5.25911841 & -0.31192678 & 0.87963640 & H & 5.36095132 & 2.92163793 & 1.20707648 \\
C & 7.21664523 & 1.38420860 & -0.37277277 & C & -2.51959149 & -3.32164317 & 4.57922117 \\
C & 6.04242882 & 0.93926278 & -1.11354283 & C & -1.36571294 & -2.88439877 & 5.30716431 \\
C & 7.37503038 & 0.96704061 & 0.97081713 & C & 1.36571294 & 2.88439877 & -5.30716431 \\
C & 5.10073326 & 0.10524121 & -0.46395350 & C & 2.51959149 & 3.32164317 & -4.57922117 \\
H & 2.97644086 & -3.43987709 & 5.33749355 & C & -0.42287656 & -2.06644258 & 4.70130185 \\
H & 5.00128413 & -2.67260324 & 6.61489289 & C & -2.70620396 & -2.93167412 & 3.26082745 \\
H & 7.47447950 & 3.74488506 & -6.10802926 & C & 2.70620396 & 2.93167412 & -3.26082745 \\
H & 9.49932277 & 4.51215890 & -4.83062991 & C & 0.42287656 & 2.06644258 & -4.70130185 \\
H & 6.69270416 & -1.19907611 & 5.51197794 & C & -0.58348796 & -1.64470358 & 3.34218897 \\
H & 2.65174934 & -2.73031510 & 2.96268777 & C & -1.75339088 & -2.08802017 & 2.60413659 \\
H & 9.82401430 & 3.80259691 & -2.45582413 & C & 1.75339088 & 2.08802017 & -2.60413659 \\
H & 5.78305948 & 2.27135793 & -5.00511430 & C & 0.58348796 & 1.64470358 & -3.34218897 \\
H & 7.47862110 & 0.05415843 & 3.51768752 & C & 0.36198297 & -0.81474150 & 2.70929982 \\
H & 3.43418878 & -1.47839829 & 0.96620351 & C & -1.92456867 & -1.68119482 & 1.26679135 \\
H & 9.04157486 & 2.55068011 & -0.45933987 & C & 1.92456867 & 1.68119482 & -1.26679135 \\
H & 4.99714253 & 1.01812339 & -3.01082388 & C & -0.36198297 & 0.81474150 & -2.70929982 \\
H & 8.25966130 & 1.30225380 & 1.52889834 & C & 0.19842018 & -0.39898038 & 1.36099019 \\
H & 4.21610233 & -0.22997198 & -1.02203470 & C & -0.97678120 & -0.84430474 & 0.61959519 \\
C & 5.66803301 & 6.77168809 & -3.90711913 & C & 0.97678120 & 0.84430474 & -0.61959519 \\
C & 4.39076062 & 7.41323496 & -4.00465105 & C & -0.19842018 & 0.39898038 & -1.36099019 \\
C & 1.84711211 & 0.68227413 & 6.07640559 & C & 1.14241834 & 0.43290173 & 0.72071328 \\
C & 0.56983972 & 1.32382100 & 5.97887367 & C & -1.14241834 & -0.43290173 & -0.72071328 \\
C & 3.39379927 & 7.13460447 & -3.08080301 & H & -3.25736105 & -3.96693656 & 5.06697222 \\
C & 5.92130186 & 5.86509346 & -2.88780410 & H & -1.22829451 & -3.19805322 & 6.34704201 \\
C & 0.31657087 & 2.23041563 & 4.95955865 & H & 1.22829451 & 3.19805322 & -6.34704201 \\
C & 2.84407346 & 0.96090462 & 5.15255756 & H & 3.25736105 & 3.96693656 & -5.06697222 \\
C & 3.62050834 & 6.20427067 & -2.01594168 & H & 0.45988153 & -1.73156645 & 5.25724349 \\
C & 4.91551872 & 5.55381439 & -1.91705530 & H & -3.58835694 & -3.26558370 & 2.70334608 \\
C & 1.32235401 & 2.54169470 & 3.98880984 & H & 3.58835694 & 3.26558370 & -2.70334608 \\
C & 2.61736438 & 1.89123842 & 4.08769623 & H & -0.45988153 & 1.73156645 & -5.25724349 \\
C & 2.62174657 & 5.90792191 & -1.06833769 & H & 1.24379008 & -0.48143316 & 3.26778840 \\
C & 5.15281820 & 4.63661824 & -0.87506625 & H & -2.80775270 & -2.01670253 & 0.71180642 \\
C & 1.08505453 & 3.45889085 & 2.94682079 & H & 2.80775270 & 2.01670253 & -0.71180642 \\
C & 3.61612616 & 2.18758718 & 3.14009223 & H & -1.24379008 & 0.48143316 & -3.26778840 \\
C & 2.85123003 & 4.98441588 & -0.01381271 & H & 2.02541995 & 0.76750151 & 1.27776928 \\
C & 4.15210547 & 4.33101370 & 0.08552153 & H & -2.02541995 & -0.76750151 & -1.27776928 \\
\end{longtable}
\ArxivRestoreLongtableLabel{tab:si-geometry-pentacene}
}

\bibliographystyle{cjcp}
\bibliography{references}